\documentclass[11pt]{article}
\usepackage[T1]{fontenc}
\usepackage[utf8]{inputenc}
\usepackage{lmodern}
\usepackage{jheppub}
\pdfoutput=1

\usepackage{upgreek}
\usepackage{float, extarrows, tikz-cd}
\usepackage{tabularx,ragged2e}
\usepackage{longtable}
\usepackage{amssymb}
\usepackage{amsmath}
\usepackage{slashed}
\usepackage{xcolor}
\usepackage{dsfont}
\usepackage{verbatim}
\usepackage{mathtools,ytableau,amsfonts,tikz}
\usepackage{physics}
\usepackage{simpler-wick}
\usepackage{microtype}
\usepackage{color}
\usepackage{cancel}
\usepackage{array}
\usepackage{pifont}
\usepackage{booktabs}
\usepackage{subcaption}
\usepackage{bm}
\usepackage{multirow}

\usepackage{cleveref}
\crefname{section}{sec.}{secs.}
\crefname{subsection}{subsec.}{subsecs.}
\crefname{appendix}{app.}{apps.}
\crefname{table}{Table}{Tables}

\usetikzlibrary{arrows,decorations.markings}

\newcolumntype{C}{>{\Centering\arraybackslash}X}
\newcolumntype{P}[1]{>{\centering\arraybackslash}p{#1}}
\numberwithin{equation}{section}

\renewcommand{\mod}{\text{ mod }}

\let\oldfootnote\footnote
\renewcommand{\footnote}[1]{%
    \begingroup%
    \linespread{1}%    % <- linespread for footnote: 1, 1.1, 1.2 etc
    \oldfootnote{#1}%
    \endgroup%
}
\newcommand{\bZ}{\mathbb{Z}}
\newcommand{\bR}{\mathbb{R}}
\newcommand{\bC}{\mathbb{C}}

\newcommand{\SO}{\mathrm{SO}}
\newcommand{\SU}{\mathrm{SU}}
\newcommand{\rU}{\mathrm{U}}
\newcommand{\rS}{\mathrm{S}}
\newcommand{\rO}{\mathrm{O}}
\newcommand{\Spin}{\mathrm{Spin}}
\newcommand{\Pin}{\mathrm{Pin}}
\newcommand{\DPin}{\mathrm{DPin}}
\newcommand{\Hom}{\mathrm{Hom}}
\newcommand{\pt}{\mathrm{pt}}
\newcommand{\RP}{\mathbb{RP}}
\newcommand{\AdS}{\mathrm{AdS}}
\newcommand{\mL}{\mathcal{L}}
\newcommand{\mO}{\mathcal{O}}

\newcommand{\cI}{\mathcal{I}}

\newcommand{\cH}{\mathcal{H}}
\newcommand{\D}{\mathcal{D}}
\newcommand{\pd}{\partial}
\newcommand{\Spec}{\mathrm{Spec}}

\newcommand{\ie}{\textit{i.e.}}
\newcommand{\eg}{\textit{e.g.}}
\newcommand{\id}{\mathrm{id}}

\DeclareMathOperator{\sign}{sign}
\DeclareMathOperator{\Tor}{Tor}

\newcommand{\be}{\begin{equation}}
\newcommand{\ee}{\end{equation}}
\newcommand{\bea}{\begin{equation} \begin{aligned}} \newcommand{\eea}{\end{aligned} \end{equation}}

\author[a,b]{Philip Boyle Smith,}
\author[a,b]{Marco Caramanti,}
\author[a,b]{Gabriel Cuomo,}
\author[a,b]{Michele Tortora,}
\author[c,d]{Yifan Wang}

\affiliation[a]{SISSA, Via Bonomea 265, 34136 Trieste, Italy}
\affiliation[b]{INFN, Sezione di Trieste, Via Valerio 2, 34127 Trieste, Italy}
\affiliation[c]{Center for Cosmology and Particle Physics, New York University, New York, NY 10003, USA}
\affiliation[d]{Institute for Advanced Study, Princeton, NJ 08540, USA}

\emailAdd{phboyle@sissa.it}
\emailAdd{mcaraman@sissa.it}
\emailAdd{gcuomo@sissa.it}
\emailAdd{mitorto@sissa.it}
\emailAdd{yw6417@nyu.edu}

\title{Monodromy defects, anomalies, and spontaneous symmetry breaking}

\abstract{Monodromy defects are defects along which open topological symmetry operators end, and are ubiquitous in statistical and quantum systems. 't Hooft anomalies constrain the realization of symmetries on monodromy defects and, in particular, can force their spontaneous breaking. We analyze in detail the implications of global anomalies in $3d$, particularly the time-reversal anomaly of Majorana fermions on the fermion parity twist defect, and test our findings in controlled models including free fermions and the Gross--Neveu fixed point at large $N$. For eight Majorana fermions, we show that symmetry breaking leads to exotic scattering off the defect, with outgoing excitations belonging to a twisted sector, as in the monopole scattering puzzle. Upon reducing on the transverse circle, the Maldacena--Ludwig boundary condition realizes this process. We also discuss applications to defects in QED$_3$-matter theories and QCD$_4$ with massless fermions. Finally, we argue that certain recently introduced crosscap defects can be interpreted as endpoints of fermion-parity monodromy lines and carry fractional spin determined by the anomaly in three dimensions.}

\begin{document}

\maketitle

\section{Introduction}

Defects play a key role in both quantum and statistical systems. In quantum field theory (QFT), they are described by extended operators. Topological defects, namely extended operators that can be freely deformed without affecting correlation functions, encode the (generalized) symmetries of the theory~\cite{Gaiotto:2014kfa,Chang:2018iay}. On the other hand, generic extended operators are non-topological and may exhibit rich dynamics. Non-topological defects arise, for instance, in the description of lattice impurities and interfaces in condensed-matter systems, heavy particles in gauge theories, and branes in holography.

In this work, we study a particularly interesting class of extended operators that lie at the intersection of the frameworks of topological and non-topological defects: \emph{monodromy defects} (also called \emph{twist defects}). Here one considers a theory with 0-form symmetry $G$, implemented by codimension-1 topological operators $U_g$ for $g \in G$. A monodromy defect for some $g \in G$ is then a defect in the twisted sector of $g$, or equivalently, a codimension-2 defect on which $U_g$ can end. An analogous procedure defines codimension-$(p+2)$ twist defects for $p$-form symmetries. For $p=d-2$, the monodromy defects are local operators. For the present work we will be interested mostly in monodromy defects for invertible $0$-form symmetries in $d>2$.

As the previous definition makes clear, monodromy defects are ubiquitous in QFT. They also arise naturally in condensed-matter systems as the low-energy description of lattice dislocations and disclinations. For instance, a dislocation induces a $\rU(1)$ monodromy for low-energy fermions near a Dirac cone in the lattice band structure~\cite{Barkeshli:2025cjs}.

An interesting property of monodromy defects is that, provided the symmetry implemented by $U_g$ acts faithfully on local operators, they are necessarily non-topological. In  particular, in conformal field theories (CFTs) they always define nontrivial defect conformal field theories (DCFTs). For a defect of dimension $k$ in spacetime dimension $d$, a DCFT is a defect that breaks the $d$-dimensional conformal group to the subgroup
\begin{equation}
    \SO(k+1,1) \times \SO(d-k) \subseteq \SO(d+1,1)\,.
\end{equation}

In general, it is not an easy task to study the dynamics of monodromy defects, especially in gapless theories, see \eg~\cite{Billo:2013jda,Gaiotto:2013nva,Yamaguchi:2016pbj,Cordova:2017mhb,Bianchi:2019sxz,Soderberg:2017oaa,Lauria:2020emq,Wang:2021lmb,Giombi:2021uae,Bianchi:2021snj,Kravchuk:2025evf,Shao:2025qvf,Copetti:2026ncv,Feng:2026rrk}. Intuitively, this is because the boundary conditions of the dynamical fields subject to the twist imposed by $U_g$ can be very nontrivial, even in free theories. In this paper we discuss a general non-perturbative constraint on twist defects in theories whose (spacetime and internal) symmetry group is subject to 't Hooft anomalies. In particular, anomalies enforce, in some cases, the \emph{spontaneous breaking} of the residual symmetry $C(g)$ that commutes with $g$. This means that defects invariant under $C(g)$ must necessarily have a degenerate ground state, \ie~they are \emph{non-simple}.

The argument supporting the above conclusion crucially relies on the topological surface attached to the monodromy defect. Connections between twist defects and 't Hooft anomalies have also been explored in recent works. In particular,~\cite{Copetti:2026ncv} obtained similar results, focusing primarily on internal symmetries. Related constraints were discussed in~\cite{Harder:2026csj} for defects charged under higher-form symmetries, again focusing on internal symmetries. As we will explain in the main text, the results of~\cite{Harder:2026csj} can be understood as a dual perspective on our analysis, obtained through gauging.

Compared to these works, our main contributions are twofold. First, we include spacetime symmetries in the symmetry group $C(g)$ commuting with $g$, with particular emphasis on discrete reflections such as time reversal and parity. Second, and relatedly, we explore several nontrivial applications of the general mechanism described above to interacting theories, focusing especially on CFTs. In particular, we find that in $2+1$ dimensions, monodromy defects for the fermion parity symmetry $(-1)^F$ retain a \emph{nontrivial memory} of the mod-$16$ global time-reversal anomaly~\cite{Witten:2015aba}. For instance, for a system of $N$ (possibly interacting) Majorana fermions, this anomaly enforces the spontaneous breaking of the transverse reflection symmetry $R$ by the defect boundary conditions when $N\not\equiv 0\mod 8$, a prediction that we verify both in the free theory and in the Gross--Neveu CFT. We also discuss applications to fractional Wilson lines in QED$_3$ with matter, which can be understood as twist defects for the topological $\rU(1)$ symmetry, and, in $3+1$ spacetime dimensions, to a defect analog of the Roberge--Weiss spontaneous breaking of charge conjugation symmetry in thermal QCD at imaginary chemical potential~\cite{Roberge:1986mm}. In \cref{tab:results}, we list the bulk theories, their symmetries, and the monodromy twists we consider in the following sections. 

As we will explain in the main text, the anomaly-enforced symmetry breaking mechanism at play here is closely analogous to the well-known problem of monopole operators in QED$_4$ with massless fermions. In that context, triangle anomalies (or, more precisely, the associated $2$-group structure~\cite{Cordova:2018cvg,Benini:2018reh}) imply that fermion-monopole scattering cannot preserve certain global symmetries~\cite{Callan:1982ac,Rubakov:1982fp}.\footnote{Physically, these are global symmetries of the low-energy QED$_4$ theory that are broken by the UV completion giving rise to monopole states.} In some cases this leads to exotic scattering phenomena, whereby an incoming single-particle state is converted into an outgoing state that admits no conventional multiparticle interpretation~\cite{Polchinski:1984uw}. Instead, the outgoing state belongs to a twisted Hilbert space and is attached to a topological surface connecting it to the defect~\cite{vanBeest:2023dbu}.

Remarkably, we find a $2+1$-dimensional analog of these phenomena for the $(-1)^F$ monodromy defect in a theory of eight free Majorana fermions. In this case, there is no obstruction to preserving transverse reflections alone, but a mixed internal-spacetime anomaly implies that no simple defect can preserve both the internal $\SO(8)$ symmetry and the reflection $R$. We study the scattering of a fermion off the defect with $R$-preserving boundary conditions and show that, just as in the monopole scattering problem, the outgoing state cannot be described as a conventional multiparticle state. 
Upon reduction on the transverse circle, the scattering event is governed by Maldacena--Ludwig boundary condition~\cite{Maldacena:1995pq} which relates the left- and right-moving $\mathfrak{so}(8)_1$ current algebras in the reduced theory by triality. An~incoming $s$-wave fermion in the vector representation $\mathbf{8}_v$ then reflects as a twist field in the chiral spinor representation $\mathbf{8}_s$. From the $2+1$-dimensional perspective, the outgoing state is accompanied by an infinite cloud of soft excitations. Our results suggest the possibility of realizing such exotic scattering phenomena experimentally in $2+1$-dimensional materials, potentially even in graphene, whose low-energy theory contains eight Majorana fermions.

Taken together, our results point at a deep connection between twist defects and 't Hooft anomalies. However, the constraints studied here are not sensitive to the full anomaly structure. For instance, as explained above, fermion-parity monodromy defects are constrained by the time-reversal anomaly only modulo $8$, even though the anomaly itself is valued modulo $16$. As a step toward establishing a more complete correspondence, we show that certain \emph{crosscap states}, defined as ground states of the theory in a crosscap geometry~\cite{Drukker:2026nvv}, admit an interpretation as endpoints of fermion-parity twist defects. Building on the results of~\cite{Tachikawa:2016cha}, we then argue that these states carry a fractional spin determined by the anomaly, thereby \emph{detecting the full anomaly}. This also provides a geometric interpretation of some of our results for the $(-1)^F$ monodromy defect. It would be interesting to understand whether this construction, and its relation to anomalies, can be generalized to other monodromy defects.

The rest of this paper is organized as follows. In~\cref{sec_general}, we explain how the boundary conditions on monodromy defects are constrained by 't Hooft anomalies and discuss the relation to higher-group symmetries. In~\cref{sec_Fermion_Parity_3d}, we present our main results for fermion-parity twist defects, deriving the anomaly constraints in full generality and exploring several applications. These include the connection with crosscaps in~\cref{subsec_anomaly_crosscap}, exotic scattering for eight Majorana fermions in~\cref{sec_N_majorana}, and the interacting Gross--Neveu CFT in~\cref{subsec_GN_model}, where we also study the dynamics of more general monodromy defects at large $N$. Finally, in~\cref{sec_continuous_monodromy}, we discuss further applications of our arguments to theories with continuous symmetries, including QED$_3$ with matter and four-dimensional theories with triangle anomalies. Several appendices complement the text with technical details.

\section{Anomaly reduction and spontaneous symmetry breaking on monodromy defects}\label{sec_general}

In this section we explain our main results in a generic setting. We fix a unitary relativistic quantum field theory (QFT) in $d$ spacetime dimensions, with an internal invertible 0-form symmetry $G$, for which we are interested in defining a monodromy defect for some element $g \in G$, as shown below:
\begin{equation}\label{eq_monodromyg}
\begin{tikzpicture}[baseline=2.5cm,line cap=round,line join=round]
\definecolor{crosscapBlue}{RGB}{48,84,232}
\definecolor{crosscapPink}{RGB}{237,66,116}
\definecolor{crosscapGray}{RGB}{83,90,106}
    \path[use as bounding box] (0,1) rectangle (8,5);
    \draw[crosscapPink,line width=1.3] (4+1.5,1+1.5) arc[start angle=0,end angle=180,x radius=1.5,y radius=0.5];
    \fill[color=crosscapBlue!10!white,opacity=0.9] (4,1) rectangle (8,4);
    \draw[crosscapGray,line width=1.9] (4,1) -- (4,4);
    \draw[crosscapPink,line width=1.3,decoration = {markings, mark=at position .7 with {\arrowreversed[scale=1.5]{stealth}}}, postaction=decorate] (4+1.5,1+1.5) arc[start angle=0,end angle=-180,x radius=1.5,y radius=0.5];
    \node[below left,crosscapPink] at (3,2) {$\gamma$};
    \node[below,crosscapGray] at (4,1) {$\D_g$};
    \node[below,crosscapBlue] at (4+2,1) {$U_g$};
\end{tikzpicture}
\end{equation}

\hfill \newline

\noindent Here $U_g$ is the codimension-1 topological operator implementing $g \in G$, and $\D_g$ is the (non-topological) codimension-2 monodromy defect we wish to define. The monodromy defect $\D_g$ is characterized by the fact that on any closed curve $\gamma$ whose linking number with $\D_g$ is $+1$, the background gauge field $A$ for the $G$ symmetry acquires a nontrivial holonomy
\begin{equation}\label{eq_holonomy}
    P\exp\left(i\oint_{\gamma} A\right)=g\,.
\end{equation}
As such, $\D_g$ imposes a singularity in the fields charged under $g$, and we must impose consistent boundary conditions on these fields as part of the data needed to specify $\D_g$. There may be many or no such boundary conditions. Thus for a given $g$, there may be many or no monodromy defects.\footnote{Here we give two elementary examples in 3d to illustrate this point. One example is a fractionally charged Wilson line in $3d$ Maxwell theory as a monodromy defect for the $\rU(1)_T$ global symmetry. Here Wilson lines of different charges $q$ may produce the same $\rU(1)_T$ monodromy $e^{2\pi i q}$. The second example is the 3d TQFT of two degenerate ground states that are exchanged under a $\bZ_2$ symmetry which does not admit any monodromy defects. This can also be understood from the conformal monodromy line in the Ising CFT upon mass deformation to the ordered phase. The monodromy line is confined in the IR due to the tensionful domain wall and thus decouples in the TQFT. More generally, such an absence of monodromy defects occurs when the TQFT admits a $(d-1)$-form symmetry that assigns nontrivial charges to the $0$-form symmetry operators (see related discussion around \eqref{extensioncharge}).}

Our primary interest is in the symmetry that a monodromy defect $\D_g$ preserves. The naïve answer is that $\D_g$ preserves the subgroup of the full symmetry group that leaves invariant the half-infinite surface supporting the topological operator $U_g$ in \eqref{eq_monodromyg}, up to topological deformations that do not displace its boundary. We denote this subgroup by
\begin{equation}
    C(g)=\{\, h \mid h \cdot U_g \sim U_g \,\}
\end{equation}
where $h$ ranges over both internal symmetries and spacetime symmetries. In particular, $C(g)$ contains the centralizer $C_G(g) \subseteq G$ of the element $g$, as well as possibly elements of the spacetime group that preserve the location of the defect, which may include discrete reflections. However, $C(g)$ is only the maximal possible symmetry that $\D_g$ can preserve; whether the group $C(g)$ is actually preserved depends on the precise boundary conditions imposed on the fields near $\D_g$, which may further break the symmetry.

To determine the possible boundary conditions at the core of the monodromy defect, we use the fact that the physics becomes effectively $(d-1)$-dimensional near $\D_g$. We consider a small punctured tubular neighborhood of the defect, which locally takes the form
\begin{equation}\label{eq_reduction}
    N(\D_g)\setminus \D_g \simeq \D_g \times (\bR^2\setminus\{0\})
    \simeq \D_g\times \rS^1_g\times \bR_{>0}\,,
\end{equation}
with $N(\D_g)$ the normal bundle of $\D_g$, and $\rS^1_g$ a circle carrying holonomy $g$ for the $G$ gauge field, which corresponds to the curve $\gamma$ in \eqref{eq_monodromyg}. The physics near $\D_g$ is then described by the dimensionally reduced theory obtained by compactifying on $\rS^1_g$. This theory propagates on the $(d-1)$-dimensional spacetime $\D_g \times \bR_{>0}$, with boundary $\D_g \times \{0\}$, and the different monodromy defects correspond to the different choices of boundary conditions one can place here.

For a subgroup $H \subseteq C(g)$, we say that the monodromy defect $\D_g$ \emph{explicitly breaks} $H$ if the boundary conditions imposed on the dimensionally reduced theory break $H$, viewing $H$ as a symmetry of the reduced theory. But even if the boundary conditions preserve $H$, we must further distinguish between simple defects, which admit a unique ground state, and non-simple defects, which decompose into direct sums of simple defects and therefore admit degenerate vacua. We say that $\D_g$ \emph{spontaneously breaks} $H$ if the boundary preserves $H$ but splits into simple summands that break $H$; such a defect can be thought of as hosting discrete degrees of freedom such that the symmetry is only preserved on average, after tracing out these degrees of freedom.\footnote{This definition is adequate for the spontaneous breaking of discrete symmetries. For continuous symmetries, locality requires the existence of Goldstone modes. These decouple for defects of dimension greater than two, while a defect version of the Coleman--Mermin--Wagner mechanism generically prevents the spontaneous breaking of continuous internal symmetries on defects of dimension two or lower~\cite{Metlitski:2020cqy,Cuomo:2023qvp}.} Finally, we say that $\D_g$ \emph{preserves} $H$ if it is invariant under $H$, simple, and furthermore RG-stable (under symmetry-preserving perturbations).

The question we would like to answer is: given a subgroup $H \subseteq C(g)$, does there exist a monodromy defect $\D_g$ that preserves $H$? In principle, to answer this question, one would need to classify all simple $H$-symmetric boundary conditions for the dimensionally reduced theory. But classifying boundary conditions is in general a hopelessly intractable problem, even for the simplest theories such as free fermions in $d=2$ dimensions, due to the possibility of arbitrary boundary interactions. Instead, we will use anomalies to show that the answer is sometimes no. To do this we make use of the powerful relation between 't Hooft anomalies and boundaries \cite{Jensen:2017eof,Thorngren:2020yht}, which states that if the symmetry $H$ of the reduced theory has a 't Hooft anomaly, then it admits no simple $H$-symmetric boundary conditions, which rules out the existence of monodromy defects preserving $H$.

\subsection{Physical argument}

To make the above program fly, we will need to understand how to obtain the anomaly of the symmetry $C(g)$ of the dimensionally reduced theory. Let us first illustrate the idea in simple terms. Suppose the $d$-dimensional theory has an anomaly specified by a $(d+1)$-dimensional anomaly theory $\cI_{d+1}$. It is convenient to consider the $d$-dimensional anomaly theory obtained by reducing the bulk anomaly $\cI_{d+1}$ on the linking circle $\rS^1_g$ and restricting to backgrounds compatible with the defect symmetry group $C(g)$. This process maps the bulk anomaly to a new anomaly
\begin{equation}\label{eq: anomaly map}
    \cI_{d+1}
    \quad \xmapsto{\rS^1_g} \quad
    \cI^{(g)}_d\, .
\end{equation}
Both of these anomalies may involve internal symmetries, spacetime symmetries, or both.

According to \eqref{eq_reduction}, the invertible theory $\cI^{(g)}_{d}$ encodes the anomaly of the symmetry $C(g)$ of the dimensionally reduced theory. A nontrivial anomaly is known to obstruct the existence of simple symmetry-preserving boundary conditions \cite{Thorngren:2020yht}. Therefore, if
\begin{equation}
    \cI^{(g)}_d\neq 1\,,
\end{equation}
then the monodromy defect $\D_g$ cannot be both simple and invariant under $C(g)$. In other words, a nontrivial reduced anomaly enforces the spontaneous breaking of $C(g)$ on the defect. Similar statements can be made for subgroups $H \subseteq C(g)$ by restricting the anomaly to $H$.

Furthermore, perturbative anomalies obstruct the existence of symmetry-preserving boundary conditions completely, even non-simple ones. This was shown for abelian symmetries in two dimensions and non-abelian symmetries in any dimension, but is expected to hold more generally outside of pathological cases \cite{Jensen:2017eof}. Therefore, the condition
\begin{equation}
    \Phi(\cI_d^{(g)})\neq 0\,,
\end{equation}
where $\Phi$ represents the perturbative part of the anomaly, or anomaly polynomial, enforces explicit breaking of $C(g)$ on the defect.

\subsection{Anomaly reduction}

To describe more precisely how the reduced anomaly theory $\cI_d^{(g)}$ is constructed, we will first need to review some basic facts about anomalies. Our starting quantum field theory is assumed to have (a possibly trivial) internal symmetry $G$, in addition to possibly discrete spacetime symmetries. It may also be fermionic or bosonic. All these details can be packaged up into an object $\xi$ known as a \emph{tangential structure}, which encodes the symmetry type of the theory. The tangential structure determines the type of backgrounds that we may couple the theory to in Euclidean signature. For example, a bosonic theory with internal symmetry $G$ has tangential structure $\xi = \SO \times G$, reflecting the fact that the theory can be placed on any oriented Riemannian manifold with a background $G$ gauge field. More generally a theory with symmetry type $\xi$ can be placed on a $\xi$-manifold.

The anomaly of the $d$-dimensional theory is then captured by a unitary invertible $(d+1)$-dimensional phase $\cI_{d+1}$ also of symmetry type $\xi$, up to continuous deformations. This corresponds to the classical notion of \emph{anomaly inflow}, in which we can view the anomaly of the $d$-dimensional theory as being canceled by placing it on the boundary of the bulk theory $\cI_{d+1}$, and more formally states that the partition function $Z[M_d]$ of the physical theory on a given background $\xi$-manifold $M_d$ is not canonically a complex number but rather an element of the 1-dimensional Hilbert space of the bulk theory $\cH_{\cI_{d+1}}[M_d] \cong \bC$ on the spatial slice manifold $M_d$. The reason we had to say ``up to continuous deformations'' is because anomalies derive their power from their rigidity, which allows them to be matched under RG flow, hence invertible phases which can be continuously deformed into each other represent the same anomaly.

The possible invertible phases $\cI_{d+1}$ have been completely classified by mathematicians, and form the cobordism group $\mho^{d+2}_\xi(\pt)$.\footnote{The notation and name used for these groups varies wildly in the literature. To fix our conventions, we define cobordism groups (whose elements are anomalies) to be $\mho^n_\xi(\pt) = [MT\xi, \Sigma^nI_\bZ]$, and bordism groups (whose elements are manifolds up to bordism) to be $\Omega_n^\xi(\pt) = \pi_n(MT\xi)$. We shall not need any of the details of these definitions in this paper, but the standard reference for them is \cite{Freed:2016rqq}.} The facts so far are summarized by the relations
\begin{equation}
\begin{aligned}
    \begin{Bmatrix}
        \text{\footnotesize anomalies of unitary $d$-dimensional} \\
        \text{\footnotesize theories with symmetry type $\xi$}
    \end{Bmatrix}
    \; &= \;
    \left.
    \begin{Bmatrix}
        \text{\footnotesize unitary invertible $(d+1)$-dimensional} \\
        \text{\footnotesize phases with symmetry type $\xi$}
    \end{Bmatrix}
    \right/
    \text{\footnotesize deformations}
    \\[.3em]
    &= \;
    \mho^{d+2}_\xi(\pt)\,.
\end{aligned}
\end{equation}
In practice, these groups may be calculated using the short exact sequence
\begin{equation}\label{eq_cobordism_ses}
    0 \longrightarrow \Hom(\Tor\Omega_{d+1}^\xi(\pt), \rU(1)) \longrightarrow \mho^{d+2}_\xi(\pt) \xrightarrow{\Phi_{d+2}} \Hom(\Omega_{d+2}^\xi(\pt), \bZ) \longrightarrow 0\,,
\end{equation}
which builds them out of the bordism groups $\Omega_n^\xi(\pt)$ of $n$-dimensional manifolds with $\xi$-structure, which mathematicians often know how to calculate in low dimensions. The physics of this sequence is that a general anomaly theory $\cI_{d+1}$ consists of a perturbative part and a non-perturbative (global) part. The perturbative part describes how the partition function $Z_{\cI_{d+1}}[M_{d+1}]$ responds to continuous deformations of the background $\xi$-manifold $M_{d+1}$. Under such a change from $M_{d+1}$ to $M_{d+1}'$, represented by a bordism $\partial X_{d+2} = M_{d+1}' - M_{d+1}$ over which all the relevant structures extend, the change in the partition function is captured by the integral of an anomaly polynomial $\Phi_{d+2}(\cI_{d+1})$ over $X_{d+2}$:
\begin{equation}\label{eq_trivialdeformation}
    Z_{\cI_{d+1}}[M_{d+1}'] = Z_{\cI_{d+1}}[M_{d+1}] \, \exp\!\left(2\pi i\int_{X_{d+2}} \Phi_{d+2}(\cI_{d+1})\right)\,.
\end{equation}
For this expression to be well-defined, the anomaly polynomial must have integral periods on any \emph{closed} $\xi$-manifold $M_{d+2}$. Such anomaly polynomials $\Phi_{d+2}(\cI_{d+1})$ are classified by the right-hand group of \eqref{eq_cobordism_ses}. On the other hand, if the perturbative anomaly vanishes, then \eqref{eq_trivialdeformation} states that the anomaly theory $\cI_{d+1}$ is a bordism invariant on $(d+1)$-dimensional $\xi$-manifolds, hence given by the left-hand group in \eqref{eq_cobordism_ses}, where we also inserted a ``Tor'' to remove $\bZ$ factors from the bordism group, hence $\rU(1)$ factors from the cobordism group, since these would represent continuous deformations which we have argued must be modded out.

Returning to our monodromy defect, the presence of $\D_g$ breaks the full symmetry group of the $d$-dimensional theory (as encoded by the tangential structure $\xi$) down to the subgroup which preserves the location of the defect and the fact that the defect is in the twisted sector of $g \in G$. We denote this subgroup $C(g)$. This subgroup survives dimensional reduction and, together with the $(d-1)$-dimensional rotational symmetry, becomes a symmetry of the dimensionally reduced theory, encoded by a new tangential structure $\xi(g)$. Note that $\xi(g)$ encodes the most general background of the $d-1$-dimensional theory inherited from the $d$-dimensional tangential structure $\xi$.

The catch is that $C(g)$ may be realized differently on the two theories: upon reducing from $d$ to $d-1$ dimensions, spacetime symmetries may transmute into spacetime symmetries, internal symmetries, or both. (By contrast, internal symmetries always stay internal.) Thus $\xi(g)$ is in general different from and not in a naïve sense a sub-symmetry of $\xi$.

With this background in place, we are now ready to describe the construction of  the reduced anomaly theory $\cI^{(g)}_d \in \mho_{\xi(g)}^{d+1}(\pt)$ from $\cI_{d+1} \in \mho_\xi^{d+2}(\pt)$. For a background $d$-dimensional manifold $M_d$ with $\xi(g)$-structure, we may construct a $(d+1)$-dimensional manifold $M_{d+1}$ with $\xi$-structure by forming the \emph{twisted circle fibration}
\begin{equation}
    \rS^1_g \longrightarrow M_{d+1} \longrightarrow M_d\,,
\end{equation}
where each fiber $\rS^1_g$ carries a $G$ gauge field with holonomy $g$. In theories with fermions, it also carries antiperiodic boundary conditions for the fermions. Let us denote this construction by the map $F_g : M_d \mapsto M_{d+1}$. Then the reduced anomaly theory $\cI^{(g)}_d$ is given by the pullback $F_g^*(\cI_{d+1})$,\footnote{More formally, given two tangential structures one has a notion of a morphism $\xi \to \xi'$ of degree $n$. The reduction on the linking circle $\rS^1_g$ gives a morphism of tangential structures $\xi(g) \to \xi$ of degree 1. This leads to a map of spectra $\Sigma MT\xi(g) \to MT\xi$, hence compatible maps $\Omega^{\xi(g)}_d(\pt)\to\Omega^\xi_{d+1}(\pt)$ on bordism and $\mho_\xi^{d+2}(\pt)\to\mho_{\xi(g)}^{d+1}(\pt)$ on cobordism, which are what we called $F_g$ and $F_g^*$ above.} or equivalently
\begin{equation}\label{eq_Id_reduction}
    \cI^{(g)}_d[M_d] \coloneqq \cI_{d+1}[M_{d+1}]\,.
\end{equation}
To motivate this construction, we can consider the example $\xi = \SO \times G$ from earlier, meaning we start with a bosonic theory with symmetry $G$. Then the reduced theory is a bosonic theory with symmetry $C_G(g)$, \ie~$\xi(g) = \SO \times C_G(g)$. Given a background manifold of this type, which is an oriented manifold $M_d$ with a $C_G(g)$ gauge field, we may form the direct product $M_{d+1} = \rS^1_g \times M_d$. Since $g$ and $C_G(g)$ commute, this comes with a well-defined $G$ gauge field. Thus in this case $F_g(M_d) = \rS^1_g \times M_d$ is simply the direct product, and \eqref{eq_Id_reduction} is the naïve circle reduction.

More generally, spacetime symmetries in $C(g)$ may act nontrivially on the transverse plane and hence on the linking circle. For instance, a reflection may reverse the orientation of $\rS^1_g$. In this case, in the presence of a nontrivial $\xi(g)$ structure on $M_d$, the linking circles need not form a trivial product $\rS^1\times M_d$, but rather a possibly twisted circle bundle
\begin{equation}
    \rS^1\longrightarrow M_{d+1}
    \longrightarrow
    M_d\,.
\end{equation}
The $d$-dimensional background $M_d$ determines both the geometry of this bundle and the background fields of the original theory on its total space $M_{d+1}$, with fixed holonomy $g$ for the internal $G$ symmetry along each fiber.\footnote{Naturally, the reduction of anomalies over nontrivial twisted circle bundles has also nontrivial applications in the context of thermal partition functions of QFTs and supersymmetric indices, see \eg~\cite{Banerjee:2012iz,DiPietro:2014bca,Ohmori:2021dzb}.}

Evaluating $\cI_{d+1}$ on this circle bundle as in~\eqref{eq_Id_reduction} gives the anomaly of the $g$-twisted reduced theory. The induced homomorphism on anomaly groups is
\begin{equation}\label{eq:linking-circle-anomaly-map}
    F_g^*\colon \mho_{\xi}^{d+2}(\pt) \longrightarrow \mho_{\xi(g)}^{d+1}(\pt)\,,
    \qquad \cI_{d+1} \longmapsto \cI_d^{(g)}\,.
\end{equation}

\subsection{Comparison with the Smith map}\label{sec_smith}

Let us comment on the relation between the circle anomaly reduction~\eqref{eq_Id_reduction} and the Smith map studied in~\cite{Hason:2020yqf,Debray:2023ior}. Both are homomorphisms between anomaly groups that describe how defects probe bulk anomalies, but their maps on symmetry backgrounds run in opposite directions. The Smith construction starts with a background manifold $M_{d+1}$ for the bulk anomaly theory $\cI_{d+1}$ and passes to a submanifold with its induced background encoding the defect symmetry. The map $F_g$ instead starts with a background $M_d$ for the reduced anomaly theory $\cI_d^{(g)}$ and produces $M_{d+1}$ as a circle fibration over $M_d$ with holonomy $g$ around each fiber. Thus the Smith map sends a defect anomaly to a bulk anomaly, while $F_g^*$ sends a bulk anomaly to the anomaly of the reduced theory.

The two relations also have different physical uses. The circle reduction $F_g^*$ in~\eqref{eq:linking-circle-anomaly-map} applies whether the $d$-dimensional bulk is gapped or gapless.\footnote{For a bosonic theory with finite internal symmetry and a product geometry involving a circle, $F_g^*$ can be obtained from the index map of~\cite{Debray:2023ior} applied to the bulk anomaly theory with holonomy $g$ around the circle. } It gives the $d$-dimensional anomaly theory of the $g$-twisted $(d-1)$-dimensional bulk and constrains the boundary condition that describes the monodromy defect. On the other hand, when a deformation gaps the bulk into invertible phases away from a general defect, the Smith map reconstructs the bulk anomaly from the anomaly of the modes confined to the defect. For instance, in a $3d$ theory of interacting Majorana fermions with $T^2=(-1)^F$, the gravitational anomaly and the unitary $\bZ_2$ anomaly of the $T$-breaking domain wall together determine the full $\bZ_{16}$ bulk anomaly~\cite{Hason:2020yqf}.\footnote{In the $\bZ_{16}$ example, the Smith map is surjective and distinct wall anomalies can give the same bulk anomaly \cite{Hason:2020yqf}. The classical Smith isomorphism $\widetilde{\mho}^n_\Spin(B\bZ_2) \cong \mho^{n-1}_{\Pin^-}(\pt)$ applies to an ordinary unitary $\bZ_2$ and its real sign representation $\rho=\sigma$. Each bulk anomaly that vanishes upon forgetting this $\bZ_2$ then corresponds to a unique domain wall anomaly~\cite{Hason:2020yqf}.}

To define the Smith map, we choose a background field $\zeta$ on $M_{d+1}$ transforming in a real $k$-dimensional representation $\rho$. In a physical realization, $\zeta$ can be a spacetime-dependent coupling, such as a mass, or an order parameter. For a generic configuration of $\zeta$, the locus where all its $k$ components simultaneously vanish defines a codimension-$k$ submanifold of $M_{d+1}$. Physically, this construction describes, for instance, a domain wall across which a real mass changes sign ($k=1$), or a vortex around which a complex order parameter winds ($k=2$). Evaluating the defect anomaly theory $\alpha$ on this zero set defines the bulk anomaly $\mathrm{Def}_\rho(\alpha)$. On the other hand when $\zeta$ is everywhere nonzero, its direction parametrizes a family of theories over the sphere ${\rm S}^{k-1}$. The restriction of the bulk anomaly to such backgrounds defines the residual family anomaly~\cite{Debray:2023ior,Cordova:2019jnf,Cordova:2019uob}. A bulk anomaly lies in the image of the Smith map precisely when its residual family anomaly vanishes. This vanishing is necessary for a corresponding symmetry-compatible family of invertible gapped phases over the sphere.

Whenever the bulk anomaly lies in the image of the Smith map, we can use the Smith construction to compute its circle reduction in terms of the defect anomaly. For $k=1$, the zero set of $\zeta$ is a domain wall configuration, that may have several disconnected components in general. For example, if the two signs of a mass give distinct invertible gapped phases, a mass profile that changes sign defines a domain wall whose anomaly matches the jump in their topological response~\cite{Hason:2020yqf,Witten:2019bou}. Suppose that $\cI_{d+1}=\mathrm{Def}_\rho(\alpha)$ and choose a background $M_d$ for the reduced anomaly theory. We first construct the circle fibration $F_g(M_d)$, with holonomy $g$ around each fiber. On this $(d+1)$-dimensional manifold, we choose a generic background field $\zeta$ transforming in $\rho$ and denote its zero set by $\zeta^{-1}(\{0\})$. The Smith construction then expresses the bulk anomaly evaluated on $F_g(M_d)$ in terms of the defect anomaly on the zero locus of $\zeta$ in the presence of the twist. Thus
\begin{equation}\label{eq:smith-circle-composition}
    \big(F_g^*\mathrm{Def}_\rho(\alpha)\big)[M_d]
    = \cI_{d+1}[F_g(M_d)]
    = \alpha[\zeta^{-1}(\{0\})]\,.
\end{equation}
When the Smith map is surjective,~\eqref{eq:smith-circle-composition} applies to every bulk anomaly. In \cref{sec_Pin+}, we will use the $T$-breaking domain wall description~\cite{Hason:2020yqf} of the $\bZ_{16}$ time-reversal anomaly for $\Pin^+(3)$ symmetry to compute its reduction on the circle with fermion-parity holonomy $g=(-1)^F$.

\subsection{Comments on anomaly constraints on monodromy defects and generalizations}

A few comments are in order. First, for the identity element $g=e$, the reduced anomaly theory is trivial $\cI^{(e)}_{d}=1$, compatibly with the existence of the trivial defect.

In conformal theories, one is often interested in straight or circular defects. In this case, it is possible to perform a Weyl rescaling $\bR^d\rightarrow\AdS_{d-1}\times \rS^1$, with the defect sitting at the boundary of the $(d-1)$-dimensional hyperbolic space. The anomaly $\cI^{(g)}_{d}$ manifests itself therefore as an obstacle towards symmetry-preserving boundary conditions at the asymptotic boundary of $\AdS_{d-1}$.

Note that our arguments require us to consider a one-dimensional reduction of the bulk anomaly $\cI_{d+1}$. Since perturbative anomalies only exist in even spacetime dimensions, and a non-perturbative anomaly cannot produce a perturbative one upon dimensional reduction,\footnote{This is because, as explained above, reduction defines a homomorphism between the abelian groups of invertible anomaly theories. Consequently, an anomaly of finite order $n$ reduces to an anomaly whose order divides $n$, possibly the trivial anomaly.} we are necessarily dealing with discrete and spacetime symmetries, \ie~$\Phi(\cI^{(g)}_d)=0$. As a result, the calculation of the relevant anomaly $\cI_d^{(g)}$ is rather subtle in many cases of interest. This comment also implies that our arguments do not obstruct the existence of non-simple symmetry-preserving defects; rather, the anomaly enforces the \emph{spontaneous breaking} of discrete symmetries by the defect. We will discuss explicitly some examples involving non-perturbative global anomalies in three spacetime dimensions.

We also remark that arguments analogous to the ones presented above apply to $p$-form symmetry monodromy defects, which are codimension-$(p+2)$. In that case a punctured tubular neighborhood of $\D_g$ is locally of the form
\begin{equation}\label{eq_reduction_2}
    N(\D_g)\setminus \D_g \simeq \D_g \times (\bR^{p+2}\setminus\{0\})
    \simeq \D_g\times \rS^{p+1}\times \bR_{>0}\,,
\end{equation}
where the $\rS^{p+1}$ links the defect and is equipped with the prescribed holonomy. The relevant anomaly theory is therefore $d-p$-dimensional, $\cI^{(g)}_{d-p}$ and is obtained upon reducing the bulk anomaly over the $\rS^{p+1}$. Note that for even $d$ and $d-p-1$, perturbative anomalies may provide an obstruction towards symmetric boundary conditions if $\Phi(\cI^{(g)}_{d-p})\neq 0$, enforcing the explicit breaking of the symmetry by $\D_g$. Note also that when $p+2=d$, the monodromy defect becomes a local operator at which a topological symmetry line terminates. In this case, the reduced anomaly $\cI^{(g)}_2$ implies that the corresponding states transform projectively under $C(g)$, as familiar from the study of anomalies in quantum mechanics. In this work, we focus on extended defects and will not discuss such local endpoints further.

Finally, we would like to remark that monodromy defects may also break, explicitly or spontaneously, the symmetry group $C(g)$ for dynamical reasons, not enforced by anomalies. For instance, a non-simple symmetry preserving defect may not be RG stable, as discussed in~\cite{Lanzetta:2025xfw}. Anomalies therefore provide a sufficient condition for spontaneous or explicit symmetry breaking, but are not necessary.

\subsection{Relation with two-groups, monopoles, and exotic scattering}\label{sec_2group}

There is a useful dual perspective on the symmetry breaking discussed above. Suppose that the monodromy element $g$ belongs to a finite Abelian subgroup $A\subseteq G$ which can be gauged. Gauging $A$ produces a dual $(d-2)$-form symmetry $\widehat A^{(d-2)}$, where $\widehat A=\operatorname{Hom}(A,\rU(1))$ is the Pontryagin dual of $A$. Under this gauging, an $A$-monodromy defect becomes a defect charged under $\widehat A^{(d-2)}$: linking the defect with the topological operator associated with a character $\chi\in\widehat A$ produces the phase $\chi(g)$. The anomaly of the original theory may imply that, after gauging $A$, the dual higher-form symmetry and a surviving $0$-form symmetry $H\subseteq C_G(g)$ do not form a direct product, but instead combine into a nontrivial higher-group symmetry~\cite{Tachikawa:2017gyf,Benini:2018reh,Cordova:2018cvg}. It was recently pointed out that, under suitable conditions, defects charged under the higher-form symmetry cannot be invariant under the $0$-form symmetry~\cite{Harder:2026csj}. We now explain how this statement follows from the anomaly argument discussed above.

To make this connection explicit, consider a theory with a bulk anomaly which, upon restriction to $A\times H$ with $A$ and $H$ Abelian, takes the form
\begin{equation}
    \cI_{d+1}
    =
    \exp\!\left(
    2\pi i\int_{Y_{d+1}}
    \left\langle a,e(A_H)\right\rangle
    \right)\,,
\end{equation}
where $a$ is the background gauge field for $A$, $A_H$ is the background for $H$, and
\begin{equation}
   e(A_H)\in Z^d(Y_{d+1},\widehat A)\,.
\end{equation}
Here $\langle\cdot,\cdot\rangle$ denotes the natural pairing between $A$ and its Pontryagin dual $\widehat A$. For a fixed $A$ monodromy $g$, reduction on the linking circle gives the $H$ anomaly
\begin{equation}\label{eq_dual_anomaly}
    \cI_d^{(g)}[Y_d]
    = \cI_{d+1}[\rS^1_g \times Y_d]
    =
    \exp\!\left(
    2\pi i\int_{Y_d}
    \left\langle g,e(A_H)\right\rangle
    \right)\,.
\end{equation}
After gauging $A$, the anomaly above implies that the surviving $0$-form symmetry $H$ and the dual $(d-2)$-form symmetry $\widehat A^{(d-2)}$ combine into a higher-group symmetry~\cite{Tachikawa:2017gyf,Benini:2018reh,Cordova:2018cvg}. Denoting by $B$ the background for $\widehat A^{(d-2)}$, this structure is encoded by the modified flatness condition
\begin{equation}
    \delta B=e(A_H)\,.
\end{equation}
Thus the same class $[e]$ that determines the anomaly induced by an $A$ monodromy becomes, after gauging $A$, the extension class of the higher-group symmetry.

Our argument therefore implies that the defect charged under $\widehat A^{(d-2)}$ obtained from the $g$-monodromy defect spontaneously breaks $H$ whenever the reduced anomaly~\eqref{eq_dual_anomaly} is nontrivial, namely when
\begin{equation}
    \langle g,[e]\rangle\neq 0
    \qquad\text{in}\qquad
    H^d(BH,\rU(1))\,.
    \label{extensioncharge}
\end{equation}
From the higher-group perspective, this condition states that evaluating the extension class on the charge of the defect produces a nontrivial $H$ anomaly~\cite{Harder:2026csj}.

The relation with higher-group symmetries suggests an interesting parallel with the monopole scattering problem in four-dimensional gauge theories. Indeed, in Abelian gauge theories, a global $0$-form symmetry $H$ may combine with the magnetic $\rU(1)$ $1$-form symmetry into a nontrivial $2$-group. A magnetic monopole is a 't Hooft line charged under the latter, and the obstruction to preserving $H$ on the monopole worldline can be understood by a simple anomaly argument. Schematically, a perturbative mixed anomaly of the form $d\star J_H\sim F_{\rm EM}\wedge F_H$ reduces, upon integrating over the $\rS^2$ surrounding a monopole, to $d\star j_H\sim m F_H$, where $m$ is the magnetic charge~\cite{Brennan:2021ewu,Aharony:2023amq,vanBeest:2023dbu}. This is a self-anomaly for $H$ in the reduced $2d$ theory, which obstructs an $H$-preserving boundary condition at the monopole. Thus, the breaking of $H$ by a simple 't Hooft line follows from the same mechanism as for the monodromy defects considered here.

In the monopole scattering problem, the breaking of symmetries at the monopole core sometimes leads to exotic scattering processes~\cite{vanBeest:2023dbu}. Recall that, in QED$_4$, a massless left-handed Weyl fermion of electric charge $q$ gives rise, in the presence of a 't Hooft line of magnetic charge $m>0$, to $|q|m$ modes with no centrifugal barrier, which are purely incoming for positive $q$ and outgoing for negative $q$. Upon a Weyl rescaling $\bR^4\rightarrow \AdS_2\times \rS^2$ and reduction over the $\rS^2$ surrounding the monopole, these become massless chiral fermions in $\AdS_2$, with the monopole described by a boundary condition. If the incoming and outgoing fermions carry different quantum numbers under the symmetries preserved by the monopole, they cannot be reflected into each other when scattering off the monopole by charge conservation. Instead, the scattering necessarily involves exotic outgoing excitations belonging to twisted sectors, associated with topological surfaces ending on the monopole~\cite{vanBeest:2023dbu} (see also~\cite{Antinucci:2026uuh,Ueda:2025ecm} for a discussion of analogous phenomena in $2d$). 
For instance, for four complex $2d$ radial fermions, the Maldacena--Ludwig boundary condition~\cite{Maldacena:1995pq} maps an incoming vector fermion to an outgoing spinor twist field (see around \eqref{eq_ML_outgoing_spinor} for a review). In \cref{sec_N_majorana} we explain how this same boundary condition describes the $s$-wave of eight free Majorana fermions at a reflection-preserving $(-1)^F$ monodromy defect in $3d$. 

\begin{table}[!htb]
  \centering
  \small
  \setlength{\tabcolsep}{3.5pt}
  \setlength{\aboverulesep}{0pt}
  \setlength{\belowrulesep}{0pt}
  \renewcommand{\arraystretch}{1.36}
  \newcommand*{\columndivider}{\color{black!45}\vrule width 0.35pt}
  \begin{tabularx}{\linewidth}{@{}c !{\columndivider}>{\centering\arraybackslash}X
    !{\columndivider}c !{\columndivider}c !{\columndivider}c@{}}
    \toprule
    $d$ & {Bulk theory} &  {Symmetry} ${\xi}$ & {Twist} & {Section} \\
    \midrule
    \multirow{6}{*}[-.65em]{3} & Majorana fermion
      & $\Pin^+$ & $(-1)^F$ & \ref{sec_Pin+}, \ref{sec_1maj} \\
      & Majoranas enriched by $C$
      & $\Pin^+ \times \bZ_2^C$ & $(-1)^F$ & \ref{sec_Pin+Z2} \\
      & Dirac fermion
      & $(\Pin^+ \times \mathrm{O}(2))/\bZ_2$
      & $\rU(1)$ & \ref{subsec_dirac} \\
      & $N$ Majorana fermions
      & $(\Pin^+ \times \mathrm{O}(N))/\bZ_2$
      & $(-1)^F$ & \ref{sec_N_majorana} \\
      & Gross--Neveu model
      & $(\Pin^+ \times \mathrm{O}(N))/\bZ_2$
      & $\rU(1)$ & \ref{subsec_GN_model} \\
      & QED$_3$ with $N_f$ Dirac fermions
      & $\SO \times \dfrac{\mathrm{SU}(N_f) \times \rU(1)_T}{\bZ_{N_f}} \rtimes \bZ_2^C$
      & $\rU(1)_T$ & \ref{subsec_QED3} \\[1em]
    \midrule
    \multirow{2}{*}[-.65em]{4} & Weyl fermion
      & $\Pin^{\tilde c\,+} = (\Pin^+ \ltimes \rU(1))/\bZ_2$
      & $\rU(1)$ & \ref{subsec_u1_4d} \\
      & Massless QCD
      & $\left(\Pin^+ \ltimes
          \dfrac{\mathrm{SU}(N_f)_L \times \mathrm{SU}(N_f)_R \times \rU(1)_B}
               {\bZ_{N_f}}\right)\!/\bZ_2$
      & $\rU(1)_B$ & \ref{subsec_QCD} \\[1em]
    \bottomrule
  \end{tabularx}
  \caption{Examples of monodromy defects in $d$-dimensional bulk theories with symmetry structure $\xi$ considered in the paper. The twist is either fermion parity $(-1)^F$ or an element of the indicated continuous subgroup.}
  \label{tab:results}
\end{table}

\section{Fermion parity monodromy and time-reversal anomaly in \texorpdfstring{$3d$}{3d}}\label{sec_Fermion_Parity_3d}

In this section we discuss parity-invariant fermionic theories in $d=3$ spacetime dimensions. In particular, we apply the general construction of the previous section to monodromy defects for fermion parity $(-1)^F$, which exists universally in these theories. Models of interest include free fermions and several interacting CFTs, such as the Gross--Neveu model, where these defects arise as the low-energy limit of lattice dislocations and disclinations \cite{Barkeshli:2025cjs}. We will analyze in particular the consequences of the $\bZ_{16}$ time-reversal anomaly of Majorana fermions for fermion-parity monodromy defects in these theories~\cite{Witten:2015aba}.

Our main physical results for the $(-1)^F$ monodromy defect $\D_{(-1)^F}$ in systems of $N$ free or interacting Majorana fermions can be summarized as follows:
\begin{itemize}
\item For $N\not\equiv 0 \pmod{8}$, $\D_{(-1)^F}$ must break the reflection symmetry $R$ in the transverse direction. When $N\not\equiv 0 \pmod{2}$, time-reversal symmetry $T$ along the defect is also broken.
\item For theories invariant under an internal $\bZ_2^C$ symmetry that flips the sign of $k$ Majorana fields, the product symmetry $CR$ is broken when $N-2k\neq 0\mod 8$. Additionally, $R$ and $C$ cannot be both preserved unless $k= 0\mod 4$.
\end{itemize}
See \cref{tab:Majorana_symmetry_breaking} for a summary.

\begin{table}[t]
\centering
\begin{tabular}{cc}
\toprule
Symmetry & Condition for anomaly-enforced breaking \\
\midrule
$R$ & $N\not\equiv 0\pmod 8$ \\
$T$ & $N\not\equiv 0\pmod 2$ \\
$CR$ & $N-2k\not\equiv 0\pmod 8$ \\
both $R$ and $C$ & $k\not\equiv 0\pmod 4$ \\
\bottomrule
\end{tabular}
\caption{Anomaly constraints on the symmetries preserved by
the fermion-parity monodromy defect $\D_{(-1)^F}$
in theories of $N$ Majorana fermions. The internal
$\bZ_2^C$ symmetry flips the sign of $k$ fermions.}
\label{tab:Majorana_symmetry_breaking}
\end{table}

Note that when $C$ flips an odd number of Majorana fermions, the above results imply that $\D_{(-1)^F}$ breaks $CR$ when $N\neq 2\mod 4$ and that $R$ and $C$ are never both preserved. Additionally, by choosing $k=2$ for instance, we infer that, in a theory invariant under continuous $\SO(N)$ rotations of the fermion fields, the $\SO(N)$ symmetry group is broken by the boundary conditions on $\D_{(-1)^F}$ if $R$ is preserved. 

In this section we also review the bordism groups encoding the anomalies of systems with various spacetime symmetries, in both $2$ and $3$ spacetime dimensions. Additionally, we discuss dynamical aspects of the fermion-parity defect, as well as more general monodromy defects for a global $\rU(1)$ symmetry containing $(-1)^F$ as its central element, both for free fermions and in the Gross--Neveu CFT, including their defect operator spectra.

The rest of this section is organized as follows. In \cref{subsec_3d_general} we discuss the general mathematical setup, including a review of the relevant symmetry groups and their anomalies, and a detailed discussion of the anomaly-reduction calculation. This section will be rather detailed in order to illustrate the general mathematical methodology. Readers mostly interested in applications to CFTs may skip this subsection. In \cref{subsec_3d_free} we exemplify the abstract discussion by studying monodromy defects for free fermions. Since free fermions realize the main symmetries and anomalies of interest, and since anomalies are robust under the introduction of interactions, the free-fermion analysis also provides an alternative derivation of our main results. Finally, in \cref{subsec_GN_model} we discuss the realization of the above constraints, as well as more general aspects of monodromy defects, in the interacting Gross--Neveu CFT, which we solve explicitly in the large-$N$ limit. Readers primarily interested in the general mathematical structure and anomaly constraints may skip this last subsection.

\subsection{General considerations}\label{subsec_3d_general}

To determine the fate of symmetries in the presence of a fermion-parity monodromy defect, we proceed in three steps:
\begin{itemize}
    \item identify the symmetry structure of the $3d$ bulk theory and the corresponding $2d$ symmetry structure obtained by reduction on the linking circle;
    \item determine the anomaly groups associated with the corresponding tangential structures;
    \item construct the homomorphism from the $3d$ anomaly group to the $2d$ anomaly group induced by the anomaly-reduction procedure discussed in \cref{sec_general}.
\end{itemize}
Before specifying to the symmetry group of interest, we recall a few general facts about spacetime symmetries in fermionic theories. Further details can be found, \eg, in \cite{Witten:2015aba,Freed:2016rqq}.

A fermionic theory enjoys by construction a $\bZ_2$ $0$-form symmetry referred to as fermion parity and denoted by $\bZ_2^{F}$. This symmetry, whose generator can be written as $(-1)^F$, acts by a minus sign on fermionic operators and trivially on bosonic operators. Here $F$ denotes the fermion number, and the operator $(-1)^F$ is well-defined even when no conserved $\rU(1)$ fermion number exists. In many examples $(-1)^F$ is the order-two central element of a larger internal symmetry group. For instance, for a charge one free Dirac fermion with $\rU(1)$ symmetry one has $(-1)^F=e^{i\pi Q}$, where $Q$ is the $\rU(1)$ generator.

In general, the $\bZ_2^F$ symmetry participates in extensions of bosonic, \ie~acting on bosonic operators in a given fermionic theory, (spacetime and internal) symmetries. If we are interested in bosonic theories with an orientation-reversing symmetry, the spacetime symmetry group in Euclidean signature is ${\rm O}(d)$. For fermionic theories with orientation-reversing symmetries, instead, we have to consider an extension of ${\rm O}(d)$ by $\bZ_2^F$. In most theories of interest, the symmetry group is $\Pin^+(d)$, which sits in a group extension of the form
\be
1\longrightarrow\bZ_2^F\longrightarrow \Pin^+(d)\longrightarrow O(d)\longrightarrow1\,.
\ee
Equivalently, $\Pin^+(d)$ is a double cover of ${\rm O}(d)$ whose component connected to the identity is $\Spin(d)$. In particular, in $\Pin^+(d)$ the lift of a Euclidean reflection squares to the identity. Upon analytic continuation to Lorentzian signature (see \eg~\cite{Witten:2025ayw}), this implies that a spatial reflection $R$ and the time reversal $T$ obey
\be
R^2=1\,,\quad T^2=(-1)^F\,,\quad RT=(-1)^F TR\,.
\label{Pinpalgebra}
\ee

More generally one could have theories with different time-reversal algebras, possibly involving additional internal symmetries. These are naturally described by ``modified'' $\Pin$ groups, which are different extensions\footnote{In particular, since $H^2(O(d),\bZ_2)=(\bZ_2)^2$, generated by $w_1^2$ and $w_2$, there exist $4$ possible central extensions of ${\rm O}(d)$ by $\bZ_2$. Apart from $\Pin^+(d)$ whose extension class is $w_2$, the only one having identity component $\Spin(d)$ is $\Pin^-(d)$ with extension class $w_2 + w_1^2$, in which the lift of a reflection squares to $(-1)^F$, and thus $T^2=1$ in Lorentzian signature.} $\Gamma$ of the bosonic symmetry ${\rm O}(d)\times G$ by fermion parity
\be
1\longrightarrow\bZ_2^F\longrightarrow \Gamma\longrightarrow {\rm O}(d)\times G\longrightarrow1\,.
\ee

In general, the anomalies of such symmetry types are classified by the torsion part of the corresponding bordism group. For the cases of interest here, we report the needed results in the main text below. We begin discussing the spacetime group $\Pin^+(3)$ in isolation, and then move on to include an internal $\bZ_2$ symmetry.

\subsubsection{Theories with \texorpdfstring{$\Pin^+(3)$}{Pin+(3)} symmetry}\label{sec_Pin+}

\paragraph{Symmetry and anomalies of the $3d$ theory}
Theories invariant under $\Pin^+(3)$ may carry a 't Hooft anomaly, which physically corresponds to an anomaly for time-reversal symmetry. Mathematically, anomalies of three-dimensional theories with $\Pin^+$ symmetry type are classified by the corresponding cobordism group $\mho^5_{\Pin^+}(\pt)$ \cite{Kapustin:2014dxa, Freed:2016rqq}. In the present case, the $\Pin^+$ bordism groups are pure torsion, corresponding to the fact there are no perturbative anomalies, so the cobordism group is given by the dual of the corresponding bordism group,
\be
\mho^5_{\Pin^+}(\pt) = \Hom\!\left(\Omega_4^{\Pin^+}(\pt),U(1)\right)
\cong
\Hom(\bZ_{16},\rU(1))
\cong
\bZ_{16}\,.
\ee
The physical content of this anomaly is that the partition function on arbitrary $\Pin^+$ backgrounds, namely on generally non-orientable manifolds equipped with a $\Pin^+$ structure,\footnote{For a manifold $M$ to admit a $\Pin^+$ structure, its tangent bundle $TM$ must satisfy $w_2(TM)=0$. The first Stiefel--Whitney class $w_1(TM)$ need not vanish, and therefore $M$ may be non-orientable.} cannot be assigned a definite phase in a way that is simultaneously compatible with locality and time-reversal symmetry \cite{Witten:2015aba}.

A single Majorana fermion carries one unit of this anomaly. Therefore, for a theory of $N$ Majorana fermions, the anomaly coefficient $\nu\in\bZ_{16}$ is
\be
\nu=N \mod 16\,.
\ee
Consequently, only for $N=0$ mod $16$ can the partition function be defined consistently on all $\Pin^+$ backgrounds while preserving time-reversal symmetry, without introducing additional anomalous degrees of freedom.

The anomaly admits a particularly concrete description in terms of the $\eta$-invariant. For anomaly coefficient $\nu$, the associated $4d$ invertible anomaly theory has partition function~\cite{Witten:2015aba}
\begin{equation}\label{eq_Pin3_anomaly_theory}
Z_4[X_4]
=
\exp\left(\frac{2\pi i\nu}{2}\eta(\bar{\Gamma}\slashed{D}_4)\right)\,,
\end{equation}
where $\bar{\Gamma}$ is the $4d$ chirality matrix and $\eta(\bar{\Gamma}\slashed{D}_4)$ is the $\eta$-invariant of the corresponding Dirac operator on the $4d$ $\Pin^+$ manifold $X_4$. We use the convention
\begin{equation}\label{eq_def_eta}
\eta(D)
=
\frac{1}{2}
\sum_{\lambda\in\operatorname{Spec}(D)}
\frac{\operatorname{sign}(\lambda)}{|\lambda|^s}
\bigg|_{s\to 0}\,.
\end{equation}
On a closed $X_4$,~\eqref{eq_Pin3_anomaly_theory} defines the corresponding $\rU(1)$-valued bordism invariant. When $X_4$ has boundary $Y_3$, the same invertible theory provides anomaly inflow for the anomalous $3d$ theory on $Y_3$, yielding a well-defined time-reversal-invariant partition function for the combined bulk-boundary system. For $\nu=1$,~\eqref{eq_Pin3_anomaly_theory} generates the $\bZ_{16}$ group: in particular, on $\mathbb{RP}^4$ it evaluates to $e^{\pm 2 \pi i / 16}$, with the sign depending on the choice of the two $\Pin^+$ structures.

\paragraph{Symmetry and anomalies of the $2d$ reduced theory} As explained in the previous section, it is convenient to dimensionally reduce the theory on the $\rS^1$ linking the defect. Here and in the following, we neglect the $\SO(2)$ translational KK symmetry along the $\rS^1$, which is an internal $\rU(1)$ symmetry from the viewpoint of the reduced theory. Under this reduction, the bosonic $\rO(3)$ structure reduces to $\rO(2)\times\bZ_2^R$, where the $\rO(2)$ factor acts on the two-dimensional spacetime and $\bZ_2^R \cong \rO(1)$, originating from the transverse reflection that reverses the linking circle, becomes an internal symmetry. The fermionic tangential structure of the reduced theory is the central extension
\be\label{eq: symmetry fermion 2d 1}
1\longrightarrow\bZ_2^F\longrightarrow \DPin(2)\longrightarrow \rO(2)\times\bZ_2^R\longrightarrow1\,,
\ee
introduced in \cite{Kaidi:2019tyf}. Its extension class is the pullback $\iota^*w_2$ of the class defining $\Pin^+(3)$, where
$\iota:\rO(2)\times\bZ_2^R\hookrightarrow \rO(3)$ is the standard inclusion.\footnote{Using the Whitney sum formula, and denoting by $a$ the generator of $H^1(\bZ_2^R,\bZ_2)$, one finds $\iota^*w_2(\rO(3))=w_2(\rO(2))+a\,w_1(\rO(2))$, which is the extension class defining $\DPin(2)$ \cite{Kaidi:2019tyf}.}
Equivalently, $\DPin(2)\cong\bZ_2^R\ltimes\Pin^+(2)$, where $\bZ_2^R$ acts on $\Pin^+(2)$ by the automorphism $g\mapsto g\,\det(g)$.

The simplest realization of $\DPin(2)$ consists of a left- and a right-moving Majorana field, with the $\bZ_2^R$ acting as a sign on one of them. We will find that this theory precisely describes the zero-modes under KK reduction over the linking circle of a $3d$ Majorana fermion.

Notice that $\DPin(2)$ contains both $\Pin^+(2)$ and $\Pin^-(2)$ subgroups, whose orientation-reversing generators differ by the internal symmetry $R$. Naturally, the $3d$ action of $T$ reduces to the time-reversal generator of $\Pin^+(2)$. On the other hand, the $3d$ combination $TR$ reduces to the time-reversal generator of $\Pin^-(2)$ as a consequence of \eqref{Pinpalgebra}.

The anomalies for the $\DPin(2)$ symmetry type are classified by the cobordism group $\mho^4_{\DPin}(\pt)$, which is again given by the dual of the corresponding bordism group since these are pure torsion,
\be
\mho^4_{\DPin}(\pt)
=
\Hom\!\left(\Omega_3^{\DPin}(\pt),U(1)\right)
\cong
\Hom(\bZ_8,\rU(1))
\cong
\bZ_8\,,
\ee
which was first computed in \cite{Kaidi:2019tyf}. A single Majorana fermion contributes $\pm 1$ to this anomaly, with the sign depending on whether the right- or left-moving part is charged under $\bZ_2^R$.

Physically, this anomaly means that the $\bZ_2^R$ symmetry cannot be consistently gauged while preserving invariance under large diffeomorphisms. In particular, on an oriented torus the partition functions in the different $\bZ_2^R$-twisted sectors transform nontrivially under modular transformations, and for a nontrivial anomaly their phases cannot be chosen so as to make the resulting theory modular invariant \cite{2012PhRvB..85x5132R}. This obstruction vanishes when the anomaly coefficient is $0$ mod $8$.

It will also be useful to consider the restriction of this anomaly to the various subgroups of $\DPin(2)$. Restricting to the $\Pin^+(2)$ subgroup generated by $T$ gives the homomorphism\footnote{To derive~\eqref{eq_Dpin_to_Pin_anomaly_map}, note that there are only two homomorphisms from the cobordism group $\bZ_8$ to $\bZ_2$: the trivial map and reduction modulo $2$. It is therefore enough to determine the image of the generator. This is inferred from a free Majorana fermion~\cite{Kapustin:2014dxa}.}
\be\label{eq_Dpin_to_Pin_anomaly_map}
\bZ_8\longrightarrow\bZ_2\,,
\qquad
\nu\longmapsto\nu\mod 2\,,
\ee
where $\bZ_2\cong\mho^4_{\Pin^+}(\pt)$ is the anomaly group for $\Pin^+(2)$ \cite{Kaidi:2019tyf}. Thus, $T$ by itself is anomalous only when $\nu$ is odd. By contrast, the restriction to the $\Pin^-(2)$ subgroup generated by $TR$ is trivial, since the corresponding anomaly group vanishes \cite{Kaidi:2019tyf}. Finally, restricting to the $\Spin(2) \times \bZ_2$ subgroup, corresponding to forgetting about the $T$ symmetry, gives the homomorphism
\be
\bZ_8\longrightarrow\bZ\times\bZ_8\,,
\qquad
\nu\longmapsto(0,\nu)\,,
\ee
where $\bZ\times\bZ_8 \cong \mho^4_\Spin(B\bZ_2)$ is the anomaly group for $\Spin\times\bZ_2$.

The $3d$ invertible anomaly theory for $\DPin(2)$ can again be expressed in terms of an $\eta$-invariant.\footnote{This follows from the fact that in $2d$ a non-chiral Majorana fermion carries one unit of the anomaly and from the Dai--Freed construction, associating the anomaly of a fermionic theory to an exponentiated $\eta$-invariant of the corresponding Dirac operator in one dimension higher \cite{Dai:1994kq,Witten:2019bou}.} Intrinsically, its partition function is
\begin{equation}\label{eq_Dpin2_anomaly_theory}
Z_3[X_3]
=
\exp\left[
\frac{2\pi i}{2}\nu\,
\eta(D_{\DPin(3)})
\right]\,,
\end{equation}
where $\nu\in\bZ_8$ is the anomaly coefficient and $D_\DPin$ is the Dirac operator associated with the $\DPin$ structure, whose general explicit form will be given later in \eqref{eq: splitting dirac operator}. Explicitly, restricting to oriented backgrounds, a $\DPin$ structure is specified by a spin structure $\rho$ together with a background $A$ for $\bZ_2^R$. In this case the $\DPin$ Dirac operator decomposes into two sectors whose contributions to the $\eta$-invariant have opposite signs, and the anomaly theory reduces to
\begin{equation}
Z_3[X_3,A]
=
\exp\left[
\frac{2\pi i}{2}\nu
\left(
\eta(i\slashed{D}_{3,\rho})
-
\eta(i\slashed{D}_{3,\rho+A})
\right)
\right]\,,
\label{Dpineta}
\end{equation}
where $\rho+A$ denotes the spin structure obtained by twisting $\rho$ by the $\bZ_2^R$ background.

\paragraph{Anomaly reduction}
To determine whether the symmetry of the reduced theory is anomalous, we need to determine how the anomaly theory behaves under reduction. In the notation of \eqref{eq: anomaly map}, this amounts to constructing a homomorphism
\begin{equation}
h^{(g)}:\bZ_{16}\longrightarrow\bZ_8\,,
\end{equation}
where $g\in\bZ_2^F$ specifies the monodromy around the linking circle. The main result of this section is that, for the nontrivial twist $g=(-1)^F$, this map is simply reduction modulo $8$,
\begin{equation}\label{eq_Pin3_to_Dpin2_anomaly_reduction_map}
h^{((-1)^F)}(\nu)=\nu\mod 8\,.
\end{equation}
It then follows from the general argument of \cref{sec_general} that, in a fermionic theory with $\Pin^+$ symmetry and anomaly coefficient $\nu\neq0\mod8$, the $(-1)^F$ monodromy defect cannot preserve the transverse reflection symmetry $R$. Moreover, using the restriction map \eqref{eq_Dpin_to_Pin_anomaly_map}, the time-reversal symmetry $T$ is also anomalous when $\nu$ is odd, and is thus not preserved by the fermion parity twist defect.

We establish this result using anomaly inflow. The first step is to construct a homomorphism between the relevant bordism groups,
\begin{equation}
\Omega_3^{\DPin}(\pt)
\longrightarrow
\Omega_4^{\Pin^+}(\pt)\,,
\end{equation}
which associates to a $3d$ $\DPin$ background the corresponding $4d$ $\Pin^+$ background obtained by reinstating the linking circle with $(-1)^F$ monodromy. Evaluating the $4d$ anomaly theory on this background then induces, by Pontryagin duality, a homomorphism
\begin{equation}
\Hom\!\left(\Omega_4^{\Pin^+}(\pt),U(1)\right)
\longrightarrow
\Hom\!\left(\Omega_3^{\DPin}(\pt),U(1)\right)\,,
\end{equation}
which is precisely the anomaly-reduction map $h^{((-1)^F)}$.

Let us begin with the construction of the $4d$ background. Starting from a three-dimensional manifold $M_3$ with $\DPin$ tangential structure, we construct a four-dimensional $\Pin^+$ manifold $M_4$ by reinstating the circle. Under this lift, the internal symmetry $\bZ_2^R$ of the reduced theory acquires a geometric meaning as reflection over the circle.

Explicitly, let
\begin{equation}
\phi:\DPin(3)\longrightarrow\bZ_2^R
\end{equation}
denote the natural projection onto the internal $\bZ_2^R$ factor, which is induced by the quotient
$\DPin(3)/\bZ_2^F\cong \rO(3)\times\bZ_2^R$.
We let $\bZ_2^R$ act on $\rS^1$ by natural geometric reflection,
\begin{equation}
\alpha_e(\theta)=\theta\,,
\qquad
\alpha_\sigma(\theta)=-\theta\,,
\end{equation}
where $e$ and $\sigma$ denote the trivial and nontrivial elements of $\bZ_2^R$, respectively. The composition $\Phi=\alpha\circ\phi$ then defines an action of $\DPin(3)$ on $\rS^1$. This allows defining a $\Pin^+$ manifold\footnote{See \cref{app: M4 is pin}.} as
\begin{equation}
M_4=P_\DPin\times_\Phi \rS^1\,,
\end{equation}
with the identification
\begin{equation}
(u,\theta)\sim(uh,\Phi(h)\theta)\,,
\qquad
u\in P_\DPin\,,\quad
\theta\in \rS^1\,,\quad
h\in\DPin(3)\,,
\end{equation}
where $P_\DPin$ is the principal bundle defining the $\DPin$ tangential structure on $M_3$. Equivalently, along cycles of $M_3$ with nontrivial $\bZ_2^R$ holonomy, the $\rS^1$ fiber is glued with reversed orientation. Physically, this realizes the internal symmetry $R$ of the reduced theory as a spacetime reflection in the lifted geometry. Finally, we must specify the spin structure along the circle. The $(-1)^F$ monodromy imposes periodic boundary conditions for the fermions (Ramond structure). With this choice, the total space $M_4$ carries a natural $\Pin^+$ structure (see \cref{app: M4 is pin}).

We now reduce the anomaly theory \eqref{eq_Pin3_anomaly_theory} by evaluating on the backgrounds specified above. To this aim, it is convenient to construct pinor fields on $M_4$ starting from Dpinors on $M_3$, \ie~the minimal spinor representation of $\DPin(3)$. We then use these to compute the spectrum of $\bar{\Gamma}\slashed{D}_4$. This generalizes a calculation originally performed by Gilkey in the context of $\Pin^c$ manifolds \cite{gilkey}.

If $P_\DPin$ denotes the principal $\DPin(3)$ bundle over $M_3$, a Dpinor is an equivariant function $\psi:P_\DPin\to\bC^4$ satisfying
\begin{equation}
\psi(uh)=\rho(h)^{-1}\psi(u)\,,
\qquad
h\in\DPin(3)\,,
\end{equation}
where $uh$ denotes the right action of $\DPin(3)$ on $P_\DPin$ and $\rho$ is the map specifying the spinor representation of $\DPin(3)$. Explicitly, in a convenient basis a Dpinor can be written as a pair of ordinary $3d$ Dirac spinors,
\begin{equation}
\psi=
\begin{pmatrix}
\psi_+\\
\psi_-
\end{pmatrix},
\qquad
\psi_\pm\in\bC^2\,.
\end{equation}
We can choose a basis such that the orientation-reversing generator $T$ acts diagonally on the two components,
\begin{equation}
T:\qquad
\psi_+\longmapsto U_T\psi_+\,,
\qquad
\psi_-\longmapsto-\,U_T\psi_-\,,
\end{equation}
where $\rU_T$ is the usual $\Pin^+(3)$ action on a two-component Dirac spinor in Euclidean signature, \eg~$\rU_T=\Gamma^0$ up to a phase in a basis where the gamma matrices are Hermitian. The internal symmetry $R$ instead exchanges the two components,
\begin{equation}\label{eq_R_action_Dpinor}
R:\qquad
\psi_+\longleftrightarrow\psi_-\,.
\end{equation}
These operations satisfy $RT=-TR$, as expected.

The total space $M_4$ carries a $\Pin^+$ structure. Using the inclusion $\iota:\DPin(3)\hookrightarrow\Pin^+(4)$, pinors on $M_4$ can be described directly in terms of the data on $P_{\DPin}\times \rS^1$. Explicitly, they are functions\footnote{Notice that these are equivalent to $\Pin^+(4)$-equivariant maps $\hat\Psi:P_{\Pin^+}\to\bC^4$, where $P_{\Pin^+} \to M_4$ is a principal $\Pin^+(4)$ bundle constructed by extending the principal $\DPin(3)$ bundle $P_\DPin\times \rS^1\to M_4$, via the inclusion map $\iota$.}
\begin{equation}
\Psi:P_{\DPin}\times \rS^1\longrightarrow\bC^4
\end{equation}
satisfying
\begin{equation}
\Psi(uh,\Phi(h)\theta)
=
\rho(h)^{-1}\Psi(u,\theta)\,,
\end{equation}
together with the periodicity condition imposed by the Ramond spin structure,
\begin{equation}
\Psi(u,\theta+2\pi)=\Psi(u,\theta)\,,
\end{equation}
where $\rho$ denotes the restriction to $\DPin(3)$ of the four-dimensional pinor representation of $\Pin^+(4)$. 

We can construct such pinors explicitly from Dpinors on $M_3$. Define the Hermitian matrix
\begin{equation}
K\coloneqq i\bar{\Gamma}\Gamma^4\,.
\end{equation}
Its crucial property is
\begin{equation}\label{eq:prop_K}
\rho(h)K\rho(h)^{-1}
=
\begin{cases}
K\,, & \phi(h)=e\,,\\
-K\,, & \phi(h)=\sigma\,.
\end{cases}
\end{equation}
Given a Dpinor $\psi$, define 
\begin{equation}
\Psi_n(u,\theta)
=
e^{inK\theta}\psi(u)\,.
\end{equation}
Explicitly, it is convenient to choose gamma matrices in $4d$ as
\begin{equation}
\Gamma^i=
\begin{pmatrix}
\gamma^i & 0\\
0 & -\gamma^i
\end{pmatrix},
\qquad
\Gamma^4=
\begin{pmatrix}
0&1\\
1&0
\end{pmatrix}\,,
\qquad
\bar{\Gamma}=
\begin{pmatrix}
0&-i\\
i&0
\end{pmatrix}\,.
\end{equation}
In this basis, a reflection along one of the directions of $M_3$ is represented by
\begin{equation}
    T \sim \Gamma^0 = \begin{pmatrix}
        \gamma^0 & 0 \\ 0 & -\gamma^0
    \end{pmatrix},
\end{equation}
in agreement with the action on the Dpinors described above. The transverse reflection is instead implemented by $\Gamma^4$ and exchanges the two components. Moreover, the matrix $K$ takes the simple form
\begin{equation}
K=i\bar{\Gamma}\Gamma^4
=
\begin{pmatrix}
1&0\\
0&-1
\end{pmatrix}\,,
\qquad
K^2=1\,,
\end{equation}
Thus, the corresponding $4d$ pinor is explicitly
\begin{equation}
\Psi_n(u,\theta)
=
e^{inK\theta}
\begin{pmatrix}
\psi_+(u)\\
\psi_-(u)
\end{pmatrix}
=
\begin{pmatrix}
e^{in\theta} \psi_+(u)\\
e^{-in\theta}\psi_-(u)
\end{pmatrix}\,.
\end{equation}
Using \eqref{eq:prop_K} and the equivariance of $\psi$, one finds
\begin{equation}
\begin{split}
\Psi_n(uh,\Phi(h)\theta)
&=
e^{in\Phi(h)\theta K}\rho(h)^{-1}\psi(u)\\
&=
\rho(h)^{-1}e^{in\theta K}\psi(u)\\
&=
\rho(h)^{-1}\Psi_n(u,\theta)\,,
\end{split}
\end{equation}
so that $\Psi_n$ is a well-defined pinor on $M_4$. Locally, an arbitrary pinor on $M_4$ can be expanded in modes of this form.\footnote{In terms of the ordinary Fourier decomposition $\Psi(u,\theta)=\sum_{n\in\bZ}e^{in\theta}\chi_n(u)$, the modes with momenta $n$ and $-n$ combine into the Dpinors $\psi^{(n)}=P_+\chi_n+P_-\chi_{-n}$ and $\psi^{(-n)}=P_+\chi_{-n}+P_-\chi_n$, where $P_\pm=(1\pm K)/2$.}

We are finally ready to evaluate the spectrum of the $4d$ Dirac operator in terms of the $3d$ one. The relevant Dirac operators in $3d$ and $4d$ are related as
\begin{equation}
\label{eq: splitting dirac operator}
\begin{split}
    \bar{\Gamma}\slashed{D}_4 &= \bar{\Gamma} \sum_{a=1}^4 \Gamma^a \nabla_a =  \bar{\Gamma} \sum_{a=1}^3 \Gamma^a \nabla_a + \bar{\Gamma} \Gamma^4 \partial_\theta =D_{\DPin(3)}  - i K \partial_\theta\,.
\end{split}
\end{equation}
Here $D_{\DPin(3)}=\bar{\Gamma} \sum_{a=1}^3 \Gamma^a \nabla_a$ is the DPin Dirac operator; the chiral matrix $\bar{\Gamma}$ upfront ensures that this commutes with the action of $R$ in~\eqref{eq_R_action_Dpinor}. Consider the $4d$ pinors $\{\Psi_n\}$ that are obtained from a $3d$ eigen-Dpinor with eigenvalue $\lambda\in\Spec(D_{\DPin(3)})$ of the $\DPin(3)$ Dirac operator on $M_3$. We then have for $0$-KK momentum,
\begin{equation}
    \bar{\Gamma}\slashed{D}_4\Psi_0 = \lambda \Psi_0\,.
\end{equation}
For the non-zero modes $n\ne0$, we find instead
\begin{align}
    \bar{\Gamma}\slashed{D}_4 \Psi_n &= n \Psi_n + \lambda \Psi_{-n} \\
    \bar{\Gamma}\slashed{D}_4\Psi_{-n} &= \lambda  \Psi_n -n \Psi_{-n}\,.
\end{align}
Diagonalizing this subspace, we find eigenvalues $\pm \sqrt{\lambda^2+n^2}$. Hence,
\begin{equation}
    \Spec(\bar{\Gamma}\slashed{D}_4) = \bigcup_{\lambda \in \Spec(D_{\DPin(3)})} \left(\{\lambda\} \cup \bigcup_{n=1}^\infty \{\pm\sqrt{\lambda^2+n^2}\}\right)\,.
\end{equation}
Given the definition~\eqref{eq_def_eta}, the contribution of the KK modes with nontrivial momentum cancels between positive and negative momentum, and we find the following relation between $\eta$ invariants,
\begin{equation}\label{eq_anomaly_relation}
    \eta(\bar{\Gamma}\slashed{D}_4) = \eta(D_{\DPin(3)})\,.
\end{equation}
Given the anomaly theories~\eqref{eq_Pin3_anomaly_theory} and~\eqref{eq_Dpin2_anomaly_theory}, the relation~\eqref{eq_anomaly_relation} establishes the map~\eqref{eq_Pin3_to_Dpin2_anomaly_reduction_map}.

\paragraph{The $T$-breaking domain wall and the fermion-parity twist}

As mentioned in \cref{sec_smith}, the anomalies for $\Pin^+(3)$ can also be probed by domain wall type defects upon deforming the theory by $T$-odd couplings that gap the bulk theory \cite{Hason:2020yqf}. Here we comment on the relation between this probe and our monodromy probe in more detail. To keep the discussion explicit and pedagogical, we will use the free Majorana fermion example, although the statement holds for general interacting models as long as such domain walls exist (\eg~the Gross--Neveu--Yukawa model that we will discuss in~\cref{subsec_GN_model}).

As in \cite{Hason:2020yqf}, we consider a $T$-breaking domain wall along $(t,x_\parallel)$ at $x_\perp=0$ between two gapped phases. The wall preserves the transverse reflection $R:x_\perp\mapsto-x_\perp$, which acts on the modes which are localized on the wall as an internal unitary $\bZ_2$ symmetry. On the oriented wall, let $\nu_2\in\bZ_8$ denote the 't Hooft anomaly of $R$ and $c_R-c_L$ the gravitational anomaly (chiral central charge). The Smith map relates these wall anomalies to the bulk anomaly $\nu$ \cite{Hason:2020yqf},
\bea\label{eq:single-wall-pin-anomaly}
\nu=2\nu_2-2(c_R-c_L)\mod 16\,.
\eea
For a single bulk Majorana, we take a mass profile $m(x_\perp)$ with $m(\pm\infty)=\pm m_0$. The wall binds one 2d chiral Majorana mode, on which $R$ acts as right-moving fermion parity $(-1)^{F_{\rm R}}$ \cite{Hason:2020yqf}. For $m_0>0$ the mode is right-moving and $R$-odd, giving $(\nu_2,c_R-c_L)=(1,\tfrac12)$.\footnote{Put the wall fermion on a spatial circle $x_\parallel\sim x_\parallel+2\pi$ with antiperiodic (NS) boundary conditions. A topological $(-1)^F$ line along Euclidean time implements the chiral parity twist on this right-mover and makes it periodic (Ramond sector). The vacuum momentum along $x_\parallel$ shifts by $1/24-(-1/48)=1/16$ from the NS to the Ramond sector. Two Dehn twists about the spatial circle preserve both spin structures and give a relative phase $e^{4\pi i/16}=e^{2\pi i/8}$, measuring one unit of the chiral parity anomaly~\cite{Delmastro:2021xox}.} For $m_0<0$ it is left-moving and $R$-even, giving $(\nu_2,c_R-c_L)=(0,-\tfrac12)$. Both profiles give $\nu=1$ in~\eqref{eq:single-wall-pin-anomaly}. The generalization to multiple Majorana fermions is straightforward.

\begin{figure}[t]
    \centering
    \definecolor{wallBlue}{RGB}{48,84,232}
    \definecolor{wallPink}{RGB}{237,66,116}
    \definecolor{wallGray}{RGB}{83,90,106}
    \tikzset{
        wall panel/.style={font=\footnotesize,line cap=round,line join=round,>=stealth},
        smith wall/.style={draw=wallBlue,line width=1.1pt},
        parity cut/.style={draw=wallPink,line width=.9pt,dash pattern=on 2.4pt off 1.8pt},
        wall guide/.style={draw=wallGray,line width=.7pt},
    }
    \begin{subfigure}[t]{.48\linewidth}
        \centering
        \resizebox{\linewidth}{!}{\begin{tikzpicture}[wall panel]
            \path[use as bounding box] (-2.75,-1.43) rectangle (2.75,1.43);
            \node at (-1.92,.90) {$m>0$};
            \node at (-1.92,-.90) {$m<0$};
            \draw[wall guide] (0,0) circle[radius=1.05];
            \draw[wall guide,->] (0,0)--(68:1.05) node[midway,left] {$r$};
            \draw[wall guide,->] (0:.46) arc[start angle=0,end angle=68,radius=.46];
            \node at (32:.68) {$\theta$};
            \node at (1.54,.90) {$\rS^1$};
            \draw[smith wall] (-2.45,0)--(2.45,0);
            \draw[smith wall,->] (.20,0)--(.67,0);
            \draw[parity cut] (-2.45,-.075)--(0,-.075);
            \foreach \x in {-1.05,1.05}
                \filldraw[draw=wallBlue,fill=white,line width=.85pt] (\x,0) circle[radius=.058];
            \fill[wallPink] (0,0) circle[radius=.08];
            \node[below] at (0,-.07) {$\D_{(-1)^F}$};
            \node[above] at (-1.81,.04) {$-\gamma^2$};
            \node[above] at (1.78,.04) {$\gamma^2$};
            \node[below] at (-1.81,-.09) {$\theta=\pi$};
            \node[below] at (1.78,-.09) {$\theta=0$};
            \begin{scope}[shift={(1.63,-1.25)},every node/.style={font=\scriptsize,inner sep=1.5pt}]
                \draw[wall guide,->] (0,0)--(.60,0) node[right] {$x_\parallel$};
                \draw[wall guide,->] (0,0)--(0,.53) node[left] {$x_\perp$};
            \end{scope}
        \end{tikzpicture}}
        \caption{}\label{fig:smith_parity_circle}
    \end{subfigure}\hfill
    \begin{subfigure}[t]{.48\linewidth}
        \centering
        \resizebox{\linewidth}{!}{\begin{tikzpicture}[wall panel]
            \path[use as bounding box] (-2.75,-1.43) rectangle (2.75,1.43);
            \draw[wall guide,densely dotted] (-2.29,-.95)--(-2.29,1.03);
            \draw[smith wall] (-2.29,.63)--(2.29,.63);
            \draw[smith wall,->] (-.38,.63)--(.22,.63);
            \node[above right] at (-2.29,.66) {Kink ($\theta=0$)};
            \draw[smith wall] (-2.29,-.42)--(2.29,-.42);
            \draw[smith wall,<-] (-.38,-.42)--(.22,-.42);
            \node[above right] at (-2.29,-.39) {Antikink ($\theta=\pi$)};
            \draw[wall guide,->] (-2.29,-.95)--(2.29,-.95);
            \node[below] at (-2.29,-.95) {$0$};
            \node[below] at (2.29,-.95) {$r$};
        \end{tikzpicture}}
        \caption{}\label{fig:smith_parity_reduction}
    \end{subfigure}
    \caption{The $T$-breaking wall and the fermion-parity monodromy line.
    (a) For the $(-1)^F$ twist, the wall chirality matrices $\pm\gamma^2$ represent $R$ acting on the spinors in the global Cartesian frame. In the cylindrical frame $R$ acts by $\gamma^2$ at both walls. The dashed ray marks a choice of cut for the twist.
    (b) Increasing $r$ orients both angular domain walls to the right. The arrows indicate the orientation of the original wall (increasing $x_\parallel$).}
    \label{fig:smith_wall_parity}
\end{figure}
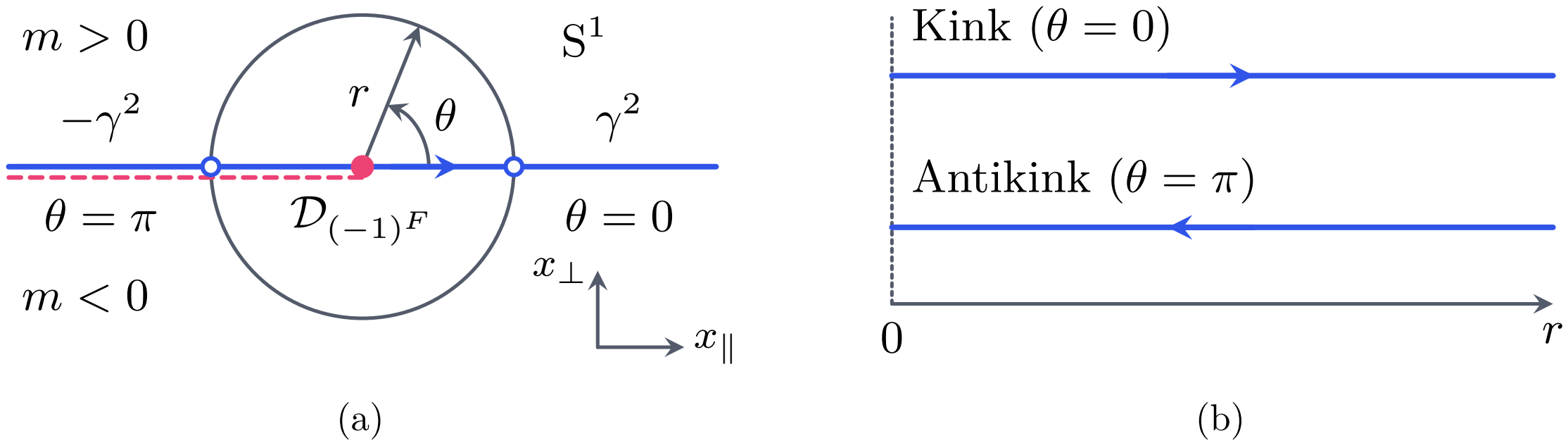

We now take $m_0>0$ and place the $(-1)^F$ monodromy line on this domain wall, as in \cref{fig:smith_parity_circle}. On the linking circle the same domain wall at $x_\perp=0$ appears as two oppositely oriented angular domain walls. Following the direction of increasing $\theta$, we cross from $m<0$ to $m>0$ at $\theta=0$ (the kink) and back at $\theta=\pi$ (the antikink). Upon reduction over the linking circle, the two angular walls give rise to two chiral modes propagating on the $(t,r)$ half-plane. Indeed, the right-moving fermion on the original domain wall propagates towards increasing $r$ at $\theta=0$, where $x_\parallel=r$, and towards decreasing $r$ at $\theta=\pi$, where $x_\parallel=-r$. The mass deformation thus gives a right-moving and a left-moving fermion in the reduced theory. Since the deformation preserves $R$ and $(-1)^F$ and gaps the bulk away from the wall, the anomaly of $R$ in the reduced theory must be matched by these two modes. Denoting their respective contributions by $\nu_{2,\mathrm{kink}}$ and $\nu_{2,\mathrm{antikink}}$, we obtain
\begin{equation}\label{eq:two-smith-wall-anomalies}
    h^{((-1)^F)}(\nu)=\nu_{2,\mathrm{kink}}+\nu_{2,\mathrm{antikink}} \mod 8\,.
\end{equation}

The transverse reflection $R:x_\perp\mapsto-x_\perp$ sends $\theta$ to $-\theta$. In the presence of a monodromy $g=(-1)^F$, the spinor in the natural cylindrical frame is periodic. Since reflections act as $\Psi_{\rm cyl}(\theta)\xrightarrow{R}\gamma^2 \Psi_{\rm cyl}(-\theta)$ and $\Psi_{\rm cyl}(-\pi)=\Psi_{\rm cyl}(\pi)$, $R$ in~\eqref{RTmaj} acts by $+\gamma^2$ on the fermions localized at both $\theta=0$ and $\theta=\pi$. Since $\gamma^2$ is the chirality matrix in the reduced theory and the two fermions have opposite chirality with respect to the $(t,r)$ coordinates, $R$ acts as an internal $\bZ_2$ symmetry with opposite signs on the left- and right-moving fermions.\footnote{The cylindrical and Cartesian frames coincide at the kink and differ by a rotation through $\pi$ at the antikink. There the frame rotation $S_\pi=-\gamma^1\gamma^2$ conjugates the reflection matrix to $S_\pi\gamma^2 S_\pi^{-1}=-\gamma^2$ in the Cartesian frame (see \cref{fig:smith_parity_circle}). Equivalently, the extra sign can be seen from $R$ exchanging the two sides of a cut at $\theta=\pi$, where $\Psi_{\rm Cart}(-\pi)=-\Psi_{\rm Cart}(\pi)$.}

Upon reduction, the kink and antikink contributes oppositely to the gravitational anomaly. This is evident in the free fermion theory, where the two walls support, respectively, a right- and a left-moving fermion. More generally, this can be seen as follows. A rotation by $\pi$ about the monodromy line combined with time reversal $T$ preserves the coupling profile in \cref{fig:smith_parity_circle} and exchanges the kink and antikink. This rotation sends $(t,r)$ to $(-t,r)$, so it exchanges right- and left-movers in the outward orientation and reverses the sign of $c_R-c_L$.  The gravitational terms therefore cancel when we add the two Smith relations~\eqref{eq:single-wall-pin-anomaly}, giving
\begin{equation} 2\nu=2(\nu_{2,\mathrm{kink}}+\nu_{2,\mathrm{antikink}})\mod 16\,.
\end{equation}
Dividing by two and using~\eqref{eq:two-smith-wall-anomalies}, we recover the anomaly reduction~\eqref{eq_Pin3_to_Dpin2_anomaly_reduction_map},
\bea
 h^{((-1)^F)}(\nu)=\nu\mod 8\,.
\eea
For a single free Majorana fermion, the anomaly contributions of the modes localized at the kink and antikink can be computed explicitly. For comparison, it is instructive to repeat the calculation in the absence of the fermion-parity monodromy (\ie~$g=e$). In this case, the spinor in the cylindrical frame is antiperiodic, and consequently $R$ acts as $-\gamma^2$ at $\theta=\pi$. The two modes are therefore both $R$-odd but have opposite chiralities, so their anomalies cancel, as expected. The results for both $g=e$ and $g=(-1)^F$ are summarized in \cref{tab:smith_wall_modes}.

\begin{table}[!htb]
    \centering
    \begin{tabular}{c cc cc c}
        \toprule
        & \multicolumn{2}{c}{Kink (right-moving)} & \multicolumn{2}{c}{Antikink (left-moving)} & \\
        \cmidrule(lr){2-3}\cmidrule(lr){4-5}
        Monodromy $g$ & $R$ parity & $\nu_{2,\mathrm{kink}}$ & $R$ parity & $\nu_{2,\mathrm{antikink}}$ & $h^{(g)}(1)$ \\
        \midrule
        $e$    & odd & $1$ & odd  & $-1$ & $0$ \\
        $(-1)^F$ & odd & $1$ & even & $0$  & $1$ \\
        \bottomrule
    \end{tabular}
    \caption{Domain wall anomalies for one bulk Majorana with $\nu=1$ and $m_0>0$.}
    \label{tab:smith_wall_modes}
\end{table}

\subsubsection{Theories with \texorpdfstring{$\Pin^+(3)\times\bZ_2$}{Pin3TimesZ2} symmetry}\label{sec_Pin+Z2}

\paragraph{Symmetry and anomalies of the $3d$ theory} Anomalies for theories invariant under $\Pin^+(3)\times\bZ_2$ are classified by~\cite{Guo:2018vij}
\begin{equation}
\mho^5_{\Pin^+}(B\bZ_2)
=
\Hom\!\left(\Omega_4^{\Pin^+}(B\bZ_2),U(1)\right)
\cong\Hom(\bZ_{16}\times\bZ_8,\rU(1))
\cong\bZ_{16}\times\bZ_8\,.
\end{equation}
A convenient choice of generators is provided by the corresponding fermionic $\eta$-invariants. Denoting by $A\in H^1(X_4,\bZ_2)$ the background for the internal symmetry, the anomaly theory associated with $(\nu_{16},\nu_8)\in\bZ_{16}\times\bZ_8$ has partition function
\begin{equation}\label{eq_anomaly_theory_Pin_Z2}
Z_4[X_4,A]=
\exp\biggl[\frac{2\pi i\nu_{16}}{2}\,
\eta(\bar\Gamma\slashed{D}_4)+\frac{2\pi i\nu_8}{2}\left(\eta(\bar\Gamma\slashed{D}_{4,A})-\eta(\bar\Gamma\slashed{D}_4)\right)\biggr]\,,
\end{equation}
where $\slashed{D}_{4,A}$ denotes the Dirac operator twisted by the $\bZ_2$ gauge field $A$. The first term in~\eqref{eq_anomaly_theory_Pin_Z2} reproduces the $\Pin^+(3)$ anomaly theory in~\eqref{eq_Pin3_anomaly_theory}. The difference of $\eta$-invariants in the second term generates the additional $\bZ_8$ factor. This normalization can be seen explicitly on $\mathbb{RP}^4$ with the nontrivial $\bZ_2$ background: twisting by the corresponding real line bundle exchanges the two $\Pin^+$ structures on $\mathbb{RP}^4$, whose exponentiated $\eta$-invariants are inverse to one another \cite{Witten:2016cio}. The difference of $\eta$-invariants therefore evaluates to a primitive eighth root of unity. 

Comparing~\eqref{eq_anomaly_theory_Pin_Z2} with the Dai--Freed inflow formula~\cite{Dai:1994kq,Witten:2019bou}, a theory of $N$ massless $3d$ Majorana fermions, of which $k$ are charged under the internal $\bZ_2$, has anomaly coefficients
\begin{equation}
\nu_{16}=N\mod 16\,,\qquad
\nu_8=k\mod 8\,.
\end{equation}
We see that each Majorana contributes one unit to the $\bZ_{16}$ anomaly, while only the $k$ charged fermions contribute to the additional $\bZ_8$ factor.

\paragraph{Symmetry and anomalies of the $2d$ reduced theory} Reducing over the linking circle, we obtain a $2d$ theory invariant under $\DPin(2)\times\bZ_2$. The corresponding global anomalies are classified by\footnote{We computed this using \cite[Theorem 5.107]{Debray:2026ivi} and \cite[Appendix A.1]{Davighi:2022icj}.}
\begin{equation}
\mho^4_{\DPin}(B\bZ_2)
=
\Hom\!\left(\Omega_3^{\DPin}(B\bZ_2),U(1)\right)\cong
\Hom(\bZ_8\times\bZ_4\times\bZ_2^2,\rU(1))
\cong\bZ_8\times\bZ_4\times\bZ_2^2\,.
\end{equation}
The anomaly theory takes the form
\begin{equation}\label{eq_anomaly_theory_DPin_Z2}
\begin{split}
Z_3[X_3,A]=\exp\bigg[
&\frac{2\pi i\nu_8}{2}\,
\eta(D_{\DPin(3)})
+
\frac{2\pi i\nu_4}{2}
\left(
\eta( D_{\DPin(3),A})
-
\eta( D_{\DPin(3)})
\right)\bigg]Z_{\bZ_2\times \bZ_2}[X_3,A].
\end{split}
\end{equation}
In the above $\nu_8\in\bZ_8$, $\nu_4\in\bZ_4$, while we did not write explicitly the generators of the $\bZ_2\times\bZ_2$ part.\footnote{We expect 
\begin{equation}
    Z_{\bZ_2\times \bZ_2}[X_3,A]=\exp\bigg[i\pi\nu_2\int_{X_3}A^3
+i\pi\widetilde{\nu}_2\int_{X_3}A\,w_1(TX_3)^2
\bigg]\,,
\end{equation}
where $\nu_2\in\bZ_2$ represents the ordinary bosonic $\bZ_2$ anomaly of the additional internal symmetry, while $\widetilde{\nu}_2\in\bZ_2$ is a mixed anomaly between this symmetry and orientation reversal.} Here $\slashed D_{\DPin}^A$ denotes the $\DPin$ Dirac operator twisted by the additional $\bZ_2$ background $A$. The first $\bZ_8$ invariant was discussed in~\eqref{eq_Dpin2_anomaly_theory}, while the difference of $\eta$-invariants generates the $\bZ_4$ factor, analogously to the $\bZ_8$ invariant for $\Pin^+(3)\times\bZ_2$ discussed previously. 

For a theory of $N$ left- and $N$ right-moving massless Majorana fermions, on which the additional $\bZ_2$ acts by flipping the sign of $k$ left-right pairs, the Dai--Freed construction gives~\cite{Dai:1994kq,Witten:2019bou}
\begin{equation}
\nu_8=N\mod 8\,,\qquad
\nu_4=k\mod 4\,.
\end{equation}
The two additional $\bZ_2$ anomaly coefficients vanish.

\paragraph{Anomaly reduction} We are finally ready to construct the homomorphism
\begin{equation}
\tilde{h}^{\left((-1)^F\right)}\colon
\bZ_{16}\times\bZ_8
\longrightarrow
\bZ_8\times\bZ_4\times\bZ_2^2\,,
\end{equation}
obtained by reducing the anomaly theory~\eqref{eq_anomaly_theory_Pin_Z2} on the linking circle.

The reduction proceeds almost identically to the previous section. The only difference is that we now turn on a $\bZ_2$ gauge field $A$ on $M_3$. This induces a $\bZ_2$ gauge field on the $\Pin^+$ manifold $M_4$ constructed above, with trivial holonomy along the linking circle.

For the untwisted $\eta$-invariant we can again use~\eqref{eq_anomaly_relation}. For the twisted one, the internal $\bZ_2$ acts by an overall minus sign on the corresponding $3d$ Dpinors, and hence in the same way on the induced $4d$ Pinors $\Psi_n$. The previous derivation therefore goes through unchanged, giving
\begin{equation}
\eta(\bar{\Gamma}\slashed{D}_{4,A})=\eta(D_{\DPin(3),A})\,.
\end{equation}
Using this and comparing~\eqref{eq_anomaly_theory_Pin_Z2} with~\eqref{eq_anomaly_theory_DPin_Z2}, we thus find
\begin{equation}
\tilde{h}^{\left((-1)^F\right)}(\nu_{16},\nu_8)=
\left(\nu_{16}\mod 8,\,\nu_8\mod 4,\,
0\mod 2,\,0\mod 2\right)\,.
\end{equation}

The above computation shows that the reduced theory generally has a mixed anomaly involving $R$ and the internal $\bZ_2$ symmetry, which we denote by $\bZ_2^C$ generated by $C$ from now on. In particular, the monodromy defect $\mathcal{D}_{(-1)^F}$ cannot preserve both $C$ and $R$ when $\nu_8\neq 0\mod 4$. Independently of the fate of $R$, for the monodromy defect to preserve the diagonal symmetry $CR$, the anomaly must become trivial upon restricting to backgrounds in which the $\bZ_2^R$ and $\bZ_2^C$ gauge fields are identified, $A_R=A_C\equiv A$. On this diagonal background, the anomaly inflow~\eqref{eq_anomaly_theory_DPin_Z2} reduces to
\begin{equation}
Z_3[X_3,A]
=
\exp\left[
\frac{2\pi i}{2}(\nu_{16}-2\nu_8)
\left(
\eta(i\slashed D_{3,\rho})
-
\eta(i\slashed D_{3,\rho+A})
\right)
\right]\,,
\end{equation}
where we expressed the $\DPin(3)$ structure in terms of a $\Spin(3)\times\bZ_2$ background as in \eqref{Dpineta}.

For a theory of $N$ Majorana fermions, of which $k$ are charged under the internal $\bZ_2$, we have $\nu_{16}=N\mod 16$ and $\nu_8=k\mod 8$. Thus, if $k\neq0\mod4$, the internal $\bZ_2^C$ cannot be preserved together with $R$, the latter being itself anomaly-free only for $N=0\mod 8$. Additionally, irrespective of the fate of $R$, the diagonal symmetry $CR$ has a $\bZ_8$-valued anomaly with coefficient
\begin{equation}
N-2k\mod8\,.
\end{equation}
Thus $CR$ is anomalous unless $N$ is even and $k=N/2\mod4$.

\subsection{Free fermions}\label{subsec_3d_free}

\subsubsection{One Majorana fermion}\label{sec_1maj}

Let us consider the theory of a single Majorana fermion in $d=3$  with a monodromy defect for $(-1)^F$. The free theory action reads
\begin{equation}
    S = -\frac{1}{2} \int d^3x\, \bar \Psi \gamma^\mu \partial_\mu \Psi\,.
\end{equation}
See \cref{app:majorana} for details of the spinor conventions as well as a review of the symmetries of this free theory including reflection and time-reversal symmetries.

It is convenient to work in cylindrical coordinates $(t,r,\theta)$. The monodromy defect for $(-1)^F$ is placed at $r=0$ and stretches along the $t$ direction. To fully specify the theory we need to determine the boundary conditions for the fermion field $\Psi$ as it approaches the defect for $r\to 0$. By our general argument, the candidate boundary conditions cannot preserve reflection symmetry nor time-reversal, which we will illustrate explicitly here. Instead, there is a doublet of boundary conditions which are exchanged under reflection.

On the $3d$ Majorana spinor, reflection $R$ and time-reversal $T$ act by 
\bea
    \Psi(t,r,\theta) \xmapsto{R}  \gamma^2 \Psi(t,r,-\theta)\,,\quad 
    \Psi(t,r,\theta) \xmapsto{T}   \gamma^0 \Psi(-t,r,\theta)\,.
    \label{RTmaj}
\eea

Let us exploit conformal invariance of our theory and map it via a Weyl transformation to a theory defined on AdS$_2\times \rS^1$, with the defect at the asymptotic boundary of hyperbolic space. The metric now reads
\begin{equation}
    ds^2 = \frac{-dt^2+dr^2}{r^2}+d\theta^2
\end{equation}
and the fermion field $\tilde{\Psi}$ on AdS$_2\times \rS^1$ is related to the flat space field $\Psi$  by $\tilde{\Psi}= r \Psi$. We can further decompose $\tilde{\Psi}$ in Kaluza--Klein modes over $\rS^1$ as\footnote{Note that the spinor in the cylindrical frame used here is related to the one in the Cartesian frame by $
\Psi_{\rm Cart}(t,r,\theta)=\exp\left(-\frac{\theta}{2}\gamma^1\gamma^2\right)\Psi(t,r,\theta)$.
Therefore, rotations simply act by translations in $\theta$ for  the cylindrical-frame spinor which also becomes antiperiodic in $\theta$ (prior to introducing the $(-1)^F$ twist). This change of frame explains various differences in conventions with respect to~\cite{Barkeshli:2025cjs}.} 
\begin{equation}\label{eq_Majorana_KK}
    \tilde{\Psi}(t,r,\theta) = \sum_{s\in\bZ}\frac{e^{is\theta}}{\sqrt{2\pi}} {\psi}_s(t,r)\,,
\end{equation}
where ${\psi}_s$ are two-component Dirac fermions on $\AdS_2$. The monodromy defect for $(-1)^F$ requires periodic boundary conditions around $\rS^1$ for the KK fermions.

The Majorana condition \eqref{eq:majorana_condition} with \eqref{Cchoice} on ${\Psi}$ implies the following reality conditions,
\begin{equation}
    {\psi}_{-s}(t,r)= {\psi}_s^*(t,r)\,.
\end{equation}
In particular, the KK zero mode $\psi_0$ is a Majorana spinor in $2d$. The $3d$ Majorana action reduces to
\bea\label{H2Majaction}
    S = -\frac{1}{2} \int_{\AdS_2} &dt\,dr\, \sqrt{-g}  \left(
    \bar \psi _0\slashed{\nabla}_{\AdS_2} \psi _0 + 2\sum_{s\in\bZ_{>0}} \left[ \bar{ {\psi}}_s   \slashed{\nabla}_{\AdS_2} {\psi}_s + i s \bar{{\psi}}_s  \gamma^2 {\psi}_s \right] \right)\,,
\eea
where $\gamma^2$ becomes the $2d$ chirality matrix.
To fully specify the $(-1)^F$ monodromy defect is then equivalent to specifying the boundary conditions of the KK fermions on AdS$_2$.

The $3d$ reflection and time-reversal symmetries \eqref{RTmaj} act on these $2d$ fermions as 
\bea\label{2dRT}
{\psi}_s(t,r)\xmapsto{R} \gamma^2 {\psi}_s^*(t,r)\,,\quad {\psi}_s(t,r) \xmapsto{T}   \gamma^0 {\psi}_s^*(-t,r)\,.
\eea 
Note that $R$ has become an internal symmetry in $2d$. Acting on the zero mode $\psi_0$, $R$ is the chiral parity $(-1)^{F_{\rm R}}$ and $T$ is the 2d anti-unitary symmetry $CT_{\rm 2d}$ which satisfies $(CT_{\rm 2d})^2=(-1)^F$. In $2d$ fermionic theories, the $(-1)^{F_{\rm R}}$ symmetry has a $\bZ_8$ anomaly while $CT_{\rm 2d}$ in a non-chiral theory has a $\bZ_2$ anomaly~\cite{2012PhRvB..85x5132R,Kapustin:2014dxa,Kaidi:2019tyf}. In free theories, the former counts the number of anti-chiral (right-moving) fermions mod 8 whereas the latter counts the number of massless Majorana fermions mod 2.\footnote{The chiral parity anomaly can be directly detected from the fractional spin (momentum) of the ground state in the twisted Hilbert space (see \eg~\cite{Delmastro:2021xox,vanBeest:2023dbu}). The $CT_{\rm 2d}$ anomaly can instead be seen by reducing the theory on a circle in the Ramond sector. Each non-chiral Majorana fermion gives rise to two Majorana zero modes $\gamma_{\rm R}^i$ and $\gamma_{\rm L}^i$, which are exchanged by the antiunitary symmetry $CT_{\rm 2d}$ according to $\gamma_{\rm R}^i\mapsto\gamma_{\rm L}^i$ and $\gamma_{\rm L}^i\mapsto-\gamma_{\rm R}^i$. Since the fermion parity operator is $(-1)^F=(-i)^N \prod_{i=1}^N\gamma_{\rm R}^i\gamma_{\rm L}^i$, it follows that $CT_{\rm 2d}(-1)^F=(-1)^N(-1)^F CT_{\rm 2d}$, providing a projective realization of the symmetry in the Ramond sector for odd $N$. \label{footnote_2d_anomalies}} Consequently, the $2d$ theory defined by \eqref{H2Majaction} is anomalous under both $R$ and $T=CT_{2d}$ which obstructs simple boundary conditions that preserve either symmetry and consequently the $(-1)^F$ monodromy defect must break both symmetries.

Explicitly, the boundary conditions for the massive Dirac fermions can be chosen to preserve $R$ and $T$ since they are anomaly free. To see this, it is convenient to perform a chiral rotation ${\psi}_s\rightarrow e^{i\frac{\pi}{4}\sign(s)\gamma^2}{\psi}_s$
that diagonalizes the mass term in \eqref{H2Majaction},
\bea
 S\supset -  \int_{\AdS_2} dt\, dr\, \sqrt{-g} \sum_{s\in\bZ_{>0}}  \bar{{\psi}}_s ( \slashed{\nabla}_{\AdS_2} -s) {\psi}_s \,,
\eea 
and \eqref{2dRT} becomes
\bea\label{2dRT2}
{\psi}_s(t,r)\xmapsto{R} -i {\psi}_s^*(t,r)\,,\quad {\psi}_s(t,r) \xmapsto{T}  i\gamma^1 {\psi}_s^*(-t,r)\,.
\eea

Recall that the boundary conditions for free fields in AdS are specified by the behavior of the fields near the asymptotic boundary. Here, for a Dirac fermion $\psi$ of mass $M$, it is convenient to introduce the projectors
\begin{equation}\label{radialproj}
    P_\pm = \frac{1}{2}(1\pm  \gamma^1)\,.
\end{equation} 
Then the $r \to 0$ limit of $\psi$ solving the Dirac equation behaves as
\bea 
 P_\pm \psi \sim r^{\frac{1}{2}\pm M}\alpha_\pm\,,\quad \Delta_\pm=\frac{1}{2}\pm M\,,
\label{AdS2fb}
\eea 
where $\alpha_\pm$ denotes the boundary operator of dimension $\Delta_\pm$ above. Clearly, depending on the value of $M$, such a boundary operator may be incompatible with unitarity, which will forbid the corresponding boundary condition on $\AdS_2$. 

Here the massive KK fermions have $M=s$ with $s\geq 1$. Therefore the only admissible boundary condition sets $P_-\psi_s=0$ in \eqref{AdS2fb}. We denote the remaining boundary operator by $\hat \psi_s$ which has dimension $\Delta=s+1/2$. Since $\gamma_1$ is real in our convention, such a boundary condition is clearly consistent with \eqref{2dRT2} thus preserving the $R$ and $T$ symmetries.

Let us now discuss the boundary condition for the KK zero mode. Note that the chiral rotation crucial for identifying the reflection symmetric boundary condition for a massive fermion is incompatible with the Majorana condition. 
We decompose the Majorana fermion ${\psi}_0$ into its chiral components and perform a Weyl rescaling,
\begin{equation}
    \psi_0=r^{1/2}
    \begin{pmatrix}
        \chi_{\rm L} \\ \chi_{\rm R}
    \end{pmatrix}\,.
\end{equation}
By Weyl covariance of the Dirac operator, the zero-mode action reduces to that of a massless $2d$ Majorana fermion on the half-plane,
\begin{equation}
    S_0=\frac{1}{2}\int_{r\geq0}dt\,dr\,
    \left[
    \chi_{\rm R} i\partial_+\chi_{\rm R}
    +\chi_{\rm L} i\partial_-\chi_{\rm L}
    \right]\,,
\end{equation}
where $\partial_\pm\equiv\partial_t\pm\partial_r$. The real fermions $\chi_{\rm L}$ and $\chi_{\rm R}$ are thus left- and right-moving respectively. The reflection symmetry $R$ in \eqref{2dRT} descends to the chiral fermion parity $(-1)^{F_{\rm R}}$,
\begin{equation}\label{eq_R_zero_mode_2}
    \chi_{\rm L}\mapsto\chi_{\rm L}\,,
    \qquad
    \chi_{\rm R}\mapsto-\chi_{\rm R}\,,
\end{equation}
while time reversal $T$ exchanges the two chiralities,
\begin{equation}\label{eq_T_zero_mode_2}
    \chi_{\rm L}(t,r)\mapsto\chi_{\rm R}(-t,r)\,,
    \qquad
    \chi_{\rm R}(t,r)\mapsto-\chi_{\rm L}(-t,r)\,.
\end{equation}
Since $T^2=(-1)^F$, this time-reversal symmetry corresponds, after Wick rotation, to the $\Pin^+(2)$ subgroup of $\DPin(2)$. As noted above, both $R$ and $T$ carry nontrivial 't Hooft anomalies in the $2d$ theory \cite{2012PhRvB..85x5132R,Kaidi:2019tyf}. By contrast, their product $RT$ satisfies $(RT)^2=1$ and acts as another time-reversal symmetry associated with the $\Pin^-(2)$ subgroup of $\DPin(2)$, which is anomaly-free.

As a consequence of the anomaly, there are no simple boundary conditions which preserve $R$ or $T$. Indeed, the only two boundary conditions for the zero mode are
\begin{equation}\label{2dMbc}
    \chi_{\rm L}(t,0) = \pm  \,\chi_{\rm R}(t,0)\,, 
\end{equation}
which are exchanged by the transformations~\eqref{eq_R_zero_mode_2} and~\eqref{eq_T_zero_mode_2}. In contrast, $RT$ is preserved by either of these boundary conditions.

An interesting implication of the reflection symmetry breaking by the $(-1)^F$ monodromy defect is that the fermion bilinear $\bar{\Psi}\Psi$ which is odd under $R$ and $T$, acquires a nontrivial one-point function. This is solely due to the zero modes, since the massive modes are reflection invariant. Explicitly, upon Weyl rescaling to $\AdS_2 \times \rS^1$ and decomposing into KK modes, we obtain
\begin{equation}
    \langle \bar\Psi \Psi\rangle = \frac{i}{2\pi r^2} \langle \psi_0^T \gamma^0 \psi_0\rangle
    =\frac{i}{\pi r}\,
    \langle \chi_{\rm L} \chi_{\rm R}\rangle={\pm \frac{1}{4\pi^2 r^2}}\,.
    \label{eq:bilinear_majorana}
\end{equation}
The last vev for the 2d free Majorana fermion is evaluated by the standard doubling trick and the propagator for the left-moving fermion,
\bea
\langle \chi_{\rm L}(t,r)\chi_{\rm L}(0)\rangle = \frac{1}{2\pi} \frac{-i}{t+r - i\epsilon}\,,\qquad \chi_{\rm L}(t,r)|_{r<0}=\pm \chi_{\rm R}(t,-r)\,.
\eea

\subsubsection{Anomaly matching and crosscap endpoints}\label{subsec_anomaly_crosscap}

As mentioned above, the discreteness of the anomaly implies that the conclusions of the previous section are robust under the introduction of interactions, even though interactions may, and generically will, modify the detailed DCFT spectrum. Below we provide a physical justification of this fact from the arguments of~\cite{Tachikawa:2016cha}.

Consider a general $3d$ theory with time-reversal anomaly $\nu\in\bZ_{16}$ on a spacetime whose spatial slice is a Klein bottle. Locally, the geometry is $\bR \times \rS^1_x\times \rS^1_y$, with identifications
\begin{equation}
    (x,y)\sim(-x,y+2\pi)\sim(x+L,y)\,.
\end{equation}
Thus, upon going around the $y$-circle, the $x$-circle is reflected. Correspondingly, the fields obey
\begin{equation}\label{eq_R_twist}
    \Psi(t,x,y+2\pi)=R\Psi(t,x,y)R^{-1}\,,
\end{equation}
where $R$ denotes the reflection of the $x$ direction and satisfies $R^2=1$, corresponding to a $\Pin^+$ structure. We furthermore choose periodic boundary conditions for the fermions around $\rS^1_x$, which is the spin structure appropriate to the $(-1)^F$ monodromy sector.

The result of~\cite{Tachikawa:2016cha} (see also \cite{Seiberg:2026icc}) is that the ground-state momentum along the $y$-circle is quantized according to
\begin{equation}\label{eq_spin_twist}
    p_y=\frac{\nu}{16}\mod\frac12\,.
\end{equation}
This has a direct interpretation after Kaluza--Klein reduction on $\rS^1_x$. Since the reflection acts geometrically only on the compactified direction, it becomes an internal $\bZ_2$ symmetry $R$ of the resulting $2d$ theory, while the Klein-bottle identification becomes an $R$ twist around the spatial circle $\rS^1_y$. Equation~\eqref{eq_spin_twist} therefore computes the fractional spin of the ground state in the $R$-twisted sector. 

For a $2d$ fermionic theory with a $\bZ_2$ symmetry of anomaly $n\in\bZ_8$, the ground state in the twisted sector has fractional spin
\begin{equation}
    h-\bar h=\frac{n}{16}\mod\frac12\,.
\end{equation}
Comparison with~\eqref{eq_spin_twist} then gives
\begin{equation}
    n=\nu\mod 8\,.
\end{equation}
Thus the $(-1)^F$ monodromy sector retains precisely the reduction modulo eight of the original $\bZ_{16}$ time-reversal anomaly. In particular, this argument does not rely on the free-fermion description and therefore continues to hold in the presence of interactions.

In~\cite{Tachikawa:2016cha}, the momentum shift~\eqref{eq_spin_twist} is interpreted as arising from the two crosscaps of the Klein bottle. The fact that the monodromy sector probes the Klein bottle rather than an individual crosscap also makes manifest why it detects only $\nu$ modulo eight. This suggests an interesting connection with the crosscap defects recently introduced in~\cite{Drukker:2026nvv}. In our setup, in particular, a suitable crosscap geometry can be interpreted as defining a \emph{local endpoint operator} for the $(-1)^F$ monodromy defect.

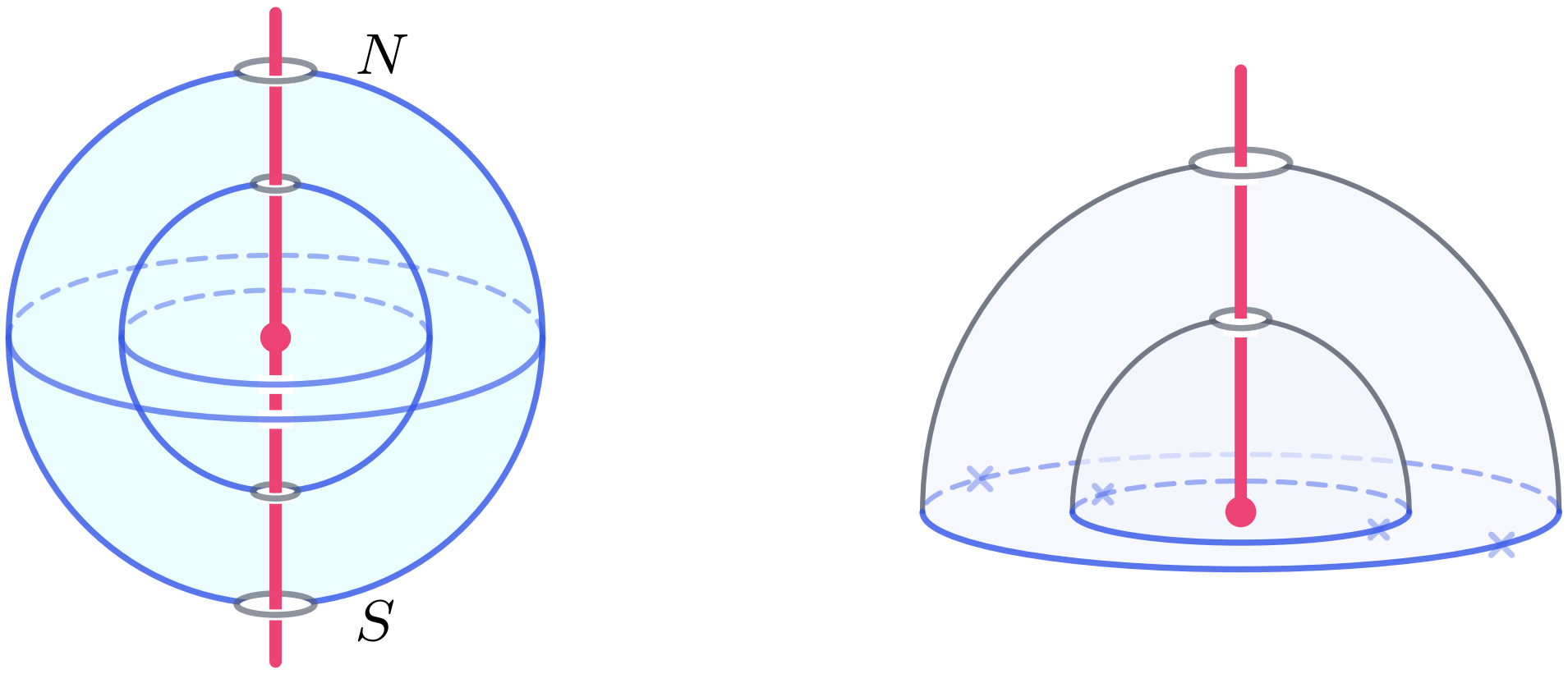
\begin{figure}[t]
    \centering
    \resizebox{\linewidth}{!}{\begin{tikzpicture}[
    x=1cm,y=1cm,
    line cap=round,line join=round,
    font=\small,
    crosscap surface/.style={fill=crosscapBlue!6,fill opacity=.65},
    crosscap outline/.style={draw=crosscapGray,line width=.7pt,draw opacity=.8},
    crosscap rim/.style={draw=crosscapBlue,line width=.85pt,draw opacity=.8},
    crosscap guide/.style={crosscap rim,draw opacity=.65},
    crosscap hidden/.style={crosscap rim,draw opacity=.45,line width=.7pt,dash pattern=on 2.4pt off 1.8pt},
    crosscap puncture/.style={draw=crosscapGray,fill=white,line width=.85pt,draw opacity=.65},
    crosscap near lip/.style={draw=crosscapGray,line width=.85pt,draw opacity=.65},
    crosscap crossing/.style={preaction={draw=white,draw opacity=1,line width=2.6pt}},
    crosscap monodromy/.style={draw=crosscapPink,line width=1.7pt}
]
\definecolor{crosscapBlue}{RGB}{48,84,232}
\definecolor{crosscapPink}{RGB}{237,66,116}
\definecolor{crosscapGray}{RGB}{83,90,106}

% The rear rims are painted before the monodromy line; the near rims are
% repainted over it, with a small knockout confined to the crossing itself.
\newcommand{\crosscapNearLip}[3]{%
    \draw[crosscap near lip,crosscap crossing]
        (-#2,#1) arc[start angle=180,end angle=360,x radius=#2,y radius=#3];
}

% Equal-width panels align with the native subfigure captions in draftv2.tex.
\path[use as bounding box] (-2.35,-1.65) rectangle (7.05,1.65);

% (a) Two concentric radial slices in the double cover.
\begin{scope}
    \fill[crosscapBlue!12!cyan!12,fill opacity=.65] (0,0) circle[radius=1.3];
    \foreach \r/\w in {1.3/.40,.75/.23}{
        \draw[crosscap rim] (0,0) circle[radius=\r];
        \draw[crosscap hidden]
            (\r,0) arc[start angle=0,end angle=180,x radius=\r,y radius=\w];
        \draw[crosscap guide]
            (-\r,0) arc[start angle=180,end angle=360,x radius=\r,y radius=\w];
    }
    \draw[crosscap puncture] (0,1.3) ellipse[x radius=.19,y radius=.052];
    \draw[crosscap puncture] (0,-1.3) ellipse[x radius=.19,y radius=.052];
    \draw[crosscap puncture] (0,.75) ellipse[x radius=.11,y radius=.035];
    \draw[crosscap puncture] (0,-.75) ellipse[x radius=.11,y radius=.035];
    % The line is in front of the rear (dashed) contours and far puncture rims.
    \draw[crosscap monodromy] (0,-1.58)--(0,1.58);
    \begin{scope}
        \clip (-.085,-1.6) rectangle (.085,1.6);
        % Near equatorial contours cross in front of the central line.
        \foreach \r/\w in {1.3/.40,.75/.23}{
            \draw[crosscap guide,crosscap crossing]
                (-\r,0) arc[start angle=180,end angle=360,x radius=\r,y radius=\w];
        }
        % Scale the crossing clearance to the shallower puncture rims.
        \tikzset{crosscap crossing/.style={preaction={draw=white,draw opacity=1,line width=1.5pt}}}
        \crosscapNearLip{1.3}{.19}{.052}
        \crosscapNearLip{-1.3}{.19}{.052}
        \crosscapNearLip{.75}{.11}{.035}
        \crosscapNearLip{-.75}{.11}{.035}
    \end{scope}
    \fill[crosscapPink] (0,0) circle[radius=.075];
    \node[anchor=west,text=black,font=\scriptsize] at (.25,1.38) {$N$};
    \node[anchor=west,text=black,font=\scriptsize] at (.25,-1.38) {$S$};
\end{scope}

% (b) The antipodal quotient: nested crosscaps pierced by the half-line.
\begin{scope}[shift={(4.7,0)}]
    \path[crosscap surface]
        (-1.55,-.85) arc[start angle=180,end angle=0,x radius=1.55,y radius=1.7]
        arc[start angle=0,end angle=-180,x radius=1.55,y radius=.28]--cycle;
    \draw[crosscap outline]
        (-1.55,-.85) arc[start angle=180,end angle=0,x radius=1.55,y radius=1.7];
    \draw[crosscap hidden]
        (1.55,-.85) arc[start angle=0,end angle=180,x radius=1.55,y radius=.28];
    \draw[crosscap rim]
        (-1.55,-.85) arc[start angle=180,end angle=360,x radius=1.55,y radius=.28];
    \path[crosscap surface]
        (-.82,-.85) arc[start angle=180,end angle=0,x radius=.82,y radius=.94]
        arc[start angle=0,end angle=-180,x radius=.82,y radius=.15]--cycle;
    \draw[crosscap outline]
        (-.82,-.85) arc[start angle=180,end angle=0,x radius=.82,y radius=.94];
    \draw[crosscap hidden]
        (.82,-.85) arc[start angle=0,end angle=180,x radius=.82,y radius=.15];
    \draw[crosscap rim]
        (-.82,-.85) arc[start angle=180,end angle=360,x radius=.82,y radius=.15];
    \foreach \a in {-35,145}{
        \begin{scope}[shift={({1.55*cos(\a)},{-.85+.28*sin(\a)})}]
            \draw[crosscap rim,draw opacity=.35] (-.05,-.05)--(.05,.05) (-.05,.05)--(.05,-.05);
        \end{scope}
        \begin{scope}[shift={({.82*cos(\a)},{-.85+.15*sin(\a)})}]
            \draw[crosscap rim,draw opacity=.35] (-.04,-.04)--(.04,.04) (-.04,.04)--(.04,-.04);
        \end{scope}
    }
    \draw[crosscap puncture] (0,.85) ellipse[x radius=.24,y radius=.065];
    \draw[crosscap puncture] (0,.09) ellipse[x radius=.14,y radius=.045];
    \draw[crosscap monodromy] (0,-.85)--(0,1.30);
    \begin{scope}
        \clip (-.085,-1.0) rectangle (.085,1.4);
        \crosscapNearLip{.85}{.24}{.065}
        \crosscapNearLip{.09}{.14}{.045}
    \end{scope}
    \fill[crosscapPink] (0,-.85) circle[radius=.075];
\end{scope}
\end{tikzpicture}}
    \par\noindent
    \begin{subfigure}[t]{0.5\linewidth}
        \centering
        \caption{}
        \label{fig:crosscap_cover}
    \end{subfigure}%
    \begin{subfigure}[t]{0.5\linewidth}
        \centering
        \caption{}
        \label{fig:crosscap_radial}
    \end{subfigure}
    \caption{A crosscap endpoint of the fermion-parity monodromy line: 
    (a) concentric radial slices $S^2\setminus\{N,S\}$ in the double cover, each pierced by the monodromy line at the poles $N$ and $S$,
    (b) the quotient geometry foliated by punctured crosscaps pierced with the
    monodromy line ending at the origin. Marked antipodal points on each
    equator of the hemispheres are identified to represent the crosscaps, and fermions are periodic around each puncture.}
    \label{fig:crosscap_endpoint}
\end{figure}

According to~\cite{Drukker:2026nvv}, a crosscap defect is obtained by quotienting spacetime by a reflection of the coordinates transverse to a fixed locus. For $p=0$ in $d=3$, the identification is simply
\begin{equation}
    \iota_0:\qquad x^\mu\sim -x^\mu\,,
\end{equation}
with fixed points at the origin and at infinity in the conformal compactification. The quotient preserves the connected geometric symmetry $\SO(1,1)\times \SO(3)$, just as a pair of scalar insertions at these two points. As emphasized in~\cite{Drukker:2026nvv}, this analogy extends to a state-operator correspondence, in which states live on $\RP^2$ rather than on $\rS^2$. See \cref{fig:crosscap_endpoint} for an illustration.

Explicitly, writing the Euclidean $3d$ coordinates as
\begin{equation}
    x=r(\cos\phi\cos\theta,\cos\phi\sin\theta,\sin\phi)\,,
\end{equation}
we identify
\begin{equation}
    (\phi,\theta)\sim(-\phi,\theta+\pi)\,.
\end{equation}
Upon a Weyl rescaling and setting $\tau=\log r$, the metric becomes
\begin{equation}\label{eq_crosscap_radial_geometry}
    ds^2
    =
    d\tau^2+d\phi^2+\cos^2\phi\,d\theta^2\,,
    \qquad
    (\phi,\theta)\sim(-\phi,\theta+\pi)\,,
\end{equation}
so that the spatial slice at fixed $\tau$ is $\RP^2$.

For the fermionic theories considered here, however, this construction requires an additional ingredient. A smooth $\RP^2$ admits $\Pin^-$ structures, but not the $\Pin^+$ structure appropriate to $T^2=(-1)^F$~\cite{Kapustin:2014dxa}. A simple way to understand the obstruction is to regard $\RP^2\simeq \rS^2/\bZ_2$. In polar coordinates, smoothness of a spinor at the poles of $\rS^2$ requires antiperiodic boundary conditions under a $2\pi$ rotation. On the other hand, the antipodal identification above implies
\begin{equation}\label{eq_crosscap_fermion_identification}
\Psi(\tau,-\phi,\theta+\pi) =
\varepsilon\,\Gamma^\phi\Psi(\tau,\phi,\theta)\,,
    \qquad
    \varepsilon=\pm1\,,
\end{equation}
where the two choices of $\varepsilon$ correspond to the two $\Pin^+$ structures on the punctured surface. Applying~\eqref{eq_crosscap_fermion_identification} twice gives
\begin{equation}\label{eq_crosscap_fermion_periodic}
    \Psi(\tau,\phi,\theta+2\pi)
    =
    \varepsilon^2(\Gamma^\phi)^2
    \Psi(\tau,\phi,\theta)
    =
    \Psi(\tau,\phi,\theta)\,.
\end{equation}
The two conditions are therefore incompatible on a smooth $\RP^2$.

We can avoid this obstruction by puncturing $\RP^2$ at one point and specifying the fermionic boundary condition around the puncture. On the covering sphere, this amounts to removing a pair of antipodal points, which we take to be the north and south poles. The relation with the $(-1)^F$ monodromy defect follows from~\eqref{eq_crosscap_fermion_periodic}, which states that fermions are periodic around the puncture. 

In flat space, as the radial coordinate is varied, the two punctures on the covering sphere sweep out a line through the origin. The antipodal quotient identifies the two halves of this line, leaving a $(-1)^F$ monodromy half-line ending at the crosscap fixed point. The attached line selects an axis and reduces the connected geometric symmetry to
\begin{equation}
    \SO(1,1)\times \SO(2)\,.
    \label{radialsymmetry}
\end{equation}
The endpoint insertion can therefore carry quantum numbers under both factors. In particular, its ground state is characterized by a scaling dimension $\Delta$ and a transverse spin $s$.

In radial quantization the endpoint state lives on the Möbius strip $M_\varepsilon=\RP^2\setminus\operatorname{int}(D^2)$, with the monodromy line $\D\equiv\D_{(-1)^F}$ at its puncture. To compare its spin $s$, measured at fixed line framing, with the single-crosscap momentum $p_\varepsilon$ in \cite{Tachikawa:2016cha}, we deform the metric while preserving the $\SO(2)$ factor in~\eqref{radialsymmetry}. We introduce a coordinate $u$ through
\begin{equation}
    \sin\phi=\tanh u\,.
\end{equation}
The punctured radial geometry~\eqref{eq_crosscap_radial_geometry} then becomes
\begin{equation}
    ds^2
    =
    d\tau^2+\frac{du^2+d\theta^2}{\cosh^2u}\,,
    \qquad
    (u,\theta)\sim(-u,\theta+\pi)\,.
\end{equation}
This geometry can be continuously connected to the flat crosscap cylinder through the one-parameter family
\begin{equation}\label{eq_crosscap_metric_deformation}
    ds_\lambda^2
    =
    d\tau^2+
    \frac{du^2+d\theta^2}
    {(1-\lambda)+\lambda\cosh^2u}\,,
    \qquad
    0\leq\lambda\leq1\,,
\end{equation}
which preserves both the crosscap identification and the $\SO(2)$ rotations $\theta\mapsto\theta+\alpha$, whose generator in radial quantization we will denote by $Q_\theta$.
At $\lambda=1$ one recovers the punctured spherical geometry, while at $\lambda=0$ one obtains the flat crosscap cylinder considered in~\cite{Tachikawa:2016cha}.

For any $3d$ $\Pin^+$ theory, free or interacting, the time-reversal anomaly fixes the fractional momentum of a single $\Pin^+$ crosscap (as defined around~\eqref{eq_crosscap_fermion_identification}) to $p_\varepsilon=\varepsilon\nu/16\bmod1$. The normalization follows from the Klein-bottle calculation for one free Majorana fermion, the $\nu=1$ generator~\cite{Tachikawa:2016cha}.

In general, the Casimir momentum (spin) $s$ of the endpoint may differ from the crosscap momentum $p_\varepsilon$ due to the framing dependence of the attached line. Indeed, the geometric rotation $e^{i\alpha Q_\theta}$ also rotates the normal frame specifying the framing of the line at the puncture. To measure the spin of the endpoint at fixed line framing, we accompany the geometric rotation by a compensating $\SO(2)$ rotation of the normal frame through an angle $-\alpha$. This compensating rotation amounts to a negative unit of framing twist along the line, and the line acquires a phase factor $\Theta_{\D}^{-1}$ under it. We thus obtain
\begin{equation}\label{eq_crosscap_endpoint_spin}
    e^{2\pi i s}\,\Theta_{\D}=e^{2\pi i p_\varepsilon}=e^{2\pi i\varepsilon\nu/16}\,.
\end{equation}
As is well-studied for Chern--Simons Wilson loops~\cite{Witten:1988hf}, we measure $\Theta_{\D}$ by changing the framing of the defect $\D$ on a great circle in $\rS^3$ by one unit,
\bea
\Theta_{\D}=\frac{\langle\D^{(n+1)}\rangle_{\rS^3}}{\langle\D^{(n)}\rangle_{\rS^3}}\,.
\eea
For $\Theta_{\D}=1$, \eqref{eq_crosscap_endpoint_spin} gives $s=\varepsilon \nu/16\bmod1$. This conclusion applies in particular to the monodromy lines we consider in the theory of $\nu$ free Majorana fermions and its deformations, such as the Gross-Neveu model.

In a spin TQFT with time-reversal symmetry $T^2=(-1)^F$, the $(-1)^F$ monodromy lines are Ramond anyons $a$. As shown in~\cite{Tachikawa:2016cha}, the topological spin of any $a$ contributing to the torus state prepared by the path integral on $M_\varepsilon\times\rS^1$ with antiperiodic spin structure along the $\rS^1$ (equivalently, the anyon $a$ admitting a bare endpoint at this crosscap) measures the $\mathbb{Z}_{16}$ anomaly,
\bea
\Theta_a=e^{2\pi i h_a}=e^{2\pi i\varepsilon\nu/16}\,.
\label{topspinanomaly}
\eea
Note that a full rotation of the bare topological endpoint at fixed framing is an isotopy, so $s=0\bmod1$ in~\eqref{eq_crosscap_endpoint_spin} and \eqref{topspinanomaly} follows as a special case.

When a fermionic CFT admits a time-reversal symmetric deformation to such a spin TQFT, the time-reversal anomaly can be matched using the endpoint spin and line framing in~\eqref{eq_crosscap_endpoint_spin}. For example, \cite{SeibergWitten:2016Gapped} provides a model describing a transition between a phase with four massless Majorana fermions and a $T$-symmetric gapped phase described by an untwisted $\bZ_4$ gauge theory sector and the trivial $\rU(1)_1\times\rU(1)_{-1}$ spin TQFT sector. The bosonic sector has  the Chern--Simons action $\frac{4}{2\pi}\int c\wedge da$ for compact $\rU(1)$ gauge fields $a,c$.  Its 16 anyons are the Wilson lines $W_{m,n}=\exp[i\oint(m a+n c)]$  with $m,n\in\bZ_4$ and spin $mn/4\bmod1$. The fermionic sector has a single spin-$1/2$ fermion line $\psi$, represented by the charge-one Wilson line of either $\rU(1)_{\pm 1}$ factor. The two sectors are  coupled by taking the physical transparent fermion line (inherited from the transition theory in \cite{SeibergWitten:2016Gapped}) to be $f=W_{2,0}\psi$.
For the $T^2=(-1)^F$ time-reversal action of this model, the Ramond lines contributing to the $\varepsilon=+1$ state prepared by the path integral on $M_\varepsilon\times\rS^1$ are $W_{1,1}$, $W_{1,3}\psi$, $W_{3,1}\psi$, and $W_{3,3}$. All four Ramond lines have topological spin $e^{2\pi i/4}=i$, matching $e^{2\pi i s}\Theta_{\D}$ in the massless phase with $\nu=4$ \cite{Tachikawa:2016cha}. 

\subsubsection{One Dirac fermion}\label{subsec_dirac}

Here we consider a Dirac fermion $\Psi_D=(\Psi_1+i\Psi_2)/\sqrt2$
(see \cref{app:majorana} for conventions). 
This will prepare us for the QED$_3$ application in \cref{subsec_QED3}.
A $\rU(1)$ monodromy defect is introduced by the background $A=b\,d\theta$,
\begin{equation}\label{eq_Dirac_gauge}
    S=-\int d^3x\,\bar\Psi_D(\slashed\partial-i\slashed A)\Psi_D\,,
    \qquad \exp\left(i\oint_\gamma A\right)=e^{2\pi i b}\,.
\end{equation}
Large gauge transformations identify $b\sim b+1$ and charge conjugation
sends $b\to-b$. Thus we can take $0<b\leq1/2$. The special case $b=1/2$ reduces to the $(-1)^F$
twist of \cref{sec_1maj}. These defects were studied
in~\cite{Giombi:2021uae,Bianchi:2021snj,Barkeshli:2025cjs}. Here we
focus on their symmetry properties.

As in \cref{sec_1maj}, we perform a Weyl transformation to
$\AdS_2\times\rS^1$ and implement KK reduction of the Dirac spinor in the cylindrical frame,
\begin{equation}\label{eq:KK_dirac}
    \widetilde\Psi_D=r\Psi_D
    =\sum_{s\in\bZ+\frac12}\frac{e^{is\theta}}{\sqrt{2\pi}}\lambda_s\,,
    \qquad
    \left(\slashed\nabla_{\AdS_2}+i(s-b)\gamma^2\right)\lambda_s=0\,.
\end{equation}
For $s\ne b$, the chiral rotation below gives decoupled massive $2d$ Dirac fermions,
\begin{equation}\label{eq:Dirac_mass_rotation}
    \psi_s=e^{-\frac{i\pi}{4}\sign(s-b)\gamma^2}\lambda_s\,,
    \qquad
    (\slashed\nabla_{\AdS_2}-M_s)\psi_s=0\,,
    \qquad M_s=|s-b|\,,
\end{equation}
with boundary scaling dimensions
$\Delta_{s,\pm}=1/2\pm M_s$ as in~\eqref{AdS2fb}.
Unitarity fixes standard quantization for every mode except $s=1/2$.
For the $\psi_{1/2}$ mode and $0<b<1/2$, standard and alternate
quantizations have boundary dimensions $1-b$ and $b$, respectively.
The fermion bilinear of
dimension $2b<1$ drives the flow from the alternate quantization to the standard one.

At $b=1/2$, the $s=1/2$ mode of \eqref{eq:KK_dirac} is massless and we write
\begin{equation}\label{eq:Dirac_zero_components}
    \lambda_{1/2}=\sqrt{r}
    \begin{pmatrix}\lambda_{\rm L}\\\lambda_{\rm R}\end{pmatrix}\,,
    \qquad
    \lambda_{\rm L,R}
    =\frac{\chi_{\rm L,R}^1+i\chi_{\rm L,R}^2}{\sqrt2}\,,
\end{equation}
where $\chi^a$ are massless Majorana fermions in flat space. The conformal boundary
conditions are
\bea  \label{eq_massless_mode_bc_Dirac}
\chi_{\rm L}^a=M^a{}_b\chi_{\rm R}^b\,~{\rm at~} r=0\,,\quad M\in O(2)\,,
\eea 
so the conformal manifold consists of two circles,
parametrized by $\vartheta\sim\vartheta+2\pi$:
\begin{equation}\label{eq:Dirac_bc_families}
\begin{aligned}
    M_+(\vartheta):\quad&\lambda_{\rm L}=e^{i\vartheta}\lambda_{\rm R}\,,
    &&\det M_+=1\,,\\
    M_-(\vartheta):\quad&\lambda_{\rm L}=e^{i\vartheta}\lambda_{\rm R}^\dagger\,,
    &&\det M_-=-1\,.
\end{aligned}
\end{equation}
The $M_+$ circle preserves the $3d$ $\rU(1)$ symmetry and is generated
by the exactly marginal bilinear $\lambda_{\rm R}^\dagger \lambda_{\rm R}$ on the boundary.
As $b\to1/2^-$, standard and alternate quantizations approach
$M_+(\pi/2)$ and $M_+(3\pi/2)$, respectively.

The $M_-$ circle instead breaks $\rU(1)$ to $(-1)^F$ and preserves the accidental
axial symmetry $\lambda_{\rm L,R}\mapsto e^{\pm i\alpha}\lambda_{\rm L,R}$
of the massless sector. This circle of conformal monodromy defects persists for $0<b\leq 1/2$.
To construct this
continuation, we decompose the massive Dirac KK modes of \eqref{eq:Dirac_mass_rotation} into Majorana fields $\eta^a_s$. For reasons that will become clear shortly, we choose $\vartheta$ to parametrize the phase ambiguity in this decomposition,
\begin{equation}\label{eq:Dirac_mixed_quantization}
    \psi_s=\frac{e^{i\vartheta/2}}{\sqrt2}
    \left(\eta_s^1+i\eta_s^2\right)\,,
    \qquad (\eta_s^a)^*=\eta_s^a\,,
\end{equation}
and specify standard quantization for $\eta_{1/2}^1$ and alternate for
$\eta_{1/2}^2$. The boundary dimensions are $1-b$ and
$b$, respectively. A $\rU(1)$ rotation by angle $\alpha$ generates the circle of conformal boundaries by shifting
$\vartheta\to\vartheta+2\alpha$ and the corresponding exactly marginal operator is $\eta_{1/2}^1\eta_{1/2}^2
$ on the boundary. As $b\to1/2^-$, we define the flat-space chiral components by
$\eta_{1/2}^a=\sqrt{r}(\eta_{\rm L}^a,\eta_{\rm R}^a)^T$. The rotation~\eqref{eq:Dirac_mass_rotation} then gives
\bea\label{eq:mmap}
    \chi_{\rm L}^1+i\chi_{\rm L}^2
     =e^{i(\vartheta/2+\pi/4)}
    \left(\eta_{\rm L}^1+i\eta_{\rm L}^2\right)\,, \quad 
    \chi_{\rm R}^1+i\chi_{\rm R}^2
     =e^{i(\vartheta/2-\pi/4)}
    \left(\eta_{\rm R}^1+i\eta_{\rm R}^2\right)\,.
\eea
The mixed boundary conditions on $\eta^a_{1/2}$ continue to $\eta_{\rm L}^1=\eta_{\rm R}^1$ and
$\eta_{\rm L}^2=-\eta_{\rm R}^2$ at $b=1/2$, so \eqref{eq:mmap} implies
$\lambda_{\rm L}=e^{i\vartheta}\lambda_{\rm R}^\dagger$,
reproducing the $M_-(\vartheta)$ branch in~\eqref{eq:Dirac_bc_families}.

\paragraph{Discrete symmetries}
The Majorana time reversal $T$ of \cref{sec_1maj} conjugates
the $\rU(1)$ charge, while the Dirac time reversal $T_D=CT$ preserves it,
with $C$ as in \cref{app:majorana}. Both are antiunitary and
satisfy $T^2=T_D^2=(-1)^F$.

Since $C$, $R$, and $T_D$ reverse $b$, the monodromy defect with $0<b<1/2$
preserves $T=CT_D$, $CR$, and $T_D R$. To see explicitly that the boundary conditions (equivalently, the monodromy defects)
preserve these symmetries, we work directly with the massive KK fields. 
The chiral rotation~\eqref{eq:Dirac_mass_rotation} gives, for each mode, the following discrete symmetry actions,
\bea 
\label{eq:Dirac_massive_symmetries}
    T:~\psi_s\mapsto i \sign(s)\gamma^1\psi_s^*\,,
    \quad CR:~\psi_s\mapsto i\sign(s) \psi_s^*\,,
    \quad T_D R:~\psi_s\mapsto-\gamma^1\psi_s\,,
\eea 
$T$ and
$T_D R$ also send $t\to-t$ as usual. These transformations preserve \eqref{radialproj}, and hence the standard and alternate boundary conditions in~\eqref{AdS2fb}.

For the $\rU(1)$ breaking family of monodromy defects, the two Majorana fields in
\eqref{eq:Dirac_mixed_quantization} instead have different
quantizations. Accounting for the antiunitarity of $T_D R$, we find
\begin{equation}\label{eq:Dirac_mixed_symmetries}
\begin{aligned}
    CR:\quad\begin{pmatrix}\eta_{1/2}^1\\\eta_{1/2}^2\end{pmatrix}&\mapsto
    \begin{pmatrix}
        \sin\vartheta&\cos\vartheta\\
        \cos\vartheta&-\sin\vartheta
    \end{pmatrix}\begin{pmatrix}\eta_{1/2}^1\\\eta_{1/2}^2\end{pmatrix}\,,\\[3pt]
    T_D R:\quad\begin{pmatrix}\eta_{1/2}^1\\\eta_{1/2}^2\end{pmatrix}&\mapsto
    \begin{pmatrix}
        -\cos\vartheta \gamma^1 &\sin\vartheta\gamma^1\\
        \sin\vartheta\gamma^1&\cos\vartheta\gamma^1
    \end{pmatrix}\begin{pmatrix}\eta_{1/2}^1\\\eta_{1/2}^2\end{pmatrix}\,.
\end{aligned}
\end{equation}
Invariance requires that these actions do not mix the standard and
alternate assignments, whose boundary dimensions are $1-b$ and $b$.
Thus $CR$ is preserved at $\vartheta=\pi/2,3\pi/2$, while $T_D R$ is
preserved at $\vartheta=0,\pi$. The factors of $\gamma^1$ preserve each
radial projector and do not exchange the quantizations. By contrast,
$T$ exchanges the two Majorana fields,
$\eta_{1/2}^1\mapsto\gamma^1\eta_{1/2}^2$ and
$\eta_{1/2}^2\mapsto-\gamma^1\eta_{1/2}^1$, so it is broken throughout
this family.

We are most interested in the case $b=1/2$, where the twist background is also invariant under $C$, $R$, and $T_D$ (up to a large gauge transformation). The massless KK fermion and
the matrix~\eqref{eq_massless_mode_bc_Dirac} transform as
\begin{equation}\label{eq:Dirac_zero_symmetries}
\begin{aligned}
    R:\quad&(\lambda_{\rm L},\lambda_{\rm R})
    \mapsto(\lambda_{\rm L},-\lambda_{\rm R})\,,
    &\quad M&\mapsto-M\,,\\
    C:\quad&(\lambda_{\rm L},\lambda_{\rm R})
    \mapsto-(\lambda_{\rm L}^\dagger,\lambda_{\rm R}^\dagger)\,,
    & M&\mapsto\sigma_3M\sigma_3\,,\\
    T:\quad&(\lambda_{\rm L},\lambda_{\rm R})
    \mapsto(\lambda_{\rm R}^\dagger,-\lambda_{\rm L}^\dagger)\,,
    & M&\mapsto-M^T\,,\\
    T_D:\quad&(\lambda_{\rm L},\lambda_{\rm R})
    \mapsto(-\lambda_{\rm R},\lambda_{\rm L})\,,
    & M&\mapsto-\sigma_3M^T\sigma_3\,.
\end{aligned}
\end{equation}
The reflection anomaly $\nu=2\mod8$ forbids a simple $R$-invariant boundary condition, while the $2d$ mod-two anomaly of $T$ vanishes for a $2d$ Dirac fermion.
Indeed, the transformations above admit no $R$-invariant boundary condition, consistent with the general anomaly constraints. By contrast, $T_D$-invariant boundary conditions are realized by $M=\pm\sigma_1$, $C$-invariant boundary conditions have $M=\pm\sigma_3,\pm\mathds{1}$, and $T$-invariant boundary conditions have $M=\pm i\sigma_2$. In \cref{tab:bc_dirac}, we summarize the preserved discrete symmetries on the monodromy defect conformal manifold at $b=1/2$.

When realized, these discrete symmetries impose selection rules on correlation functions. For example, at $M_+(0)$ and $M_+(\pi)$, the azimuthal current $J_\theta=i\bar\Psi_D\gamma_\theta\Psi_D$ is odd under the preserved symmetries $C$ and $RT=CRT_D$, so its one-point function vanishes, in agreement with~\cite{Barkeshli:2025cjs}. 

\begin{table}[H]
    \captionsetup{format=hang,labelfont=bf}
    \centering
    \begin{tabular}{cc}
        \toprule
        Boundary condition & Preserved generators\\
        \midrule
        Generic $M_+(\vartheta)$ & $T_D R$\\
        $M_+(0)$, $M_+(\pi)$ & $C$, $CRT_D$\\
        $M_+(\pi/2)$, $M_+(3\pi/2)$ & $CR$, $CT_D$\\
        \midrule
        Generic $M_-(\vartheta)$ & $CRT_D$\\
        $M_-(0)$, $M_-(\pi)$ & $C$, $CRT_D$\\
        $M_-(\pi/2)$, $M_-(3\pi/2)$ & $CR$, $T_D$\\
        \bottomrule
    \end{tabular}
    \caption{Discrete symmetries on the conformal manifold at
    $b=1/2$. Recall the Dirac time reversal is $T_D=CT$ in terms of the Majorana one.}
    \label{tab:bc_dirac}
\end{table}

\subsubsection{\texorpdfstring{$N$}{N} Majoranas and exotic scattering processes}\label{sec_N_majorana}

Let us now discuss the monodromy defect for fermion parity twist for $N$ Majorana fermions $\Psi^a$ with $a=1,\ldots,N$.

We decompose each fermion into KK modes as in~\eqref{eq_Majorana_KK}. We focus on the zero-modes, which consist of $N$ nonchiral $2d$ Majorana fermions with action
\begin{equation}\label{eq_zero_mode_N_Majorana}
    S_0
    =\frac12
    \int_{r\geq0}dt\,dr\,
    \sum_{a=1}^N
    \left[
        \chi_{\rm R}^a i\partial_+ \chi_{\rm R}^a
        +
        \chi_{\rm L}^a i\partial_- \chi_{\rm L}^a
    \right]\,.
\end{equation}
Note that as a consequence of the infinite symmetries of the free theory the action~\eqref{eq_zero_mode_N_Majorana} is invariant under $\rO(N)_L\times \rO(N)_R$, and the $3d$ internal symmetry $\Psi^a\rightarrow O^a_{\,b}\Psi^b$ coincides with the diagonal $\rO(N)$ subgroup of the reduced theory.
Below, by comparing the action of discrete transformations with the known anomalies of $2d$ free fermions~\cite{2012PhRvB..85x5132R,Kaidi:2019tyf,Kapustin:2014dxa,Witten:2015aba}, we derive the general results stated earlier. Since anomalies are discrete, our claims are robust to the inclusion of interactions which preserve such symmetries.

Reflections act again as chiral fermion parity $(-1)^{F_{\rm R}}$,
\begin{equation}
    \chi_{\rm L}^a\xmapsto{R}\chi_{\rm L}^a\,,\qquad
    \chi_{\rm R}^a\xmapsto{R} -\chi_{\rm R}^a\,.
\end{equation}
$R$ therefore has an anomaly $N\mod 8$~\cite{2012PhRvB..85x5132R}, preventing the existence of simple $R$-invariant boundary conditions for $N\neq 0\mod 8$. The $3d$ time reversal operation reduces instead to $CT_{\rm 2d}$, \ie
\begin{equation}
    \chi_{\rm L} ^a\xmapsto{T} \chi_{\rm R}^a\,,\quad
    \chi_{\rm R}^a\xmapsto{T}-\chi_{\rm L}^a\,,
\end{equation}
and has an anomaly $N\mod 2$~\cite{Kaidi:2019tyf} (see \cref{footnote_2d_anomalies}). 

The model also enjoys an $\rO(N)$ internal symmetry.
We focus on a discrete subgroup $\bZ_2^C\subset {\rm O}(N)$ whose action is
\begin{equation}\label{eq_free_N_C_action}
    \Psi^a\xmapsto{C} \bar{C}^a\Psi^a\quad(\text{no sum})\,,\qquad
    \bar{C}^a=
    \begin{cases}
        -1 & \text{for }a\leq k\\
        +1& \text{for }a> k\,,
    \end{cases}
\end{equation}
with $k\leq N$. The internal symmetry acts on the $2d$ zero-modes as $(-1)^F$ on the first $k$ fields:
\begin{equation}
    \chi_{\rm L}^a\xmapsto{C} \bar{C}^a\chi_{\rm L}^a\,,\qquad
    \chi_{\rm R}^a\xmapsto{C} \bar{C}^a \chi_{\rm R}^a\,.
\end{equation}
This transformation per se is never anomalous. However the action of $CR$ is equivalent to $(-1)^{F_{\rm R}}$ on $N-k$ fermions and $(-1)^{F_{\rm L}}=(-1)^{F_{\rm R}}(-1)^F$ on $k$ fermions. Since chiral and antichiral fermions contribute oppositely to the mod 8 anomaly~\cite{2012PhRvB..85x5132R}, $CR$ is anomalous with coefficient $N-2k\mod 8$. This anomaly can only vanish for $k=N/2\mod 4$. Note that this implies that we must have $N=2\mod 4$ when $k$ is odd for $CR$ to be preserved by the defect.

Finally, \(C\) and \(R\) have a mixed anomaly. A simple way to see this is to compare the anomaly of \(R\) with that of \(CR\). As commented above, multiplying $R$ by $C$ the anomaly shifts by \(-2k\mod 8\). Since \(C\) itself is non-anomalous, this shift must be entirely due to the mixed \(C\)-\(R\) anomaly, whose coefficient is therefore \(-2k\mod 8=-k\mod 4\), up to the choice of sign convention for the \(\bZ_4\) generator. Therefore, for $k\neq 0\mod 4$, \(C\) and \(R\) cannot both be preserved by the defect.

The case $N=8$ is particularly interesting, since the $R$ anomaly vanishes and reflection-preserving boundary conditions can be constructed, at least in the free theory. However, the mixed anomaly implies that such boundary conditions must break the internal $\SO(8)$ symmetry. Indeed, consider the $\bZ_2$ subgroup $C\subset \SO(8)$ defined in~\eqref{eq_free_N_C_action} with $k=2$. The mixed $C$-$R$ anomaly is nontrivial, with coefficient $k=2\mod 4$, and therefore no simple boundary condition can preserve both symmetries. Consequently, any simple $R$-preserving monodromy defect must break $\SO(8)$.\footnote{This can be understood as a restriction of the mixed anomaly between $\SO(8)$ and chiral fermion parity $(-1)^{F_{\rm R}}$ for eight nonchiral Majorana fermions~\cite{AmitZohar}. The anomaly is reflected in the fact that the ground state in the $(-1)^{F_{\rm R}}$-twisted Hilbert space transforms projectively under $\SO(8)$~\cite{Polchinski:1998rr}.}

For $N=8$, an $R$-preserving monodromy defect also gives rise to exotic scattering processes analogous to the monopole scattering puzzle~\cite{vanBeest:2023dbu}. To see this, consider an incoming fermion in the $s$-wave channel, described by a $\chi_{\rm L}^a$ excitation. This is neutral under $R\simeq(-1)^{F_{\rm R}}$, whereas all ordinary outgoing $s$-wave fermions $\chi_{\rm R}^a$ are charged under $R$. Since the defect preserves $R$, the incoming fermion cannot be reflected into an ordinary outgoing fermion. Conservation of both $R$ and fermion parity rules out also outgoing multi-particle states consisting solely of right-moving fermions. Instead, the outgoing excitation must belong to an $(-1)^{F_{\rm R}}$-twisted sector of the $2d$ theory, as in the monopole scattering problem~\cite{vanBeest:2023dbu}. Such an excitation is attached to a topological $(-1)^{F_{\rm R}}$ symmetry line. A naïve uplift to $3d$ would suggest a topological $R$ symmetry surface connecting the outgoing excitation to the monodromy defect. However, since $R$ is a spacetime reflection in $3d$, the $3d$ interpretation of such a surface is less clear and deserves further investigation.

An explicit example is provided by the Maldacena--Ludwig boundary condition~\cite{Maldacena:1995pq}, discussed in the framework of chiral-parity-preserving boundary states in~\cite{Smith:2020nuf}. To describe this, it is convenient to use Abelian bosonization. Pairing the eight Majoranas into four complex fermions, we use the
bosonization dictionary
\begin{equation}
    \lambda_{\rm L,R}^j
    =\frac{\chi_{\rm L,R}^{2j-1}+i\chi_{\rm L,R}^{2j}}{\sqrt{2}}
    =\kappa_{\rm L,R}^j:e^{i\phi_{\rm L,R}^j}:,
    \qquad j=1,\ldots,4,
\end{equation}
where $\kappa_{\rm L,R}^j$ are numerical prefactors and the chiral bosons are normalized so that a vertex operator $:e^{iq\cdot\phi}:$ has conformal
weight $h=q^2/2$. Writing $u=(1,1,1,1)^T$, the discrete symmetries act as
\begin{equation}
    R:\quad
    \phi_{\rm L}\longmapsto\phi_{\rm L},
    \qquad
    \phi_{\rm R}\longmapsto\phi_{\rm R}+\pi u,
    \qquad
    T:\quad
    \phi_{\rm L}\longmapsto\phi_{\rm R},
    \qquad
    \phi_{\rm R}\longmapsto\phi_{\rm L}+\pi u\,.
\end{equation}
For $T$, the action $t\mapsto-t$ on the spacetime coordinate and antiunitarity are understood.

We represent the boundary condition through the following reflection matrix $\mathcal{R}$\footnote{The reflection matrix~\eqref{eq_ML_bosonic_gluing} is the representative used in~\cite{Tachikawa:2026cxd}, and is related to $\mathcal R_{\rm ST}=I-\frac12uu^T$ of~\cite{Smith:2020nuf}
by $\mathcal R=D\mathcal R_{\rm ST}D$, with
$D=\operatorname{diag}(-1,1,1,1)$.}
\begin{equation}\label{eq_ML_bosonic_gluing}
    \phi_{\rm L}(t,0)=\mathcal R\,\phi_{\rm R}(t,0)\,,
    \qquad
    \mathcal R=\frac12
    \begin{pmatrix}
        1&1&1&1\\
        1&1&-1&-1\\
        1&-1&1&-1\\
        1&-1&-1&1
    \end{pmatrix}\,.
\end{equation}
More precisely, accounting for the periodicities of the scalars, the boundary condition reads
\begin{equation}
\phi_{\rm L}-\mathcal R\phi_{\rm R} =
2\pi\left[ (n_1,n_2,n_3,n_4)+\frac{k}{2}(1,1,1,1)\right],
    \qquad
    n_i\in\bZ,\qquad k=0,1\,.
\end{equation}
In other words, the vector on the right-hand side has either four integer components or four half-integer components. The preservation of $R$ and $T$ follows immediately from $\mathcal R^2=\mathds{1}$ and $\mathcal R u=2(1,0,0,0)^T$.

The boundary condition also preserves a non-diagonally embedded $\mathrm{Spin}(8)$ subgroup of $\SO(8)_{\rm L}\times \SO(8)_{\rm R}$~\cite{Smith:2020nuf}. In particular, the boundary condition breaks the original $\SO(8)_{\rm diag}$ to $\mathrm{Spin}(7)\subset \SO(8)$, embedded through its eight-dimensional spinor representation.

Consider now an incoming fermion of the complex species $1$.
The reflection matrix tells us that the outgoing excitation is created by
\begin{equation}\label{eq_ML_outgoing_spinor}
    \lambda_{\rm L}^1
    \ \longrightarrow\
    \mathcal S_{\rm R}
    \propto
    :\exp\left[\frac{i}{2}
    \left(\phi_{\rm R}^1+\phi_{\rm R}^2+
    \phi_{\rm R}^3+\phi_{\rm R}^4\right)\right]:\, .
\end{equation}
This operator has conformal weight $h=1/2$ and charges $(1/2,1/2,1/2,1/2)$ under the four right-moving fermion-number currents. The OPE of $\mathcal S_{\rm R}$ with each $\lambda_{\rm R}^j$ has a square-root branch cut. It is therefore a twist field attached to a topological $(-1)^{F_{\rm R}}$ line ending at the boundary.

The attached topological line can be made explicit by writing
\begin{equation}\label{eq_ML_parity_string}
\mathcal S_{\rm R}(t,r) \propto
\exp\left(i\pi\int_0^r ds\,j_{\rm R}^{\rm tot}(t,s)\right)\lambda_{\rm L}^1(t,0)\, ,
\end{equation}
where the total right-moving fermion-number current is
\begin{equation}
    j_{\rm R}^{\rm tot}
    =\sum_{a=1}^4 j_{\rm R}^a,
    \qquad
j_{\rm R}^a=:(\lambda_{\rm R}^a)^\dagger\lambda_{\rm R}^a: =\frac{1}{2\pi}\partial_r\phi_{\rm R}^a\, .
\end{equation}
The exponential in \eqref{eq_ML_parity_string} represents a segment of the $(-1)^{F_{\rm R}}$ topological line. This rewriting also shows explicitly that the outgoing excitation is neutral under $R$, which acts as a shift $\phi_R\rightarrow\phi_R+\pi u$. The other incoming species and their conjugates similarly produce endpoints of the $(-1)^{F_{\rm R}}$ line, dressed by the corresponding boundary vertex operators.

Following~\cite{Tachikawa:2026cxd}, we can study the properties of the outgoing state. To describe a normalizable outgoing wavepacket centered at $r=r_0>0$ at $t=0$, we regulate the local insertion by a Euclidean-time displacement $\epsilon>0$:
\begin{equation}\label{eq_ML_regularized_state}
|\Psi_{\epsilon,r_0}\rangle=\frac{e^{-\epsilon H}\mathcal S_{\rm R}(0,r_0)|0\rangle}{
\bigl[\langle0|\mathcal S_{\rm R}^\dagger(0,r_0)e^{-2\epsilon H}\mathcal S_{\rm R}(0,r_0)|0\rangle\bigr]^{1/2}}
=\sqrt{2\epsilon}\,\mathcal S_{\rm R}(i\epsilon,r_0)|0\rangle\,.
\end{equation}
We take $\epsilon\ll r_0$, so that the packet is well separated from the boundary. 

Despite being normalizable and having finite width, an isolated excitation of the form \eqref{eq_ML_regularized_state} contains an infinite expectation value of the total number of the original free fermions and antifermions on the infinite line~\cite{Tachikawa:2026cxd}. This is due to an infinite cloud of arbitrarily soft excitations~\cite{Tong:2026apr}. Local observables constructed from conserved currents remain well-defined. For instance, the vacuum-subtracted energy density is
\begin{equation}\label{eq_ML_energy_density}
    \langle\Psi_{\epsilon,r_0}|
    \mathcal E_{\rm R}(t,r)
    |\Psi_{\epsilon,r_0}\rangle
    -
    \langle0|\mathcal E_{\rm R}(t,r)|0\rangle
    =
    \frac{\epsilon^2}{
    \pi\left[(r-r_0-t)^2+\epsilon^2\right]^2}\,,
\end{equation}
and its integral gives the finite total energy
\begin{equation}
    \langle H\rangle_{\Psi_{\epsilon,r_0}}
    =\frac{1}{2\epsilon}\,.
\end{equation}
Thus the energy remains localized in a right-moving packet centered at $r=r_0+t$, even though the number of free-fermion constituents is infinite.

The attached topological line can be detected from correlation functions of charged operators in the outgoing state. Let $\mathcal O_{\rm R}$ be any local operator charged under $(-1)^{F_{\rm R}}$, namely
\begin{equation}
    (-1)^{F_{\rm R}}\mathcal O_{\rm R}(-1)^{F_{\rm R}}
    =-\mathcal O_{\rm R}\,.
\end{equation}
At a fixed point $r>r_0$, consider the normalized correlator
\begin{equation}\label{eq_ML_normalized_correlator}
    \mathcal G_{\mathcal O}^{(\epsilon)}(t_1,t_2;r)
    =
    \frac{
    \langle\Psi_{\epsilon,r_0}|
    \mathcal O_{\rm R}^\dagger(t_1,r)
    \mathcal O_{\rm R}(t_2,r)
    |\Psi_{\epsilon,r_0}\rangle
    }{
    \langle0|
    \mathcal O_{\rm R}^\dagger(t_1,r)
    \mathcal O_{\rm R}(t_2,r)
    |0\rangle
    }\,.
\end{equation}
Recall that the boundary is at $r=0$, and the physical half-line is $r\geq0$. The outgoing excitation $|\Psi_{\epsilon,r_0}\rangle$ therefore propagates toward increasing $r$ along
\begin{equation}
    r_{\rm packet}(t)=r_0+t
\end{equation}
and crosses the point $r$ at which $\mO_R$ is inserted at time $t_*=r-r_0$. Since on any constant-time slice, the $(-1)^{F_{\rm R}}$ line runs from the boundary at $r=0$ to the endpoint $r=r_{\rm packet}(t)$, the point $r$ lies outside this
line for $t<t_*$ and inside it for $t>t_*$.

If $t_1$ and $t_2$ are both earlier than $t_*$, or both later than $t_*$, the line crosses either none or both of the two charged insertions. If instead $t_1<t_*<t_2$ or $t_2<t_*<t_1$, precisely one insertion is crossed, and the correlator acquires the $(-1)^{F_{\rm R}}$ charge of $\mathcal O_{\rm R}$. This gives 
\begin{equation}\label{eq_ML_line_signature}
\lim_{\epsilon\to0}\mathcal G_{\mathcal O}^{(\epsilon)}(t_1,t_2;r)
=\begin{cases}
+1\,, & (t_1-t_*)(t_2-t_*)>0\,,\\[2mm]
-1\,,& (t_1-t_*)(t_2-t_*)<0\,.
    \end{cases}
\end{equation}
At finite $\epsilon$, the result~\eqref{eq_ML_line_signature} applies when $|t_i-t_*|\gg\epsilon$ for $i=1,2$.

In three dimensions, the sign in~\eqref{eq_ML_line_signature} can in principle be detected by an interference experiment. For instance, we could couple a localized qubit at $\vec x$ to the three-dimensional field $\Psi_1+i\Psi_{2}$, and switch on this coupling near $t=t_1$ and $t=t_2$. For small $r=|\vec x|$, the coupling is dominated by the lowest partial wave, whose radial part contains $r^{-1}\lambda_{\rm R}^1$.

\subsection{Gross--Neveu model}\label{subsec_GN_model}

As a final example, we consider the $\rO(N)$ symmetric Gross--Neveu (GN) CFT. This can be thought of as the UV fixed point of the following Euclidean Lagrangian 
\begin{equation}\label{eq_GN_action}
\mL=\frac{1}2\sum_{a=1}^N\left(\Psi_a^T\sigma_2\gamma_E^\mu\pd_\mu\Psi_a+\sigma\Psi_a^T\sigma_2\Psi_a\right)+\frac{1}{2 g^2}\sigma^2\,,
\end{equation}
consisting of $N$ Majorana fermions and a pseudoscalar $\sigma$. The UV GN CFT is formally obtained for $g\rightarrow \infty$. Equivalently, the GN CFT can also be thought of as the critical IR fixed point of a Yukawa theory of a scalar and $N$ Majorana fermions. In this section we analyze monodromy defects in this model, with particular focus on the expectation value of $\sigma$.

The anomaly constraints discussed in the previous sections hold also when we deform the free fermion by interactions, and hence apply to the GN CFT as well. For instance, the crosscap defect discussed in~\cref{subsec_anomaly_crosscap} continues to carry fractional spin irrespective of the bulk couplings or upon the inclusion of non-anomalous degrees of freedom. Below we thus discuss the non-perturbative constraints that follow from our general analysis of $(-1)^F$ monodromy defects.

For the theory of a single Majorana fermion, which describes the $3d$ $\mathcal{N}=1$ supersymmetric Ising CFT \cite{Fei:2016sgs}, both $R$ and $T$ must be broken by the defect. Accordingly, no symmetry prevents the pseudoscalar $\sigma$ from acquiring a nonzero expectation value,
\begin{equation}\label{eq_GN_a_sigma_def}
\langle\sigma(r)\rangle=\sqrt{\mathcal{N}_{\sigma\sigma}}\frac{a_{\sigma}}{r^{\Delta_\sigma}}\,,
\end{equation}
where $r$ denotes the distance from the defect, $\Delta_{\sigma}$ is the pseudoscalar scaling dimension and $\mathcal{N}_{\sigma\sigma}$ is the two-point function normalization in the absence of the defect
\begin{equation}
    \langle\sigma(x)\sigma(0)\rangle \vert_{\text{no defect}}=\frac{\mathcal{N}_{\sigma\sigma}}{|x|^{2\Delta_{\sigma}}}\,.
\end{equation}
According to the most recent bootstrap results~\cite{Atanasov:2022bpi}, the pseudoscalar dimension is $\Delta_{\sigma}\simeq 0.584$ in this model.

In the $N=2$ model, instead, \ie~the ${\rm O}(2)$-symmetric Gross--Neveu theory of one Dirac fermion, anomalies enforce the breaking of $R$, but our general analysis places no other constraints. Since $\sigma$ is $C$-neutral, where $C$ acts as in~\cref{app:majorana}, and both $T$- and $R$-odd, we must have in particular $\langle\sigma\rangle=0$ whenever the defect preserves $CR$, $T$ or $T_D=CT$.

In general, anomalies imply that for odd $N$, $R$, $T$ and $CR$ must be broken by the defect, where $C$ is an arbitrary $\bZ_2$ subgroup of the internal $\rO(N)$ symmetry, and thus we expect $\langle\sigma\rangle\neq 0$. For even $N$ instead it is possible that there exist boundary conditions preserving either $T$, $R$ (for $N\equiv 0\mod 8$), or $CR$ for some choice of a $\bZ_2$ subgroup $C$ of the internal $\rO(N)$ symmetry, enforcing thus $\langle\sigma\rangle=0$.

In the following we will analyze explicitly monodromy defects at large $N$. We will find that, at large $N$, the fermion-parity twist defect always breaks $T$ and $CR$ dynamically, also for even $N$, at least if we insist on imposing unitary boundary conditions. This is to be contrasted to the free Dirac theory analyzed before, where we found both $T$- or $CR$-symmetric boundary conditions within the conformal manifold.

\subsubsection{Large \texorpdfstring{$N$}{N} saddle point}

Since our analysis will be limited to the leading nontrivial order in the large $N$ expansion, where the distinction between even and odd $N$ is immaterial,\footnote{More precisely, this is true for the defect with nonzero pseudoscalar condensate, which preserves the same symmetries for even and odd $N$.} we may directly take $N$ to be even and rewrite the action~\eqref{eq_GN_action} in terms of $N_D=N/2$ Dirac fermions. The action therefore reads
\begin{equation}
\mL=-\sum_{a=1}^{N_D}\left(\bar{\Psi}_{D,a}\gamma_E^\mu\pd_\mu\Psi_{D,a}+\sigma\bar{\Psi}_{D,a}\Psi_{D,a}\right)\,,
\end{equation}
where we neglected the $\sigma^2$ term in the $g\rightarrow\infty$ limit.

In the absence of a defect, at leading order in $1/N$, the two-point function of $\sigma$ is obtained by resumming fermion bubbles~\cite{Moshe:2003xn} and reads
\begin{equation}
\langle\sigma(x)\sigma(0)\rangle
=
\frac{4}{\pi^2N_D}\frac{1}{|x|^2}
+O\left(\frac{1}{N^2_D}\right)\,.
\end{equation}
Thus, to leading order at large $N$,
\begin{equation}\label{eq_GN_Delta_sigma_and_N}
\Delta_\sigma=1+O\left(\frac1N\right)\,,
\qquad
\mathcal N_{\sigma\sigma}
=
\frac{8}{\pi^2N}
+O\left(\frac1{N^2}\right)\,.
\end{equation}

For the sake of generality, we will focus on an arbitrary monodromy $e^{2\pi ib}$ for the natural $ \rU(1)\subset {\rm O}(N)$ acting on the Dirac fields. Similarly to~\eqref{eq_Dirac_gauge}, we realize this by introducing a background gauge field minimally coupled to the fermions,
\begin{equation}
    A=b\, d\theta\,,
\end{equation}
where we work in cylindrical coordinates as usual. In what follows it will be further convenient to work in an arbitrary number of dimensions $d$ in intermediate steps, to regularize the calculations.

As in the previous sections, we rescale the metric to AdS$_{d-1}\times \rS^1$ and decompose the fields in KK modes over the circle
\begin{equation}
    \Psi_{D,a}(x,\theta)=\sum_{s\in\bZ+\frac{1}{2}}\frac{1}{\sqrt{2\pi}}e^{i s\theta}e^{-i\frac\pi 4 \gamma^d}\psi^a_s(x)\,,\qquad
\sigma(x,\theta)=\sum_{\ell\in\bZ}e^{i\ell\theta}\sigma_\ell(x)\,,
\end{equation}
where $x$ denotes the coordinates on AdS$_{d-1}$ and $\gamma^d$ is the transverse gamma matrix, which at $d=3$ is the $2d$ chirality matrix $\gamma^d=\gamma_E^2=i\gamma_E^0\gamma_E^1$. Integrating over the circle, we then recast the AdS$_{d-1}$ action in
\begin{equation}
\mL=-\sum_{a=1}^{N_D}\sum_{s\in\bZ+\frac12}\left(\bar{\psi}^a_s\slashed{\nabla}\psi_s^a+(s-b)\bar\psi_s^a\psi_s^a\right)+i\sum_{a=1}^{N_D}\sum_{s\in\bZ+\frac12}\,\sum_{k\in\bZ}\sigma_k\bar{\psi}_{s+k}^a\gamma^d\psi_s^a\,.
\end{equation}
Integrating out the fermions, we obtain the large $N$ effective action for $\sigma$,
\begin{equation}\label{eq_GN_large_N_Seff}
S_{\rm eff}[\sigma]
=
-N_D\,\Tr\log\left(
\slashed{\nabla}\,\mathbf 1+M_b-i\gamma^d\Sigma
\right)\,,
\end{equation}
where $\mathbf 1$ denotes the identity in KK space and we defined
\begin{equation}
(M_b)_{s's}=(s-b)\delta_{s's}\,,
\qquad
\Sigma_{s's}=\sigma_{s'-s}\,.
\end{equation}
Here $\Tr$ acts on the AdS coordinates, spinor indices, and KK indices.

Invariance under rotations implies that all KK modes except $\sigma_0$ have vanishing expectation value,
\begin{equation}\label{eq_GN_sigma_exp}
\langle \sigma_k\rangle=
\begin{cases}
0\,, & k\neq 0\,,\\
\bar{\sigma}\,, & k=0\,.
\end{cases}
\end{equation}
Discrete symmetries may additionally impose $\bar{\sigma}=0$. In particular, choosing $C$ to act as in~\cref{app:majorana} on each Dirac fermion, $\sigma$ is odd under $CR$, and therefore a $CR$-invariant defect must have $\bar{\sigma}=0$. These considerations, however, do not exclude the possibility that $CR$ is spontaneously broken on the defect. In that case there are two degenerate defects, exchanged by $CR$, with expectation values $\bar{\sigma}$ equal in magnitude and opposite in sign. The corresponding $CR$-invariant defect is their direct sum.

To determine the most stable defect, we study the defect free energy $F(b,\bar{\sigma})$ on the ansatz~\eqref{eq_GN_sigma_exp}. Explicitly, diagonalizing the Dirac mass term via a chiral rotation, this is obtained from the partition function as
\begin{equation}\label{eq_GN_logZ}
    \log Z=N_D\sum_{\tilde{s}\in\bZ+\frac12-b}\text{tr}\log\left(\slashed{\nabla}+\sqrt{\tilde{s}^2+\bar{\sigma}^2}\right)\equiv-N_D \text{Vol}\left(\text{AdS}_{d-1}\right)F(b,\bar{\sigma})\,,
\end{equation}
where the trace now is on the AdS coordinates and the spinor indices. Below we take standard boundary conditions for all fermionic KK modes; we will comment on other choices at the end of this section.

It is convenient to compute the derivative of the free energy
\begin{equation}\label{eq_GN_der_F}
    \frac{\pd F(b,\bar{\sigma})}{\pd\bar{\sigma}^2}=-\sum_{\tilde{s}\in\bZ+\frac12-b}\frac{1}{2m}\langle\bar{\psi}\psi\rangle \Big\vert_{m=\sqrt{\tilde{s}^2+\bar{\sigma}^2}}\,.
\end{equation}
Here $\langle\bar{\psi}\psi\rangle\vert_{m}$ stands for the free Dirac bilinear condensate in AdS$_{d-1}$ with mass $m$. This is extracted from the coincident point limit of the Dirac fermion propagator
\begin{equation}
\langle\bar{\psi}\psi\rangle\vert_{m}=+\lim_{x\rightarrow x'} \tr G_m(x,x')\,,
\qquad G_m=(\slashed{\nabla}+m)^{-1}\,.
\end{equation}
The sum over KK modes may then be performed (numerically) in dimensional regularization. We then obtain the free energy difference integrating the result
\begin{equation}
F(b,\bar{\sigma})-F(b,0)=\int_0^{\bar{\sigma}^2}dx
 \frac{\pd F(b,\sqrt{x})}{\pd x}\,.
\end{equation}
We report further details in~\cref{app_GN}.

\begin{figure}[t]
    \centering
    \begin{subfigure}[t]{0.48\textwidth}
        \centering
        \includegraphics[width=\linewidth]{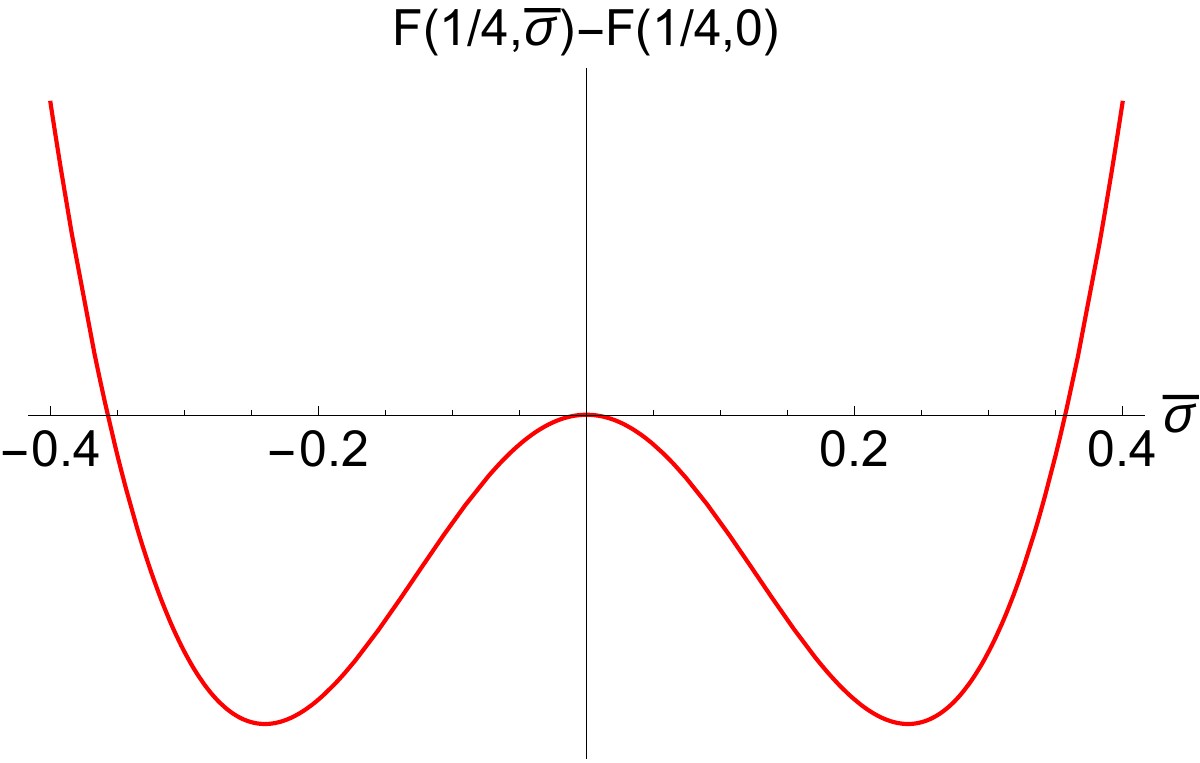}
        \caption{}
        \label{fig:GN_saddle_free_energy}
    \end{subfigure}
    \hfill
    \begin{subfigure}[t]{0.48\textwidth}
        \centering
        \includegraphics[width=\linewidth]{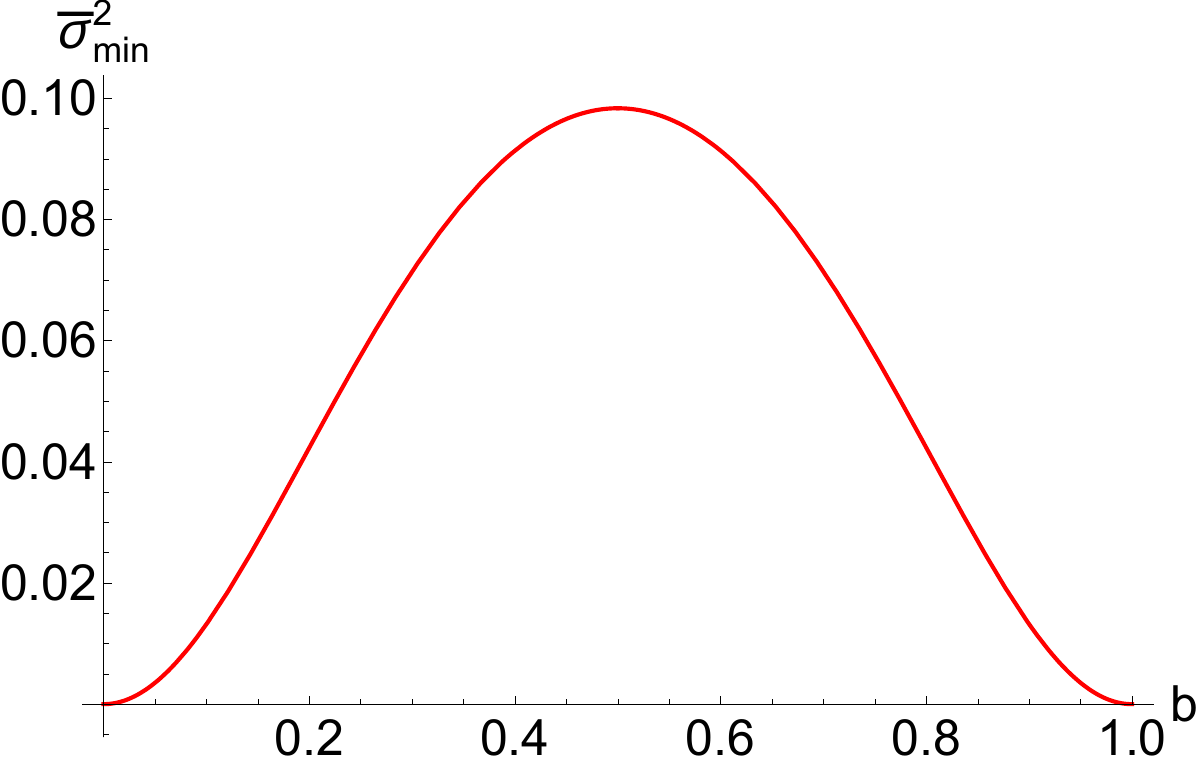}
        \caption{}
        \label{fig:GN_saddle_condensate}
    \end{subfigure}
    \caption{Large-$N$ saddle of the Gross--Neveu model. Left~\ref{fig:GN_saddle_free_energy}: free energy at $b=1/4$, displaying the two degenerate $CR$-breaking minima. Right~\ref{fig:GN_saddle_condensate}: condensate $\bar{\sigma}_{\min}^2$ as a function of the monodromy parameter.}
    \label{fig:GN_saddle}
\end{figure}

We find that $F(b,\bar{\sigma})$ admits a local maximum at $\bar{\sigma}=0$ for $b\neq 0$, and two absolute minima at opposite values of $\bar{\sigma}\neq 0$, see~\cref{fig:GN_saddle_free_energy} at $b=1/4$ for instance. Minimizing the free energy we then obtain the value of the condensate $\bar{\sigma}_{\rm min}$ from
\begin{equation}\label{eq_GN_condensate_condition}
 \left.   \frac{\pd F(b,\bar{\sigma})}{\pd\bar{\sigma}^2}\right\vert_{\bar{\sigma}=\bar{\sigma}_{\rm min}}=0\,.
\end{equation}
For small $b$ this equation can be solved analytically. We find
\begin{equation}\label{eq_GN_dF_small}
 \frac{\pd F(b,\bar{\sigma})}{\pd\bar{\sigma}^2}=\frac{\pi}{2}   \bar{\sigma}^2 \log 2-\frac{\pi  }{2}b ^2+O\left(\bar{\sigma}^4,\bar{\sigma}^2b^2,b^4\right)\,,
\end{equation}
from which we infer
\begin{equation}\label{eq_GN_small_sol}
    \bar{\sigma}_{\rm min}^2=\frac{b^2}{\log 2}+O\left(b^4\right)\,.
\end{equation}
For general monodromy $b$, we can solve~\eqref{eq_GN_condensate_condition} numerically. We plot our results for $\bar{\sigma}_{\rm min}^2$ in~\cref{fig:GN_saddle_condensate}. We find in particular 
\begin{equation}
\bar{\sigma}_{\rm min}^2\vert_{b=1/2}\simeq 0.0983359+O\left(\frac1{N_D}\right)\,.
\end{equation}
Using~\eqref{eq_GN_a_sigma_def} and~\eqref{eq_GN_Delta_sigma_and_N}, the one-point coefficient $a_{\sigma}$ is related to $\bar{\sigma}_{\rm min}$ by
\begin{equation}
    a_{\sigma}^2=\frac{\pi^2 N}{8}
    \bar{\sigma}^2_{\rm min}+O\left(1\right)\,,
\end{equation}
where we wrote the result in terms of the number of Majorana fields $N$.

\begin{figure}[t]
        \centering
        \includegraphics[width=0.7\linewidth]{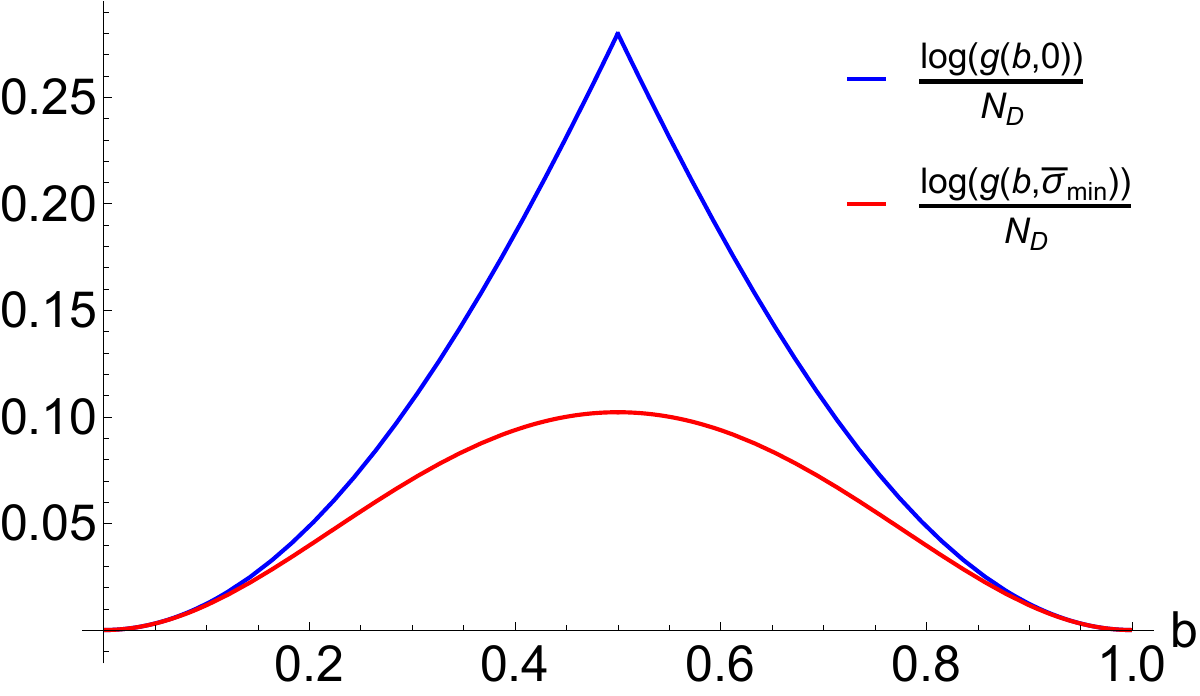}
    \caption{The value of $\log g$ for the $CR$ breaking defect (red) and the defect with $\bar{\sigma}=0$ (blue).}
    \label{fig:GN_logG}
\end{figure}

Using the regulated AdS volume $\text{Vol}(\AdS_2)=-2\pi$, we obtain the defect partition function, or $g$-function,
\begin{equation}
\log g(b,\bar{\sigma})=2\pi N_D F(b,\bar{\sigma})\,.
\end{equation}
Under defect RG, $g$ decreases monotonically~\cite{Friedan:2003yc,Cuomo:2021rkm}. Therefore, the minimum of the free energy is also a stable fixed point, as physically expected. In \cref{fig:GN_logG} we plot explicitly the defect $g$-function at the two fixed points.\footnote{At the $\bar{\sigma}=0$ fixed point the fermions decouple, so $\log g$ is $N_D$ times the free Dirac result. The latter can be obtained by integrating the $\rU(1)$ current one-point function on $\AdS_2\times \rS^1$,
\begin{equation}
\langle J_\theta\rangle
=
\frac{1}{8}\left(1-4b^2\right)\tan(\pi b)
=
\frac{1}{2\pi}
\left.\pd_b\log g\right|_{N_D=1}\,,
\end{equation}
computed in~\cite{Barkeshli:2025cjs}.
}

The above results at $b=1/2$ also apply to the $(-1)^F$ monodromy defect for odd $N\gg1$. In this case, however, the symmetric saddle with $\bar{\sigma}=0$ is absent. This can be seen explicitly by adding the contribution of the unpaired Majorana fermion to $\log Z$ in~\eqref{eq_GN_logZ}. Its contribution is given by the Pfaffian of the Majorana kinetic operator and, in particular, contains a zero mode of mass $\bar{\sigma}$. The boundary condition for this mode necessarily breaks $T$, and consequently the symmetry $\bar{\sigma}\rightarrow-\bar{\sigma}$ of the free energy is lost. This is clear by expanding around $\bar{\sigma}=0$,
\begin{equation}
\left.
\frac{\pd}{\pd\bar{\sigma}}
\log \operatorname{Pf}\left(\sigma_2(\slashed{\nabla}+\bar{\sigma})\right)
\right\vert_{\bar{\sigma}=0}
=
-\frac{1}{2}
\text{Vol}\left(\text{AdS}_2\right)
\left\langle \psi^{T} \sigma_2 \psi \right\rangle_{m=0}\,,
\end{equation}
where the condensate on the right-hand side was computed in~\eqref{eq:bilinear_majorana} (up to the $r^2$ Weyl factor). It is nonzero and changes sign between the two possible boundary conditions, making explicit the linear term in $\bar{\sigma}$ that lifts the degeneracy between the two saddles.

For even $N$ the saddle-point with $\bar{\sigma}=0$ in principle also defines a meaningful defect, at least for sufficiently small $b$. However, even upon imposing $CR$ symmetry, this may not be the most stable fixed point.
Indeed when the saddle develops a condensate $\bar{\sigma}=\pm\bar{\sigma}_{\rm min}$, the two signs correspond to two degenerate simple defects exchanged by $CR$ or $T$. We may therefore obtain an invariant defect by considering their direct sum, whose $g$-function is
\begin{equation}
g_{\rm SSB}(b)=2g(b,\bar{\sigma}_{\rm min})\,.
\end{equation}
By the $g$-theorem, when
\begin{equation}\label{eq_GN_g_condition}
2g(b,\bar{\sigma}_{\rm min})\leq g(b,0)\,,
\end{equation}
the non-simple defect, whose decomposition into two simple components exchanged by $T$ and $CR$ realizes spontaneous symmetry breaking according to our discussion in~\cref{sec_general}, cannot flow to the simple $CR$ preserving line and thus we expect it is RG stable.\footnote{In practice, we do not expect an RG flow connecting the non-simple line and the simple one. As we show below, the crossing of their $g$-functions occurs at parametrically small $b$, so one would expect such a flow, if present, to be controlled by a nearly marginal $CR$-even singlet operator. We find no such operator in the spectrum of the simple defect, since the $\Delta=1$ operator at $b=0$ is $\sigma$, which is $CR$-odd.}

For $b\sim O(1)$, the condition~\eqref{eq_GN_g_condition} is always satisfied at large $N_D$. More precisely, the value of the monodromy at which the non-simple defect $g$ function becomes smaller than that of the simple $CR$-preserving one can be determined from the small-$b$ and small-$\bar{\sigma}$ expansion in~\eqref{eq_GN_dF_small}. Substituting the solution~\eqref{eq_GN_small_sol} of the saddle-point equation back into the free energy yields
\begin{equation}
F(b,\bar{\sigma}_{\rm min})-F(b,0)
=
-\frac{\pi}{4\log 2}b^4+O(b^6)\,.
\end{equation}
The crossing value $b_g$ is therefore determined by
\begin{equation}
\log 2
+
2\pi N_D
\left[
F(b_g,\bar{\sigma}_{\rm min})-F(b_g,0)
\right]
=0\,,
\end{equation}
which gives
\begin{equation}
b_g
=
\left[
\frac{2(\log 2)^2}{\pi^2N_D}
\right]^{1/4}
+O\left(N_D^{-3/4}\right)\,.
\end{equation}

Finally, we also checked whether an alternative saddle could be obtained by imposing alternate boundary conditions on the $s=1/2$ mode. Such boundary conditions are compatible with unitarity only when 
\begin{equation}
    \bar{\sigma}^2\leq b-b^2\,.
\end{equation}
We find that all solutions with $\bar{\sigma}\neq 0$ of the corresponding saddle-point equation are maxima of the free energy and, moreover, violate this unitarity bound. Thus they do not give additional physical defect fixed points.

\subsubsection{The defect operator spectrum}

Let us now study the spectrum. The formalism is the same for both $\bar{\sigma}=0$ and $\bar{\sigma}\neq0$, so we discuss the two fixed points together.

Focusing on standard boundary conditions, the fermion scaling dimensions are
\begin{equation}
\Delta_{\bar{s}}=\frac12+\sqrt{\bar{s}^2+\bar{\sigma}^2}+O\left(\frac{1}{N_D}\right)\,,
\qquad
\bar{s}\in\bZ+\frac12-b\,.
\end{equation}
Similarly, composite bilinears transforming in nontrivial irreducible representations of $\rU(N_D)\subset {\rm O}(N)$ have dimensions given by the sum of the constituent fermion dimensions at leading order in $1/N_D$.

The singlets acquire instead large anomalous dimensions. To determine the corresponding spectrum, we proceed as in~\cite{Cuomo:2021kfm}. We expand the large-$N$ effective action~\eqref{eq_GN_large_N_Seff} to quadratic order in the fluctuations of $\sigma$,
\begin{equation}\label{eq_broken_saddle_quadratic_action}
S_{\mathrm{eff}}^{(2)} =\frac{N_D}{2}\sum_{k\in\bZ}
    \int_{\AdS_{d-1}}d^{d-1}x\sqrt{g_x}
    \int_{\AdS_{d-1}}d^{d-1}y\sqrt{g_y}\,
    \delta\sigma_k(x)B^{(k)}(x,y;\bar\sigma)
    \delta\sigma_{-k}(y)\,.
\end{equation}
To express the kernel, it is useful to define the inverse Dirac operator in the background $\bar\sigma$,
\begin{equation}
\label{eq_broken_saddle_fermion_propagator}
G_{\bar{s}}^{(\bar\sigma)}(x,y)
=
\left(\slashed{\nabla}+\bar{s}-i\bar\sigma\gamma^d\right)^{-1}(x,y)\,.
\end{equation}
Then $B^{(k)}(x,y;\bar\sigma)$ can be written as an infinite sum over KK modes,
\begin{equation}
\label{eq_GN_broken_saddle_bubble}
B^{(k)}(x,y;\bar\sigma)
=
\sum_{\bar{s}\in\bZ+\frac12-b}
B_{\bar{s}}^{(k)}(x,y;\bar\sigma)\,,
\end{equation}
where $B_{\bar{s}}^{(k)}(x,y;\bar\sigma)$ is a fermion bubble in AdS$_{d-1}$,
\begin{equation}
\label{eq_GN_broken_saddle_single_bubble}
B_{\bar{s}}^{(k)}(x,y;\bar\sigma)
=
-\tr\left[
\gamma^d G_{\bar{s}+k}^{(\bar\sigma)}(x,y)
\gamma^d G_{\bar{s}}^{(\bar\sigma)}(y,x)
\right]\,.
\end{equation}
The propagator of the $k$th KK mode of $\delta\sigma$ is obtained by inverting $B^{(k)}(x,y;\bar\sigma)$, and therefore contains the information about the defect operator spectrum, for instance through its decomposition into defect conformal blocks~\cite{Billo:2016cpy}. In practice, the operator dimensions can be extracted without explicitly performing this inversion, as we now review.

For this purpose, it is convenient to express the fermion bubble in its spectral representation on AdS$_{d-1}$  (see \eg~\cite{Carmi:2018qzm}),
\begin{equation}
\label{eq_broken_bubble_spectral_representation}
    B_{\bar{s}}^{(k)}(x,y;\bar\sigma)
    =
    \int_{-\infty}^{\infty}d\nu\,
    \Omega_\nu(x,y)
    \widetilde B_{\bar{s}}^{(k)}(\nu;\bar\sigma)\,,
\end{equation}
where $\Omega_\nu(x,y)$ is the harmonic function on AdS$_{d-1}$ and $\widetilde B_{\bar{s}}^{(k)}(\nu;\bar\sigma)$ is the corresponding spectral density. The spectral density of the full kernel is then
\begin{equation}
\label{eq_full_broken_bubble_spectral}
    \widetilde B^{(k)}(\nu;\bar\sigma)
    =
    \sum_{\bar{s}\in\bZ+\frac12-b}
    \widetilde B_{\bar{s}}^{(k)}(\nu;\bar\sigma)\,.
\end{equation}
The spectral representation turns the convolution inverse into an ordinary algebraic inverse. Thus the $\delta\sigma_k$ propagator is proportional to $[\widetilde B^{(k)}(\nu;\bar\sigma)]^{-1}$, whose poles determine the dimensions of defect operators through
\begin{equation}
    \nu_{\rm pole}
    =
    \pm i\left(\Delta-\frac{d-2}{2}\right)\,.
\end{equation}
Equivalently, setting $d=3$, the conformal dimensions are determined by the zeros of~\eqref{eq_full_broken_bubble_spectral},
\begin{equation}\label{eq_GN_spectrum_eq}
\widetilde B^{(k)} \left(i\left(\Delta-\frac12\right);
    \bar\sigma\right)= 0\,.
\end{equation}

Here we focus on the $0$ KK momentum sector, describing defect operators which are invariant under transverse rotations. To compute the spectral density we need to invert~\eqref{eq_broken_bubble_spectral_representation} and sum over the KK modes in dimensional regularization. This can be done numerically; we report some details in~\cref{app_GN}. 

\begin{figure}[t]
        \centering
        \includegraphics[width=0.6\linewidth]{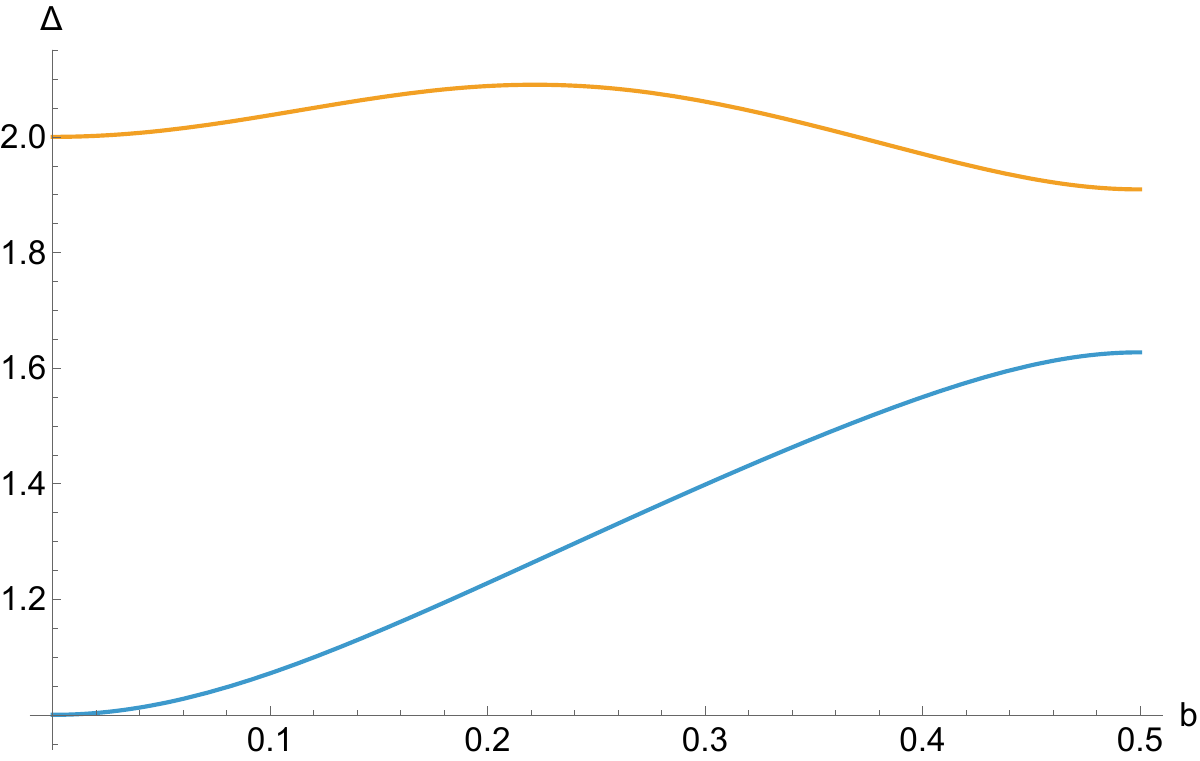}
    \caption{The dimensions of the two lightest defect scalar operators which are uncharged under transverse rotations for $\bar{\sigma}=\bar{\sigma}_{\rm min}$.}
    \label{fig:GN_Delta_broken}
\end{figure}

The two lowest-dimensional operators in this channel can be understood as the interacting continuations of the two singlet fermion bilinears
\begin{equation}
\sum_{a=1}^{N_D}\bar{\Psi}_{D,a}\Psi_{D,a}\propto \sigma\,,
\qquad
i\sum_{a=1}^{N_D}\bar{\Psi}_{D,a}\gamma^2_E\Psi_{D,a}\equiv J^\theta\,,
\end{equation}
which at $b=0$ have dimensions $\Delta=1$ and $\Delta=2$, respectively. Only one of them appears in the bulk-to-defect OPE of $\sigma$ at $b=0$, while the other is forbidden by both $T$ and $C$, and therefore has vanishing residue in the $\sigma$ two-point function.

For generic $b$, time-reversal and $C$ are broken and the two operators can mix, so that both couple to $\sigma$. In~\cref{fig:GN_Delta_broken} we show the dimensions of the two resulting eigenstates along the fixed point with $\bar{\sigma}=\bar{\sigma}_{\rm min}$. Both are irrelevant for $b>0$, consistently with the expected stability of the defect fixed point.\footnote{In~\cite{Giombi:2022vnz} the authors studied a line defect UV fixed point obtained by integrating $\sigma$ on the trivial line defect. It would be interesting to study the fate of this defect fixed point also at $b\neq0$, with $\sigma$ replaced by the lowest dimensional operator in its bulk-to-defect OPE.} In particular, at $b=\frac12$ the corresponding dimensions read
\begin{equation}
\Delta_1\vert_{b=\frac12} = 1.6272+O\left(\frac{1}{N_D}\right)\,,\qquad
\Delta_2\vert_{b=\frac12} = 1.9091+O\left(\frac{1}{N_D}\right)\,.
\end{equation}

As $b\to0$, the higher-dimensional operator decouples from $\sigma$, in the sense that its residue in $[\widetilde B^{(k)}(\nu;\bar{\sigma}_{\rm min})]^{-1}$ vanishes. This is in agreement with its identification with $i\sum_{a=1}^{N_D}\bar{\Psi}_{D,a}\gamma^2_E\Psi_{D,a}$, while the lower-dimensional operator reduces to $\sum_{a=1}^{N_D}\bar{\Psi}_{D,a}\Psi_{D,a}$, which is the Hubbard--Stratonovich field $\sigma$ itself on the defect. At $b=1/2$, the defect is instead invariant under $RT=CRT_D$, under which $\sigma$ is even. We find that the lower-dimensional operator now decouples from $\sigma$ and therefore we expect it is $CRT_D$-odd. This is the operator continuously connected to $\sum_{a=1}^{N_D}\bar{\Psi}_{D,a}\Psi_{D,a}$, which is $CRT_D$-even at $b=0$. Conversely the operator connected to $i\sum_{a=1}^{N_D}\bar{\Psi}_{D,a}\gamma^2_E\Psi_{D,a}$, which is $CRT_D$ odd at $b=0$, becomes the $CRT_D$-even operator that couples to $\sigma$ at $b=1/2$.

\begin{figure}[t]
    \centering
    \begin{subfigure}[t]{0.46\textwidth}
        \centering
        \includegraphics[width=\linewidth]{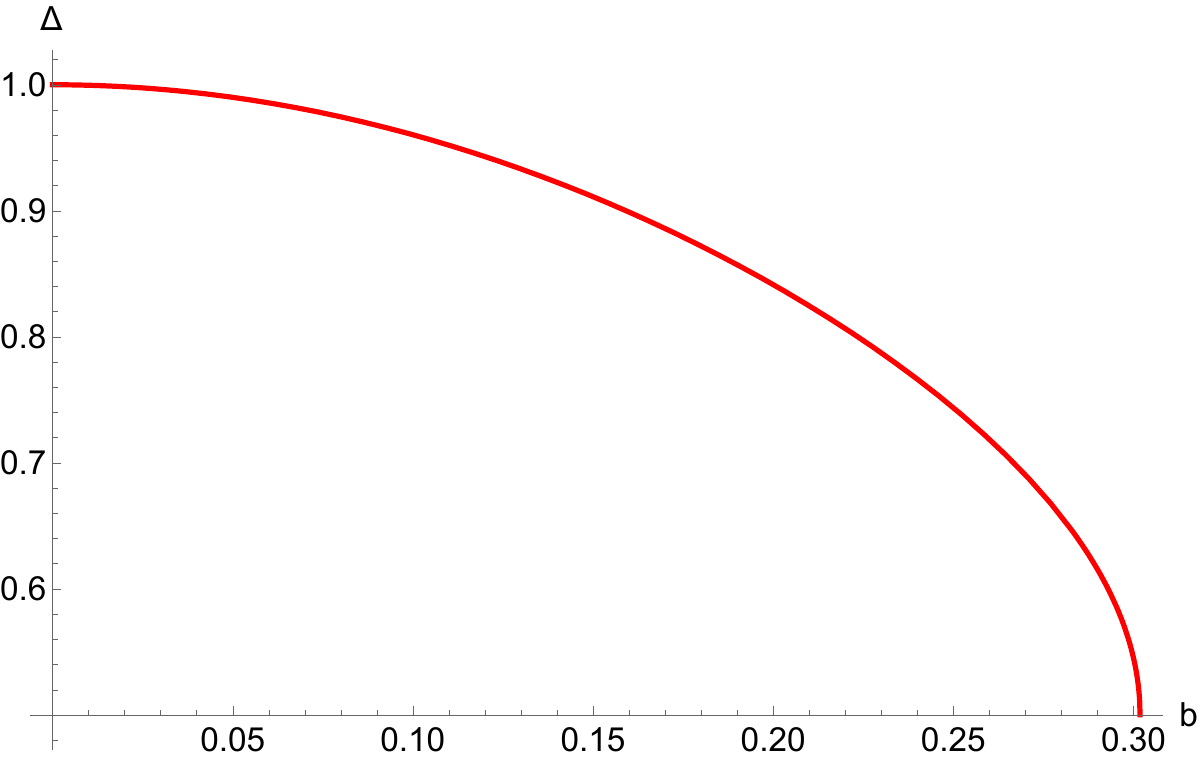}
        \caption{}
        \label{fig:GN_Delta_unbroken}
    \end{subfigure}
    \hfill
    \begin{subfigure}[t]{0.5\textwidth}
        \centering
        \includegraphics[width=1\linewidth]{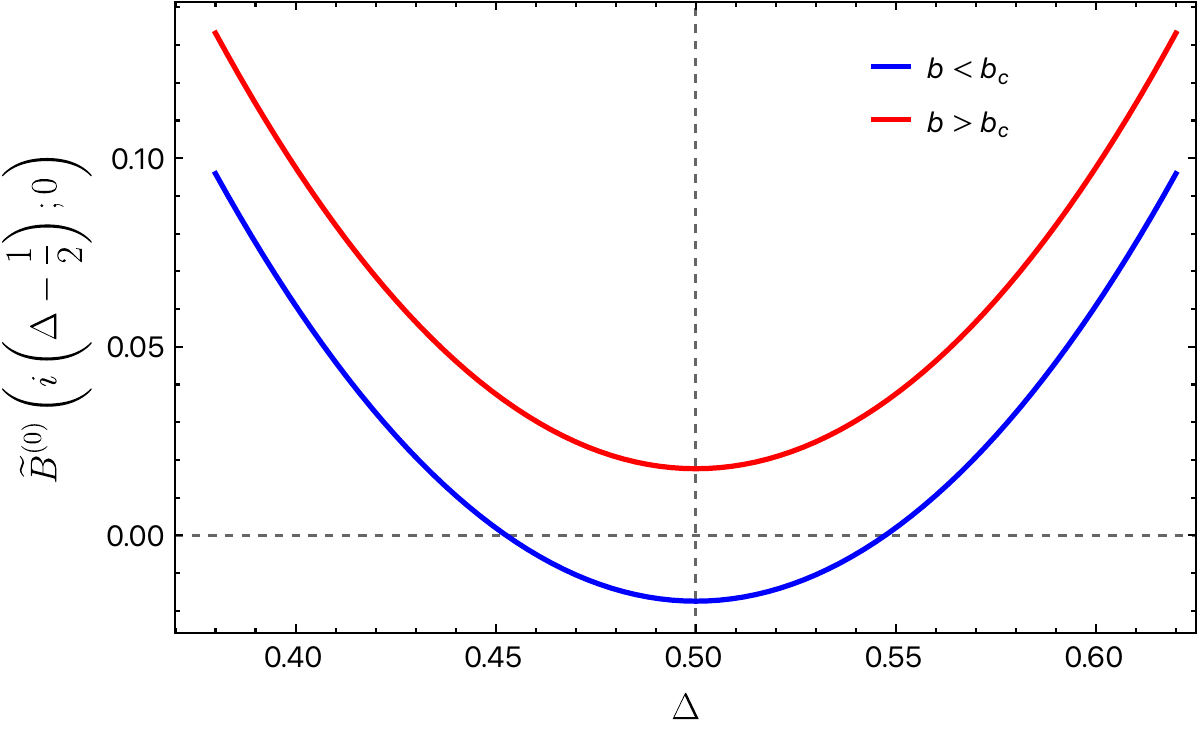}
        \caption{}
        \label{fig:GN_merger}
    \end{subfigure}
    \caption{Results at the $\bar{\sigma}=0$ fixed point: Left~\ref{fig:GN_Delta_unbroken}: dimension of the lightest defect scalar operator for $0\leq b\leq b_c\simeq 0.3018$. Right~\ref{fig:GN_merger}: plot of the inverse spectral density at $b\simeq 0.2998<b_c$ and at $b\simeq 0.3038>b_c$.}
    \label{fig:GN_unbroken}
\end{figure}

We also computed the dimension of the lowest-dimensional operator at the $\bar{\sigma}=0$ fixed point with standard boundary conditions. The result is shown in~\cref{fig:GN_unbroken}. We find that this operator has real dimension $\Delta<1$ for $0<b\leq b_c$, where
\begin{equation}
    b_c=0.3018\,.
\end{equation}
At $b=b_c$, its dimension reaches $\Delta=1/2$, while for $b>b_c$ the solutions of~\eqref{eq_GN_spectrum_eq} become complex. We therefore expect that, for $b\leq b_c$, this relevant operator triggers an RG flow toward the $CR$-breaking fixed point with nonzero pseudoscalar condensate. At $b=b_c$, two zeros of the inverse spectral density collide and subsequently move into the complex plane for $b>b_c$. We expect this mechanism to be associated with a fixed-point annihilation phenomenon~\cite{Kaplan:2009kr,Gorbenko:2018ncu}: the $CR$-preserving fixed point merges with a UV fixed point connected to it by the double-trace deformation $\widehat{\mathcal O}^2$, where $\widehat{\mathcal O}$ is the lowest-dimensional operator in the bulk-to-defect OPE of $\sigma$. Indeed, at large $N_D$, $\Delta_{\widehat{\mathcal O}^2}=2\Delta+O(1/N_D)$, and the deformation becomes marginal precisely at $\Delta=1/2$. Thus the $CR$-preserving fixed point with standard boundary conditions does not define a unitary DCFT for $b>b_c$, and in particular at $b=1/2$. We checked that the same conclusion holds for the fixed point obtained by switching the $s=1/2$ mode to alternate boundary conditions, for which the critical monodromy beyond which the lowest scaling dimension becomes complex is smaller, $b_c\vert_{\rm alt}\simeq 0.144$.

\section{Monodromy defects for continuous symmetries}\label{sec_continuous_monodromy}

\subsection{Fractional-charge Wilson line in \texorpdfstring{$3d$}{3d} Abelian gauge-matter theories}\label{subsec_QED3}

In this section we study Abelian gauge theories coupled to $N_f>1$ matter fermions. We begin with theories that can be obtained as the IR limit of the following Lagrangian
\begin{equation}\label{eq_QED3_N}
   \mL=-\sum_{\alpha=1}^{N_f}\bar{\Psi}_\alpha(\slashed{\pd}-i\slashed{a})\Psi_\alpha\,,
\end{equation}
where $a_\mu$ is the dynamical $\rU(1)$ gauge field. We omitted the gauge kinetic term since it is irrelevant at the IR fixed point.

As is well known, the Lagrangian~\eqref{eq_QED3_N} does not completely specify the quantum theory. Indeed, the parity anomaly implies that a gauge-invariant regularization of the fermion determinant generally requires parity-odd Chern--Simons terms. In particular, for odd $N_f$ gauge invariance is incompatible with time-reversal and reflection symmetry, while for even $N_f$ a symmetry-preserving regularization exists. Different choices of regularization can therefore define distinct theories, which we will discuss below. 

The maximally parity-breaking regularization describes a theory that, upon varying the diagonal fermion mass $m\bar{\Psi}_{\alpha}\Psi_{\alpha}$ from $-\infty$ to $+\infty$, interpolates between a Coulomb phase with a gapless photon and a level $\pm N_f$ Chern--Simons topological theory, with the sign depending on the regularization. We will refer to this as the \emph{naïve} regularization of~\eqref{eq_QED3_N}. Its internal symmetry group is
\begin{equation}\label{eq_internal_QED3}
    G=\left(\mathrm{PSU}(N_f)\times \rU(1)_T\right)
    \rtimes\bZ_2^C\,.
\end{equation}
The flavor symmetry is $\mathrm{PSU}(N_f)\cong\SU(N_f)/\bZ_{N_f}$, since transformations in the center of $\SU(N_f)$ are equivalent to gauge transformations. Charge conjugation acts as in~\cref{app:majorana}, while the topological symmetry $\rU(1)_T$ is generated by the current
\begin{equation}
    J_T=\frac{*da}{2\pi}\,.
\end{equation}

Other regularizations of~\eqref{eq_QED3_N} can be obtained by adding bare Chern--Simons terms at integer level $k$ to the maximally parity-breaking theory. In particular, for even $N_f$ a reflection-invariant regularization is obtained by adding a Chern--Simons term at level $N_f/2$. Upon varying the diagonal fermion mass, this theory interpolates between Chern--Simons topological theories at levels $-N_f/2$ and $N_f/2$. The Chern--Simons coupling modifies Gauss's law, so that monopole operators carry an induced gauge charge. Gauge-invariant monopole operators of topological charge $q$ consequently transform in representations of $\SU(N_f)$ with $N_f$-ality $qN_f/2\mod N_f$. As a result, the faithful internal symmetry group is
\begin{equation}
    G=\frac{\SU(N_f)\times\rU(1)_T}
    {\bZ_{N_f}}\rtimes\bZ_2^C\,,
\end{equation}
where the quotient is generated by the element $\left(e^{2\pi i/N_f}\mathds{1}_{N_f},e^{-i\pi}\right) \in\SU(N_f)\times\rU(1)_T$.

Below we discuss first the maximally parity breaking theory, with symmetry group~\eqref{eq_internal_QED3}, and then comment on the extension of our analysis to the other models.

The theory~\eqref{eq_QED3_N} has a mixed anomaly between the $\rU(1)_T$ and the $\text{PSU}(N_f)$ group~\cite{Komargodski:2017dmc}, that stems from the fact that on a nontrivial $\text{PSU}(N_f)$ bundle, the gauge field and hence $J_T$ are improperly quantized
\begin{equation}\label{eq_quantization_w2}
\int_{\Sigma}\frac{da}{2\pi}
=
\int_{\Sigma} *J_T
=
\frac{1}{N_f}
\int_{\Sigma} w_2^{\mathrm{PSU}(N_f)} \mod \bZ\,,
\end{equation}
where $\int_{\Sigma} w_2^{\mathrm{PSU}(N_f)}$ is represented by an integer defined modulo $N_f$. The anomaly theory is given by 
\begin{equation}\label{eq_I4_QED3}
\cI_{4}
=
\frac{2\pi i}{N_f}
\int_{X_4}
\left[\frac{dA_T}{2\pi}\right]\smile w_2^{\mathrm{PSU}(N_f)} \, .
\end{equation}
Note that charge conjugation acts on the background fields as
\begin{equation}
    (A_T,w_2^{\mathrm{PSU}(N_f)})\xmapsto{C}(-A_T,-w_2^{\mathrm{PSU}(N_f)})\,.
\end{equation}

We would like to discuss monodromy defects for the topological monopole symmetry. To this aim, we introduce a background gauge field $A_\mu^T$, that couples to the topological current as
\begin{equation}\label{eq_bkgd_AT}
    S_{\text{bkgd}}=\int A_T\wedge * J_T=\int \frac{d A_T}{2\pi}\wedge a\,.
\end{equation}
The monodromy defect is defined by prescribing the holonomy of the background gauge field $A_T$ around any curve $\gamma$ linking the defect worldline $L$:
\begin{equation}
    \exp\!\left(i\oint_\gamma A_T\right)
    =
    e^{2\pi i q}\,,
\end{equation}
where $q\sim q+1$ is the monodromy parameter.
Equivalently, $A_T$ has distributional curvature supported on $L$,
\begin{equation}
    dA_T = 2\pi q\,\delta_2(L),
\end{equation}
where $\delta_2(L)$ is the Poincaré-dual two-form delta-function to the line $L$. Plugging back in~\eqref{eq_bkgd_AT} this gives explicitly
\begin{equation}
    S_{\text{bkgd}}= q \int_L a\,.
\end{equation}
Thus, for a chosen lift of the monodromy parameter, the defect is represented as a Wilson line of charge $q$. In other words, a charge $q$ Wilson line implements a nontrivial monodromy $q-\lfloor q\rfloor$. 

Perturbatively, for a given (possibly trivial) monodromy, different choices of $q$ lead to different conformal defects, distinguished by the sourced electric field. At strong coupling, as in the IR fixed point of the theory~\eqref{eq_QED3_N}, the electric field may be screened by the matter fields and it is in general nontrivial to determine which Wilson lines flow to different DCFTs and if they source a nontrivial electric field. Our analysis below will provide some non-perturbative constraints on the space of such Wilson lines when $q$ is not an integer.

For generic $q$, the maximal internal symmetry group compatible with the monodromy $e^{2\pi i q}$ is $\mathrm{PSU}(N_f)\times \rU(1)_T$, since $C$ sends $e^{2\pi i q\, Q_T}\rightarrow e^{-2\pi i q\, Q_T}$, where $Q_T$ is the topological charge. At the special point $q=1/2\mod 1$, instead, the monodromy $e^{i\pi Q_T}$ is invariant under charge conjugation, and the full internal symmetry group is restored. Below we argue that the anomaly~\eqref{eq_I4_QED3} implies that
\begin{itemize}
    \item For every $N_f>1$, there cannot exist a globally single-valued family of isolated simple boundary conditions that preserves $\mathrm{PSU}(N_f)$ for all $q\in\bR/\bZ$. 
    \item For even $N_f$, at the $C$-invariant point $q=1/2+\bZ$, a simple $\mathrm{PSU}(N_f)$-preserving boundary condition cannot also be invariant under charge conjugation.
\end{itemize}

To see this, let us consider the reduction of the anomaly~\eqref{eq_I4_QED3} on a manifold $\rS^1\times \Sigma$ with background $A_T=q d\theta$ along the $\rS^1$. We may regard $q$ mod $1$ as a coupling of the reduced theory. The anomaly~\eqref{eq_I4_QED3} implies that for a nontrivial $\mathrm{PSU}(N_f)$ bundle over $\Sigma$ the partition function over $\rS^1\times \Sigma$ is not invariant under $q\rightarrow q+1$
\begin{equation}\label{eq_QED3_coupling_pt}
\begin{split}
    Z[A_T=(q+1) d\theta,w_2^{\mathrm{PSU}(N_f)}]=e^{\frac{2\pi i}{N_f}\int_{\Sigma} w_2^{\mathrm{PSU}(N_f)}}Z[A_T=q d\theta,w_2^{\mathrm{PSU}(N_f)}]\,,
\end{split}
\end{equation}
which can be interpreted as an anomaly in the space of coupling constants \cite{Cordova:2019jnf,Cordova:2019uob}
\begin{equation}\label{eq_QED3_coupling_anomaly}
    \cI_3^{(e^{2\pi iq Q_T})}=\frac{2\pi i}{N_f}
\int_{X_3}
dq\smile w_2^{\mathrm{PSU}(N_f)}\,.
\end{equation}
This anomaly implies that there cannot exist a globally single-valued continuous family of isolated simple boundary conditions $\mathcal{B}(q)$ for the fields near the defect such that both $\mathcal{B}(q+1)=\mathcal{B}(q)$ and the $\mathrm{PSU}(N_f)$ symmetry are preserved for all values of $q$.

A simple way to realize this obstruction is through a level crossing between distinct $\mathrm{PSU}(N_f)$-preserving boundary conditions as $q$ is varied. In such a scenario, the physical periodicity $q\sim q+1$ is realized through a nontrivial permutation of the different branches rather than by a single periodic boundary condition. If there is a unique crossing in the interval $0<q<1$, charge conjugation, which acts as $q\rightarrow 1-q$, requires it to occur at the fixed point $q_c=1/2$. Alternatively, $\mathrm{PSU}(N_f)$-preserving boundary conditions on the defect may fail to exist for some values of $q$.

At $q=1/2$, the anomaly~\eqref{eq_I4_QED3} further implies a mixed $C-\mathrm{PSU}(N_f)$ anomaly $\cI_3^{(e^{i\pi Q_T})}$ for the theory over $\Sigma$. Indeed, considering again a nontrivial $\mathrm{PSU}(N_f)$ bundle over $\Sigma$, we have
\begin{equation}\label{eq_QED3_mixed_C_pt}
\begin{split}
    Z[A_T=\tfrac{1}{2}d\theta,w_2^{\mathrm{PSU}(N_f)}]
    &=Z[A_T=-\tfrac{1}{2}d\theta,-w_2^{\mathrm{PSU}(N_f)}]\\
    &=Z[A_T=\tfrac{1}{2}d\theta,-w_2^{\mathrm{PSU}(N_f)}]
    \exp\left(\frac{2\pi i}{N_f}\int_{\Sigma} w_2^{\mathrm{PSU}(N_f)} \right)\,.
\end{split}
\end{equation}
$Z[A_T=\tfrac{1}{2}d\theta,-w_2^{\mathrm{PSU}(N_f)}]\equiv Z_C[A_T=\tfrac{1}{2}d\theta,w_2^{\mathrm{PSU}(N_f)}]$ is the $C$-transformed partition function for the reduced theory on $\Sigma$. For even $N_f$, the phase in~\eqref{eq_QED3_mixed_C_pt} therefore represents the following mixed anomaly
\begin{equation}\label{eq_QED3_mixed_C}
    \cI_3^{(e^{i\pi Q_T})}
    =
    \pi i
    \int_{X_3}
    A_C\smile \widetilde w_2^{\mathrm{PSU}(N_f)}\,,
\end{equation}
where $A_C$ is the $\bZ_2$ background gauge field for charge conjugation and $\widetilde w_2^{\mathrm{PSU}(N_f)}$ denotes the mod-$2$ reduction of $w_2^{\mathrm{PSU}(N_f)}$.
The reason why this is an anomaly only for even\footnote{Mathematically, this can be seen as the fact that turning on a $C$ background $A_C\in H^1(M,\bZ_2)$ makes $w_2\in H^2(M,\bZ_{N_f,\rho})$, \ie~with $\bZ_{N_f}$ local coefficients twisted by the $\bZ_2$ sign action. Then $A_C\smile w_2\in H^3(M,\bZ_2\otimes\bZ_{N_f, \rho})\cong H^3(M,\bZ_{\gcd(2,N_f)})$ which is trivial if $N_f$ is odd. If $N_f$ is even, one can think of taking the mod-2 reduction of $w_2$, namely $\tilde{w}_2=w_2 \mod 2$, and then $A_C\smile\tilde{w}_2\in H^3(M,\bZ_2)$ is well defined. For odd $N_f$, mod‑2 reduction is trivial since $\bZ_{N_f}/2\bZ_{N_f}=0$.} $N_f$ is that the $2d$ partition function is in general ambiguous by the following counterterm~\cite{Cordova:2019jnf}
\begin{equation}\label{eq_QED3_red_ct}
    \frac{2\pi i k}{N_f}\int_{\Sigma }w_2^{\mathrm{PSU}(N_f)}\,,
    \qquad
    k\in\bZ\,,
\end{equation}
which contributes to the phase in~\eqref{eq_QED3_mixed_C_pt} with a factor
\begin{equation}
-\frac{4\pi i k}{N_f}\int_{\Sigma}w_2^{\mathrm{PSU}(N_f)}\,.
\end{equation}
Hence the anomaly can be canceled only if $2k=1\mod N_f$, which is possible for odd $N_f$ but not for even $N_f$. Accordingly, for even $N_f$ the anomaly~\eqref{eq_QED3_mixed_C} is $\bZ_2$-valued.

The mixed anomaly~\eqref{eq_QED3_mixed_C} implies that a simple half-charge Wilson line cannot preserve both charge conjugation and the $\mathrm{PSU}(N_f)$ internal group. In the former case, we expect two distinct, symmetry-related boundary conditions at $q=1/2$, exchanged by the action of $C$.

The physical interpretation of this result is simple: we expect that the charge $q=1/2$ and the charge $q=-1/2$ Wilson lines furnish distinct nontrivial defects preserving the internal symmetry group. In particular we expect both lines to induce a non-zero and opposite one-point functions for the electric field, \ie~the topological current\footnote{This prediction is trivial to check at large $N_f$, where only Wilson lines of charge $q\sim N_f$ are screened~\cite{Aharony:2022ntz,Aharony:2023amq}.}
\begin{equation}
    \langle F^{0i}\rangle_{q=\pm\frac12}=\pm c_{J}\frac{ x^i}{ r^3}\,,
\end{equation}
where we assumed coordinates $(t,x,y)$, with the line sitting at $x=y=0$, and $c_{J}$ parametrizes the current one-point function. This is a nontrivial conclusion. A priori, the half-charge Wilson line could have been screened by the host matter, as \eg~in \cite{Aharony:2022ntz,Aharony:2023amq}, flowing to a $C$-invariant DCFT characterized only by $C$-preserving condensates. The anomaly prevents this scenario. 

As in the previous examples, another way to compute the above anomalies~\eqref{eq_QED3_coupling_anomaly} and~\eqref{eq_QED3_mixed_C} is to work on AdS$_2\times \rS^1$ and perform the reduction over the circle using the semiclassical description~\eqref{eq_QED3_N}. In the presence of the monodromy $A_T=q d\theta$, the low energy theory is just QED$_2$ with $N_f$ Dirac fermions, \ie~the $N_f$-flavor Schwinger model, at $\theta=2\pi q$, together with a compact scalar describing the holonomy of the gauge field. The anomalies then follow from the quantization condition~\eqref{eq_quantization_w2}, which affects the periodicity of the $\theta$-term for nontrivial $\mathrm{PSU}(N_f)$ backgrounds~\cite{Komargodski:2017dmc}.

This perspective allows us to generalize our arguments also to the different theories which are obtained from different regularizations of~\eqref{eq_QED3_N}, corresponding to adding an integer bare Chern--Simons counterterm. Denote the added bare Chern--Simons level by $k\in\bZ$, and the compact gauge holonomy by $\varphi=\oint_{\rS^1}a$, with $\varphi\sim\varphi+2\pi$. To probe the symmetry of the reduced theory, we also allow $A_T$ to have components along $\Sigma$, in addition to its prescribed holonomy $q\,d\theta$. The Chern--Simons and the background gauge field then contribute the following factor to the path integral:
\begin{equation}
\exp\left[iq\int_\Sigma da+\frac{i}{2\pi}\int_\Sigma\varphi\left(k\,da+dA_T\right)
    \right]\,,
\end{equation}
where the gauge fields appearing on the right-hand side are restricted to $\Sigma$. The axion-like coupling is independent of $q$, and therefore does not change the phase acquired by the partition function under $q\rightarrow q+1$. However, invariance under the gauge identification $\varphi\rightarrow\varphi+2\pi$, together with~\eqref{eq_quantization_w2}, requires
\begin{equation}\label{eq_QED3_CS_flux}
    \int_\Sigma\frac{dA_T}{2\pi}
    +\frac{k}{N_f}
    \int_\Sigma w_2^{\mathrm{PSU}(N_f)}
    \in\bZ\,.
\end{equation}
This condition implies that the two backgrounds can no longer be chosen independently.

This changes the counterterm analysis at $q=1/2$. Besides~\eqref{eq_QED3_red_ct}, we may include a theta term for the topological background. The relevant Euclidean counterterms take the form
\begin{equation}\label{eq_QED3_CS_ct}
    S_{\mathrm{ct}}
    =
    \frac{2\pi i \ell}{N_f}
    \int_\Sigma w_2^{\mathrm{PSU}(N_f)}
    -i\pi r\int_\Sigma\frac{dA_T}{2\pi}\,,
    \qquad \ell,r\in\bZ\,.
\end{equation}
Here we required that the counterterms are $C$-invariant whenever $w_2^{\mathrm{PSU}(N_f)}=0$; for more general choices, the $C$-transformed partition function would acquire a phase also on trivial flavor bundles in the presence of a nontrivial background for the topological symmetry.
Since $C$ reverses both $w_2^{\mathrm{PSU}(N_f)}$ and $dA_T$, adding~\eqref{eq_QED3_CS_ct} changes the anomalous phase in~\eqref{eq_QED3_mixed_C_pt} to
\begin{equation}
    \exp\left[
        \frac{2\pi i}{N_f}
        \left(1-2\ell-k r\right)
        \int_\Sigma w_2^{\mathrm{PSU}(N_f)}
    \right]\,,
\end{equation}
where we used~\eqref{eq_QED3_CS_flux}. The cancellation condition is therefore
\begin{equation}\label{eq_QED3_CS_C_condition}
    2\ell+k r=1\mod N_f\,.
\end{equation}
For even $N_f$, this equation has no solution when $k$ is even, so the mixed anomaly obstruction survives. For odd $k$, instead, it is canceled by choosing $r=1$ and $\ell=(1-k)/2$. In particular, there is no mixed anomaly involving $C$ at $q=1/2$ for the parity invariant theory with $k=N_f/2$ when $N_f=2\mod 4$. The anomaly obstruction survives instead for $N_f=0\mod 4$. As before, this anomaly implies that the monodromy defect at $q=1/2$ cannot be simultaneously invariant under $C$ and the continuous symmetry group.

The anomaly in the space of couplings must likewise be considered modulo background counterterms whose coefficients depend continuously on $q$. In particular, adding
\begin{equation}
    S_{\mathrm{ct}}(q)
    =-2\pi i r\int_\Sigma q\,\frac{dA_T}{2\pi}\,,
    \qquad r\in\bZ\,,
\end{equation}
changes the phase acquired by the partition function under $q\rightarrow q+1$ to
\begin{equation}
    \exp\left[
        \frac{2\pi i}{N_f}(1-kr)
        \int_\Sigma w_2^{\mathrm{PSU}(N_f)}
    \right]\,,
\end{equation}
where we used~\eqref{eq_QED3_CS_flux}. The coupling-space obstruction therefore takes values in $\bZ_{\gcd(N_f,k)}$ and is nontrivial precisely when $\gcd(N_f,k)>1$. For the parity-invariant theory, $k=N_f/2$, it survives for every even $N_f>2$. In these cases the coupling-space anomaly still obstructs a globally single-valued family of isolated simple boundary conditions preserving the continuous internal symmetry.

The above discussion carries through unchanged for other models with the same symmetry and anomaly. These include scalar QED$_3$ models
\begin{equation}
    \mL=-\sum_{\alpha=1}^{N_f}\left|(\pd_\mu-ia_\mu)\Phi_{\alpha}\right|^2-V\left(\sum_\alpha \left|\Phi_{\alpha}\right|^2\right)\,,
\end{equation}
which describes depending on the potential a critical or a tricritical fixed point~\cite{Halperin:1973jh,Benvenuti:2019ujm}, as well as for Gross--Neveu-QED$_3$ theories of the form
\begin{equation}
    \mL=-\sum_{\alpha=1}^{N_f}\bar{\Psi}_\alpha (\slashed{\pd}-i\slashed{a})\Psi_\alpha
    +\sigma \sum_{\alpha=1}^{N_f}\bar{\Psi}_\alpha \Psi_\alpha
    \,,
\end{equation}
where $\sigma$ is a scalar, whose kinetic term is omitted since irrelevant at the IR fixed point. Similar comments hold for the models obtained deforming the above by Chern--Simons terms, studied \eg~in~\cite{DiPietro:2023zqn}. Note also that our arguments have no implications for the single flavor models. In particular the $N_f=1$ scalar theory, \ie~the Abelian Higgs model, is related to the $\rO(2)$ CFT by particle-vortex duality, and we expect the boundary conditions on the monodromy defect to preserve the maximally compatible internal symmetry group, including $C$ for $q=1/2$.

Let us finally note for completeness that charge-$q$ Wilson lines with $q\in \bZ$ enjoy a more standard defect anomaly in these theories. For instance, in the theory~\eqref{eq_QED3_N} the Wilson line endpoints are fermionic for $q\neq 0\mod 2$, and they transform projectively under the global symmetry $\mathrm{PSU}(N_f)$ for $q\neq 0\mod N_f$. The line defect anomaly theory is written as
\begin{equation}
S_{\rm anom}^{(q)}
=
i\pi q \int_{\Sigma} w_2(TM)
+
\frac{2\pi i q}{N_f}
\int_{\Sigma} w_2^{\mathrm{PSU}(N_f)} \,.
\end{equation}
As discussed in~\cite{Aharony:2023amq}, these anomalies constrain the possible IR fate of the Wilson line. For $q\neq 0\mod 2$, the line cannot flow to the ordinary bosonic identity defect, while for $q\neq 0\mod N_f$ its states must transform projectively under $\mathrm{PSU}(N_f)$. These constraints, however, do not rule out the possibility that the Wilson line flows to a topological defect. For instance, a charge-$1$ Wilson line could flow to a decoupled $1d$ topological quantum mechanics with $N_f$ fermionic states transforming in the fundamental representation of $\SU(N_f)$, compatibly with both anomalies.

\subsection{\texorpdfstring{$\text{U}(1)^3$}{U(1)cube} anomaly and the free Weyl fermion}\label{subsec_u1_4d}

A simple and illustrative example of our argument is a monodromy defect for a $\rU(1)$ symmetry in a fermionic $4d$ theory with a perturbative self-anomaly.

Let us introduce a background gauge field $A$ for the $\rU(1)$ symmetry. The self-anomaly states that the partition function is not gauge-invariant. Rather, its anomalous transformation is encoded by the six-dimensional anomaly polynomial\footnote{Here and in the following we neglect the gravitational anomaly, since it does not play a role in our analysis.}
\begin{equation}\label{eq_Weyl_I6}
    I_6=k\,\text{ch}_3(F)=\frac{k}{6}\left(\frac{F}{2\pi}\right)^3\,,
\end{equation}
where $F=dA$, $\text{ch}(F) = \exp(\frac{F}{2\pi})$ is the Chern character, and $k\in\bZ$ is the cubic anomaly coefficient; a Weyl fermion in particular has $k=1$. Through anomaly inflow, this polynomial determines the anomalous phase acquired by the partition function under background gauge transformations.

Let us introduce a monodromy defect for the $\rU(1)$ symmetry. This is done as in the previous sections by choosing a locally flat background gauge field $A$ such that
\begin{equation}
    \exp\left(i\oint_\gamma A\right)= e^{2\pi i b},
\end{equation}
where $\gamma$ is any curve linking the defect worldvolume and $b$ is the monodromy parameter. It is a periodic parameter: performing a large gauge transformation we obtain the identification $b\sim b+1$. As always, to  fully describe the defect, we need to specify the boundary conditions for the bulk fields as they approach the defect.

Let us assume the theory under consideration is invariant under $CP$.\footnote{Note that the anomaly is not invariant under $P$ or $C$ individually.} For our purposes, instead of considering the usual 4d parity symmetry $P$ which flips all spatial coordinates, it is more convenient to consider a reflection $R$ which flips only one coordinate along the defect worldvolume. For definiteness, we suppose that the defect lies at $y=z=0$, and choose $R$ to flip the $x$ coordinate. Below we discuss whether there exists a simple monodromy defect invariant under $CR$.

First, recall that $CR$ acts as $b \xmapsto{CR} -b$, hence a defect with a generic value of $b$ breaks $CR$. However, when $b=1/2$, the monodromy is invariant under $CR$ due to the periodicity $b\sim b+1$. We therefore look for boundary conditions which are invariant under  both the $\rU(1)$ symmetry and $CR$ at $b=1/2$. Below we show that for $k$ odd no such simple boundary conditions exist. In particular, for the $\rU(1)$ to be preserved there must be a doublet of defects at $b=1/2$, which are exchanged by the action of $CR$. Additionally, we will argue that for all $k\neq 0$ there is a coupling anomaly implying one or more level crossings in the boundary conditions as $b$ varies from $0$ to $1$.

To this aim, we show that the partition function of the theory reduced over the linking circle is anomalous. Consider a spacetime manifold of the form $M_4 = M_3\times \rS^1_{\theta}$, where the circle $\rS^1_{\theta}$ is parametrized by a $2\pi$-periodic coordinate $\theta$. In~\cref{app_details_U1_cube} we show that under a large gauge transformation $A\rightarrow A +d\theta$ the partition function of the theory on $M_4$ acquires a phase given by
\begin{equation}\label{eq_Weyl_anomaly_large_gauge}
    \frac{Z[A+d\theta]}{Z[A]} = \exp\left(-\frac{ik}{4\pi}\int_{X_4}F\wedge F\right)\,,
\end{equation}
where $X_4$ is an arbitrary open manifold such that $\pd X_4=M_3$. Note that in~\eqref{eq_Weyl_anomaly_large_gauge}~we consider a large gauge transformation; in this case, the anomalous variation of the partition function is captured by the \emph{mapping torus construction}. We review this construction and prove~\eqref{eq_Weyl_anomaly_large_gauge} in~\cref{app_details_U1_cube}.

In the presence of a $b=1/2$ twist, the anomalous variation~\eqref{eq_Weyl_anomaly_large_gauge} implies a mixed $CR$-$\rU(1)$ anomaly for the reduced theory. To see this, consider a gauge field $A_\textup{tot}=A+\frac12 d\theta$, where $A$ is along $M_3$. Then similarly to the previous section we have
\begin{equation}\label{eq_gauge_Weyl}
    \begin{split}
Z\left[A_\textup{tot}=A+\frac12d\theta\right] &= Z\left[A_\textup{tot}=-A-\frac12d\theta\right] \\
        &= Z\left[A_\textup{tot}=-A+\frac12d\theta\right] \exp\left(\frac{i k}{4\pi}\int_{X_4}F\wedge F\right)\,,
    \end{split}
\end{equation}
where in the first step we used invariance under $CR$ and in the second we did a large gauge transformation, where $Z\left[A_\textup{tot}=-A+\frac12d\theta\right]$ is the $CR$-transformed partition function of the reduced theory. Analogously to the QED$_3$ example, the above result is interpreted as a mixed anomaly between $CR$ and the $\rU(1)$ symmetry in the reduced theory for odd $k$. Note indeed that for even $k$ we can modify the action by a properly quantized Chern--Simons term, whose transformation under $CR$ cancels~\eqref{eq_gauge_Weyl}, so this anomaly is a mod-2 effect in $k$. The corresponding anomaly in the $3d$ reduced theory is the usual parity anomaly in $3d$, as the free Weyl fermion example below will make clear. This reduction of a perturbative anomaly to a finite-order anomaly provides an example of anomaly interplay \cite{interplay}, generalized here to relate anomalies in different spacetime dimensions.

Additionally, for every $b$, a calculation analogous to the one above implies
\begin{equation}\label{eq_gauge_Weyl2}
    \begin{split}
    Z\left[A_\textup{tot}=A+bd\theta\right] &= Z\left[A_\textup{tot}=A+(b+1)d\theta\right] \exp\left(\frac{i k}{4\pi}\int_{X_4}F\wedge F\right)\,,
    \end{split}
\end{equation}
which can be interpreted as an anomaly in the space of couplings for $b$. Together with the previously discussed anomaly at $b=1/2$, this establishes the former claims by the general argument in~\cref{sec_general}.

Let us now discuss explicitly the monodromy defect at $b=1/2$ for a single Weyl fermion, which realizes the anomaly~\eqref{eq_Weyl_I6} with $k=1$. We work in conventions where the 4d gamma matrices $\Gamma^\mu$ are related to the three-dimensional ones $\gamma^\mu$ as
\begin{equation}
\Gamma^a =\begin{pmatrix}
        0 & \gamma^a \\
        \gamma^a & 0
    \end{pmatrix}\,, \quad a=0,1,2\,,\qquad
    \Gamma^3 =
    \begin{pmatrix}
        0 & i \\
        -i & 0
    \end{pmatrix}\,,
\end{equation}
where the 3d gamma matrices are as in~\cref{app:majorana}. The 4d chirality matrix is $\bar{\Gamma} = -i\Gamma^0 \Gamma^1 \Gamma^2\Gamma^3$, such that a left Weyl spinor $\Psi_L$ is embedded in a four-component spinor as $\left( \Psi_{\rm L} \,,0\right)^T$. We will work directly with two-component Weyl spinors.  It is also convenient to perform the usual Weyl-rescaling to $\AdS_3\times \rS^1$,
\begin{equation}\label{eq_AdS3_S1}
    ds^2=\frac{-dt^2+dx^2+dr^2}{r^2}+d\theta^2\,.
\end{equation}
For arbitrary monodromy $b$ the action then reads
\begin{equation}
S=-\int_{\AdS_3\times \rS^1}d^4x\,\sqrt{-g}\,
\bar\Psi_{\rm L}\left[\slashed{\nabla}_{\AdS_3}-i(\partial_\theta-ib)\right]\Psi_{\rm L}.
\end{equation}
where $\Psi_{\rm L}$ now denotes the Weyl-rescaled spinor (we do not distinguish it from the original one in order to lighten the notation). The Weyl spinor decomposes into KK modes along the circle as
\begin{equation}
    \Psi_{\rm L} (t,x,r,\theta) = \sum_{s\in\bZ+\frac12} \frac{e^{is\theta}}{\sqrt{2\pi}}\psi_s(t,x,r),
\end{equation}
where the $\psi_s$ are Dirac spinors on $\AdS_3$ of mass $(s-b)$.

At $b=1/2$ the mode $s=1/2$ becomes massless, whereas the modes $s\ne1/2$ always stay massive. The $CR$ symmetry is a combination of the ordinary $CR$ with a large $\rU(1)$ gauge transformation:
\begin{equation}
\Psi_{\rm L}(t,x,r,\theta)\xmapsto{CR}e^{i\theta}(-\gamma^1)
    \Psi_{\rm L}^*(t,-x,r,\theta)\,,
\end{equation}
which on the KK modes acts as
\begin{equation}
    \psi_s\xmapsto{CR}-\gamma^1\psi_{1-s}^*\,.
\end{equation}
Note that the four-dimensional $CR$ acts as the corresponding three-dimensional symmetry, $CR_{3d}$, on the KK modes.

We now have to write the boundary conditions for each mode and check whether they are invariant. Notice that for $s=1/2$ the action of $CR$ has reduced to the three-dimensional version of $CR$, $CR_{3d}$, which is known to have a mixed anomaly with $\rU(1)$ \cite{Niemi:1983rq, Redlich:1983kn, Witten:2015aba}. Therefore, because of this zero-mode, we expect that the reduced theory admits no simple boundary conditions which are invariant under both $CR$ and $\rU(1)$. Let us see this by writing the most general linear boundary conditions explicitly.

For the $s>1/2$ modes the only boundary condition allowed by unitarity is $(1+\gamma^2)\psi_s=0$, whereas for $s<1/2$ is $(1-\gamma^2)\psi_s=0$. These boundary conditions are invariant under the action of $CR$ and preserve the $\rU(1)$ symmetry. Things are instead more subtle for the zero-mode $s=1/2$. To find the possible boundary conditions, it is convenient to Weyl-rescale to half-space $r\ge0$. The possible boundary conditions are obtained by adding an appropriate boundary term to the action. One possibility is to add a boundary Dirac mass term,
\begin{equation}
    S_\textup{bdy}^{D,\pm} = \pm \int_{r=0} dt\, dx\, \frac{1}{2} \bar{\psi}_{1/2}\psi_{1/2},
\end{equation}
which produces boundary conditions
\begin{equation}
    \gamma^2 \psi_{1/2}\mp \psi_{1/2}=0.
\end{equation}
These boundary conditions preserve $\rU(1)$ but are not invariant under $CR$; indeed, $CR$ maps them into each other.

An alternative boundary condition, which breaks the $\rU(1)$ symmetry, is obtained if we consider instead a boundary Majorana mass term.
\begin{equation}
    S_\textup{bdy}^{M,m} = \int_{r=0} dt\, dx\, \frac{1}{4}\left(m \psi_{1/2}^T \gamma^0 \psi_{1/2} + i m^*\bar{\psi}_{1/2}\psi_{1/2}^* \right).
\end{equation}
With this choice, the boundary conditions we get are
\begin{equation}
    i \gamma^2 \psi_{1/2} + m^*\psi_{1/2}^*=0.
\end{equation}
In order for these not to be overconstraining, $m$ must be a pure phase: $m=e^{i\vartheta}$. These boundary conditions break $\rU(1)$ and are related by the action of $\rU(1)$, which shifts $\vartheta$. For $\vartheta=0,\pi$ these are also invariant under $CR$. Therefore, we conclude that the boundary conditions
\begin{equation}
    i \gamma^2 \psi_{1/2} \pm \psi_{1/2}^*=0
\end{equation}
are invariant under $CR$ but break $\rU(1)$. Notice that, by breaking $\rU(1)$, we obtain a full circle of boundary conditions transformed into each other by the action of $\rU(1)$, but only two of them are $CR$-preserving. This is due to the fact that $\rU(1)$ and $CR$ combine into a semidirect product structure as $\rU(1)\rtimes \bZ_2^{CR}$.\footnote{Indeed, denote a generic $\rU(1)$-breaking boundary condition as $B(\vartheta)$. $\rU(1)$ acts on them as $U(\alpha) B(\vartheta)=B(\vartheta+2\alpha)$ and all the boundary conditions are related by the action of $\rU(1)$. $\rU(1)$ and $CR$ combine into a semidirect product as $CR\ U(\alpha) = U(-\alpha)\ CR$. Then given a $CR$-invariant boundary condition $B(\vartheta_0)$ we find
\begin{equation}
    CR\ B(\vartheta_0+\alpha) = CR\ U(\alpha) B(\vartheta_0) = U(-\alpha) CR\ B(\vartheta_0) = U(-\alpha) B(\vartheta_0) = B(\vartheta_0-\alpha).
\end{equation}
In order for $B(\vartheta_0+\alpha)$ to be invariant we need $2\alpha=0$ mod $2\pi$, hence $\alpha=0,\pi$. This is exactly our result.}

Let us briefly comment on what happens if we start with two Weyl fermions. In this case we have two massless Dirac zero-modes, which we will denote as $\psi_{1/2}^1$ and $\psi_{1/2}^2$. We can now write a boundary Dirac mass term which mixes the flavor indices as
\begin{equation}
    S_\textup{bdy}^{D,2,\pm} = \pm \int_{r=0} dt\, dx\, \frac{i}{2} \epsilon_{ab} \bar{\psi}_{1/2}^a \psi_{1/2}^b.
\end{equation}
The boundary conditions produced by this term are
\begin{equation}
    i\gamma^2 \psi_{1/2}^a \pm \epsilon_{ab} \psi_{1/2}^b =0
\end{equation}
and are invariant under both $\rU(1)$ and $CR$. This is compatible with the fact that the $3d$ mixed anomaly between $\rU(1)$ and $CR$ has order two. Note these boundary conditions break instead the $\SU(2)$ symmetry rotating the fermions; this is because of the mixed $\SU(2)$-$CR$ anomaly of the reduced theory.

\subsection{Baryonic monodromy defect in massless QCD}\label{subsec_QCD}

As a final example we consider massless QCD with $\SU(N_c)$ gauge group and $N_f$ fermions
\begin{equation}\label{eq_massless_QCD}
\mathcal{L} = -\frac{1}{2g^2}\Tr F_{\mu\nu}^2
- \sum_{i=1}^{N_f} \bar{\Psi}_i \slashed{D}\Psi_i\,,
\end{equation}
where the $\Psi_i$ are massless Dirac fermions and the gauge field is
\begin{equation}
    a_\mu\equiv a^a_\mu T^a\,,\quad
    D_\mu=\pd_\mu-i a_\mu\,.
\end{equation}
As well known, the gauge coupling runs according to the $\beta$-function
\begin{equation}
\beta(g) \equiv \mu \frac{d g}{d\mu}
= - \beta_0 g^3 - \beta_1 g^5 + O(g^7)\,,
\end{equation}
where
\begin{align}
    \beta_0  &=
\frac{1}{(4\pi)^2}
\left(
\frac{11}{3} N_c - \frac{2}{3} N_f
\right)\,,\\
\beta_1 &=
\frac{1}{(4\pi)^4}
\left[
\frac{34}{3} N_c^2
- \left(
\frac{10}{3} N_c + \frac{N_c^2 - 1}{N_c}
\right) N_f
\right]\,.
\end{align}
The theory is asymptotically free and flows to an interacting CFT in the so-called conformal window
\begin{equation}\nonumber
    N_f^*<N_f<\frac{11}{2}N_c\,.
\end{equation}
For $N_f<N_f^*$ instead the theory spontaneously breaks the chiral symmetry as $\SU(N_f)_L\times SU(N_f)_R\rightarrow SU(N_f)_V$, and its IR limit is described by the corresponding chiral Lagrangian as well known.

The theory~\eqref{eq_massless_QCD} is $P$ and $T$ invariant, and has an internal symmetry group
\begin{equation}
    G=\frac{\rU(1)_B\times \SU(N_f)_L\times \SU(N_f)_R}{\bZ_{N_f}}\rtimes\bZ_2^C\,,
\end{equation}
where the $\bZ_{N_f}$ factor in the denominator arises because $(e^{2\pi i N_c/N_f},e^{-2\pi i/N_f}\mathds{1},e^{-2\pi i/N_f}\mathds{1})$ acts trivially. We work in conventions where the Dirac fermions have baryon charge $1/N_c$, ensuring that all gauge invariant local operators have integer charge. Charge conjugation acts as 
\begin{equation}
(a_\mu,\Psi_i)
    \,\xmapsto{C}\,
    \left(-a_\mu^T,\mathcal{C} \bar{\Psi}_i^{\,T}\right)\,,
\end{equation}
where $\mathcal{C}$ is the charge-conjugation matrix.

In this section we discuss monodromy defects for the baryonic symmetry $\rU(1)_B$ in this theory. These are defined by prescribing a holonomy $e^{2\pi i \alpha}$ for the baryonic symmetry. Equivalently, the fermions acquire a twist when encircling the surface $\Sigma$ on which the topological operator implementing the $\rU(1)_B$ transformation ends. Working for concreteness in cylindrical coordinates with the defect at $r=0$, this means
\begin{equation}\label{eq_CF_twist}
    \Psi_i(\vec{x},r,\theta+2\pi) =e^{\frac{2\pi i \alpha}{N_c}}\,\Psi_i(\vec{x},r,\theta)\,.
\end{equation}
Note that for $\alpha\in \bZ$ the twist is equivalent to a large gauge transformation. As in the previous examples, a nontrivial twist commutes with $C$ only at the middle point $\alpha=1/2$.

The theory~\eqref{eq_massless_QCD} has a well-known mixed 't Hooft anomaly~\cite{Bardeen:1969md,Zumino:1983rz}\footnote{There are also $\SU(N_f)_L^3$ and $\SU(N_f)_R^3$ anomalies, but they are irrelevant for our discussion.}
\begin{equation}
    \cI_5\supset\frac{i}{8\pi^2}\int_{X_5}A_B\wedge\text{Tr}\left(F_{\rm L}\wedge F_{\rm L}-F_{\rm R}\wedge F_{\rm R}\right)\,,
\end{equation}
where $A_B$, $A_L$ and $A_R$ are background gauge fields in obvious notation, and $F_{\rm L}$ and $F_{\rm R}$ are the associated non-Abelian field strengths in the fundamental representation. Charge conjugation acts as
\begin{equation}
    (A_B,A_L,A_R)\,\xmapsto{C} (-A_B,-A_R^T,-A_L^T)\,.
\end{equation}
By a mechanism analogous to the one discussed in the previous sections, this anomaly implies that the reduced theory in the presence of a monodromy defect of $\rU(1)_B$ at $A_B=\alpha\,d\theta$ admits both a coupling anomaly in $\alpha$ as well as, at $\alpha=1/2$, a three-dimensional mixed anomaly between $C$ and $\SU(N_f)_L\times SU(N_f)_R$ (see \eg~\cite{Yonekura:2019vyz,Chen:2026jla}). This anomaly famously implies that QCD at finite temperature and at imaginary baryon chemical potential $\mu_B/T=i\pi$ cannot preserve simultaneously $C$ and $\SU(N_f)_L\times SU(N_f)_R$; Roberge and Weiss showed explicitly that $C$ is spontaneously broken at high temperature~\cite{Roberge:1986mm}. For $N_f<N_f^*$ and at low temperatures, the same anomaly is matched by the pion Wess--Zumino--Witten (WZW) term.

In our context, the coupling anomaly implies that two or more boundary conditions must cross as the monodromy makes a full circle, $\alpha\rightarrow\alpha+1$. The mixed $C$-internal anomaly additionally implies that the $\alpha=1/2$ monodromy defect cannot preserve simultaneously $C$ as well as $\SU(N_f)_L\times \SU(N_f)_R$ symmetry group. Below we show that the monodromy defect at $\alpha=1/2$ breaks $C$ in agreement with these general considerations, both in the conformal phase at $N_f>N_f^*$ and in the spontaneously broken one for $N_f<N_f^*$.

\paragraph{Conformal window} We work in the Veneziano limit
\begin{equation}
    N_c\rightarrow\infty\,,\quad
    N_f/N_c\equiv x=\text{fixed}\,,
\end{equation}
while remaining parametrically close to the upper limit of the window: 
\begin{equation}\nonumber
    0<\frac{11}{2}-x\ll 1\,.
\end{equation}
In this region the fixed point is found at small 't Hooft coupling
\begin{equation}\label{eq_CF_weak}
    \lambda_* \equiv \frac{g_*^2 N_c}{(4\pi)^2}
    =\frac{N_c \beta_0}{(4\pi)^2|\beta_1|}+O\left(\left(\frac{11}{2}-x\right)^2\right)
    =
    \frac{4}{75}
    \left(\frac{11}{2}-x\right)
    +O\left(\left(\frac{11}{2}-x\right)^2\right)\,.
\end{equation}

The analysis of the monodromy defect in this phase is analogous to the classical finite-temperature analysis of Roberge and Weiss of QCD at finite temperature~\cite{Roberge:1986mm}. To this aim we consider a Weyl rescaling from $\bR^{1,3}$ to $\AdS_3\times \rS^1$ as in~\eqref{eq_AdS3_S1}. The monodromy defect is at the boundary of hyperbolic space and implements the twist~\eqref{eq_CF_twist} over the circle. We also allow for the gauge field to acquire an expectation value. The most general classical profile for the gauge field which is compatible with the isometry $\SO(2,2)\times \SO(2)$ is (up to gauge transformations)
\begin{equation}
a=\text{diag}\left(\phi_1,\,\phi_2,\,\ldots,\phi_{N_c}\right)d\theta\,,\qquad
\phi_{N_c}=\,-\sum_{k=1}^{N_c-1}\phi_k\,.
\end{equation}
We look for stable boundary conditions on the ansatz
\begin{equation}\label{eq_CF_ansatz}
    \phi_1=\phi_2=\ldots=\phi_{N_c-1}=-\frac{k}{N_c}\,,\quad k\in \bZ\,.
\end{equation}
For $k\neq 0$, this profile can be gauged away by a gauge transformation that is periodic only up to an element of the center $\bZ_{N_c}\subset \SU(N_c)$. In the presence of fundamental fermions, this transformation is therefore accompanied by a corresponding change of their baryonic twist. Thus~\eqref{eq_CF_ansatz} and~\eqref{eq_CF_twist} are equivalent to a trivial gauge profile with a modified twist for the fermion,
\begin{equation}\label{eq_CF_twist_2}
    a_{\mu}=0\,,\quad
    \Psi_i(\vec{x},r,\theta+2\pi) =e^{\frac{2\pi i (\alpha+k)}{N_c}}\,\Psi_i(\vec{x},r,\theta)\,,
    \quad
    k\in \bZ\,.
\end{equation}

\begin{figure}
    \centering
    \includegraphics[width=0.6\linewidth]{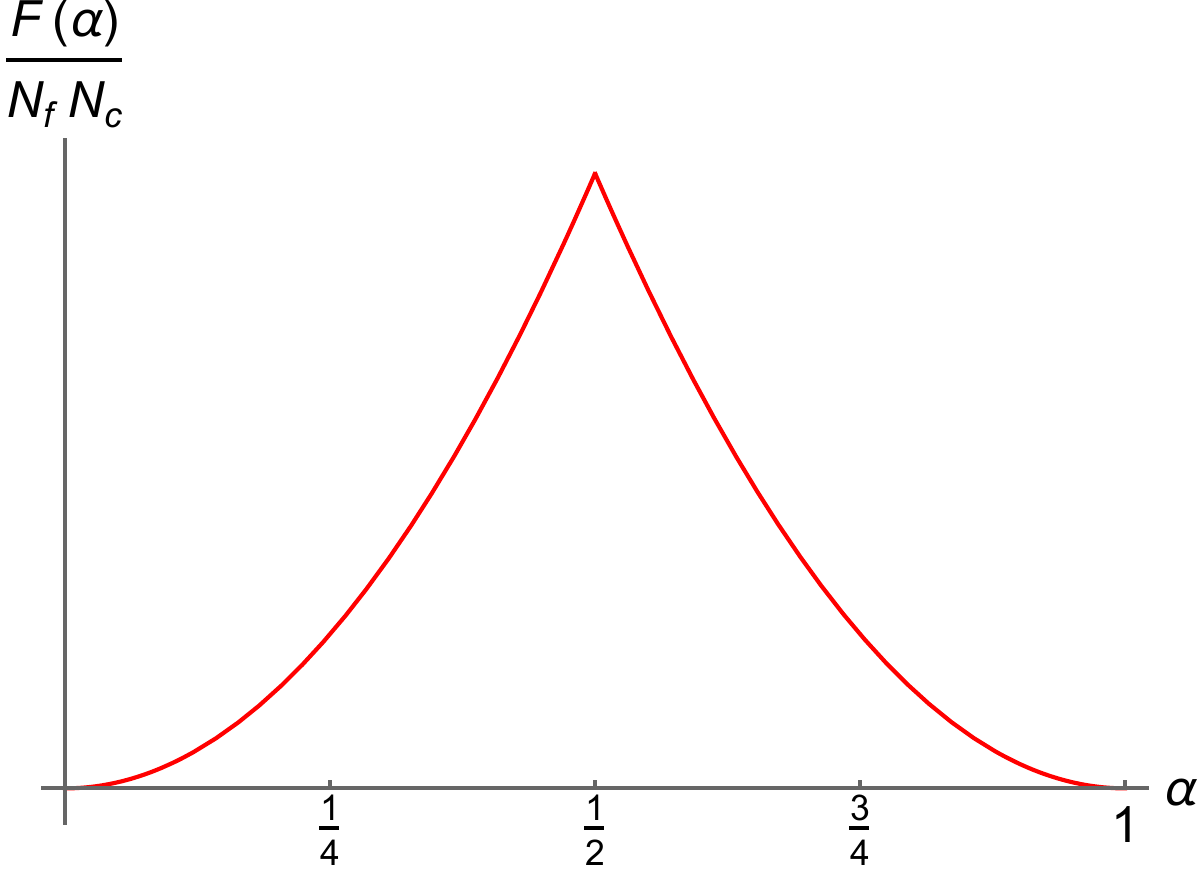}
    \caption{The free energy~\eqref{eq_free_CF} for the monodromy defect as a function of $\alpha$ for $N_c=6$. The result is manifestly periodic, with a cusp at $\alpha=1/2$.}
    \label{fig:PlotCFT}
\end{figure}

To identify the monodromy defect we need to minimize the free energy of the theory $F(\alpha)$ defined by
\begin{equation}
\log Z_{\AdS_3\times \rS^1}=-2\pi \text{Vol}(\AdS_3)F(\alpha)\,,
\end{equation}
as a function of $k\in \bZ$. To one-loop order, the only $k$-dependent contribution arises from the fermions, whose free energy with the twist~\eqref{eq_CF_twist_2} can be extracted from the results for free monodromy defects in~\cite{Bianchi:2021snj}\footnote{More precisely, \cite{Bianchi:2021snj} computed the $b$ anomaly on the defect, related to the logarithmically divergent part of the defect partition function (in any Weyl frame) as
\begin{equation}
\log Z\supset
\frac{b}{3}\log \Lambda_{UV}R \,.
\end{equation}
This is easily related to the free energy on $\AdS_3\times \rS^1$ expressing the regulated $\AdS_3$ volume using a cutoff $\rho_c$ in global coordinates
\begin{equation}
\begin{split}\label{eq_vol_AdS3}
\text{Vol}(\AdS_3) &=4\pi\int_0^{\rho_c} d\rho\,\sinh^2\rho
=4\pi\left[\frac{e^{2 \rho_c}}{8}-\frac{\rho_c}{2}-\frac{e^{-2 \rho_c}}{8}\right]\\
&=\frac{1}{2}\text{Vol}(\pd \AdS_3)-2\pi \log R_\text{bdry}+\text{const.}+O\left(e^{-2\rho_c}\right)\,,\qquad
R_{bdry}\simeq e^{\rho_c}/2\,.
\end{split}
\end{equation}
We focus on the regular boundary condition for the fermions that minimizes the free energy.
}
\begin{equation}\label{eq_free_CF}
F(\alpha)=N_cN_f \,\text{min}_{k\in\bZ}\frac{\theta_k^2\left(2-\theta_k^2\right)}{12\pi^2}\,,\quad
\theta_k \equiv
\frac{\alpha+k}{N_c}
-\left\lfloor \frac{\alpha+k}{N_c}+\frac12\right\rfloor \in [-1/2,1/2)\,.
\end{equation}
It is then easy to realize that the free energy is continuous but nonanalytic at $\alpha=\bZ+1/2$, where its first derivative is discontinuous. In \cref{fig:PlotCFT} we plot the free energy for $N_c=6$ for illustration. For instance, at $\alpha=1/2$, both $k=0$ and $k=-1$ minimize the free energy, but they result in different inequivalent twists, and thus boundary conditions, for the fermion field; these two choices therefore represent two different simple monodromy defects at $\alpha=1/2$, which are exchanged by the action of $C$.

\paragraph{Spontaneously broken phase} For $N_f<N_f^*$, the low-energy dynamics is described by the pion field $U=e^{2i\pi/f_{\pi}}\in \SU(N_f)$, transforming as
\begin{equation}
U\xmapsto{\SU(N_f)_L\times \SU(N_f)_R}g_LUg_R^\dagger\,,\qquad U\xmapsto{C}U^T\,,
\end{equation}
while $\rU(1)_B$ acts trivially on $U$.
Working in Euclidean signature, and setting the background fields to zero,
the chiral action for $N_f\geq3$ is
\begin{equation}\label{eq_QCD_chiral_action}
    S_\chi=
    \frac{f_\pi^2}{4}\int_{M_4}d^4x\,
    \Tr\!\left(\partial_\mu U^\dagger\partial^\mu U\right)
    -\frac{N_c}{240\pi^2}\int_{X_5}\Tr(U^{-1}dU)^5
    +\ldots\,,
    \qquad \partial X_5=M_4\,.
\end{equation}
The second term is the Wess--Zumino--Witten (WZW) term, whose gauged extension matches the flavor anomalies of the microscopic theory. The ellipsis denotes other higher-derivative interactions which will not play a role in our discussion.

Although the pions are baryon-neutral, the chiral theory carries baryon number through the Skyrmion current,
\begin{equation}\label{eq_QCD_baryon_current}
    \star j_B=\frac{1}{24\pi^2}\Tr(U^{-1}dU)^3\,.
\end{equation}
The gauged WZW action therefore contains
\begin{equation}\label{eq_QCD_baryon_coupling}
    S_\chi\supset
    -i\int_{M_4}A_B\wedge\star j_B
    =
    -\frac{i}{24\pi^2}\int_{M_4}
    A_B\wedge\Tr(U^{-1}dU)^3\,.
\end{equation}
Its coefficient is independent of $N_c$ in our normalization of baryon number. Note that $\Tr(U^{-1}dU)^5$ is purely imaginary, whereas the baryon current $\Tr(U^{-1}dU)^3/(24\pi^2)$ is real.

The baryonic monodromy defect is implemented by setting
$A_B=\alpha\,d\theta$. The pion field remains periodic around the defect, but the action acquires the term
\begin{equation}\label{eq_QCD_pion_monodromy}
    S_\chi\supset-\frac{i\alpha}{12\pi}\int_{Y_3} \Tr(U^{-1}dU)^3\,, \qquad \partial Y_3=\Sigma\,.
\end{equation}
Here $Y_3\subset X_5$ extends $\Sigma$ into the five-dimensional manifold defining the gauged WZW action. There is a discrete freedom in this coupling: we can add a Wess--Zumino term for the surface value of $U$,
\begin{equation}\label{eq_QCD_defect_WZ}
    S_\Sigma=-\frac{ik}{12\pi}\int_{Y_3}\Tr(U^{-1}dU)^3\,, \qquad k\in\mathbb Z\,.
\end{equation}
Such a deformation is allowed since the integral of $\Tr(U^{-1}dU)^3/(24\pi^2)$ over a closed
three-manifold is an integer.

Linearizing around $U=1$, the coupling~\eqref{eq_QCD_pion_monodromy} starts at dimension $5$ and should therefore be considered an irrelevant perturbation of the trivial surface defect.\footnote{Note that it is not possible to impose Dirichlet conditions on a $2d$ surface. This is because the near-defect expansion of the field which follows from the two-derivative action contains a logarithm
$\pi(r,x)=a(x)+b(x)\log(r\mu)$. Equivalently, imposing the Dirichlet condition on a cutoff surface at $r=\epsilon$, this flows to Neumann logarithmically due to the coupling of the marginal operator $\pi^2$ on the surface.} It is however a special one: it breaks $C$ at $\alpha=1/2$, for every $k$, since charge conjugation reverses the sign of $\Tr(U^{-1}dU)^3$. More generally, every different value of $\alpha +k$ defines a different boundary condition and hence a different defect.\footnote{This can be seen explicitly from the boundary conditions. Retaining the leading two-derivative bulk action and the monodromy coupling, the leading nonlinear near-defect solution of the variational problem reads
\begin{equation}\label{eq_QCD_pion_log}
    \pi(r,x)=\pi_0(x;\epsilon)
    -\frac{\alpha+k}{2\pi^2f_\pi^3}
    [\partial_1\pi_0,\partial_2\pi_0]\log(r/\epsilon)
    +\ldots\,,
\end{equation}
where $\epsilon$ is a small cutoff surface, $\pi_0(x;\epsilon)=\pi(\epsilon,x)$ is the field at $r=\epsilon$ in cylindrical coordinates around the defect and $\pd_1$, $\pd_2$ denote derivatives along the parallel directions to the surface. Note that changing the cutoff is equivalent to a shift of $\pi_0(x;\epsilon)$ by a quadratic derivative operator.} Other flavor-preserving defect interactions are also allowed, including a surface kinetic term whose leading pion operator has dimension $4$. Although such terms can modify the boundary conditions, they do not remove the symmetry obstruction associated with the quantized Wess--Zumino coupling.

The breaking of $C$ manifests itself when considering an inelastic scattering process off the defect. We work in real time, take the defect along the $z$ direction, and write $\pi=\pi^aT^a$, with $\Tr(T^aT^b)=\delta^{ab}/2$ and $[T^a,T^b]=if^{abc}T^c$. The leading expansion of the baryon current is
\begin{equation}
    \star j_B
    =
    \frac{1}{12\pi^2f_\pi^3}
    f^{abc}\,d\pi^a\wedge d\pi^b\wedge d\pi^c
    +O(\pi^5)\,.
\end{equation}
At this order the current is locally exact. Integrating the baryon coupling by parts and using $dA_B=2\pi\alpha\delta^{(2)}(\mathbf x_\perp)\,dx\wedge dy$, we obtain then the following defect coupling
\begin{equation}\label{eq_QCD_cubic_defect_vertex}
    \frac{1}{12\pi^2f_\pi^3}
    \int_{M_4}dA_B\wedge
    f^{abc}\pi^a\,d\pi^b\wedge d\pi^c=
    \frac{\alpha}{3\pi f_\pi^3}
    \int_{\mathbf{x}_\perp=0} dt\,dz\,
    f^{abc}\pi^a\partial_t\pi^b\partial_z\pi^c\,,
\end{equation}
where for simplicity of notation we set the integer coupling $k=0$ and allow for arbitrary $\alpha \in\mathbb{R}$. This cubic interaction allows a pion to split into two upon scattering off the defect,
\begin{equation}
\pi^a(p)+\mathcal{D}_\alpha\longrightarrow\pi^b(q)+\pi^c(r)+\mathcal{D}_\alpha\,.
\end{equation}
Since the defect is static and translation invariant along $z$, energy and longitudinal momentum are conserved, $ E_p=E_q+E_r$, $p_z=q_z+r_z$. Transverse momentum, however, can be transferred to the defect, so the process is kinematically allowed for massless pions.

Treating \eqref{eq_QCD_cubic_defect_vertex} perturbatively, the tree-level matrix element is
\begin{equation}
\langle\pi^b(q)\pi^c(r)|S-1|\pi^a(p)\rangle=
    i(2\pi)^2\delta(E_p-E_q-E_r)
    \delta(p_z-q_z-r_z)\,
    \mathcal M_{a\to bc}\,,
\end{equation}
where
\begin{equation}\label{eq_QCD_pion_splitting}
    \mathcal M_{a\to bc}
    =
    \frac{\alpha}{\pi f_\pi^3}
    f^{abc}(E_qr_z-E_rq_z)\,,
\end{equation}
which is generically nonzero.
To see how this amplitude violates $C$ for every $\alpha\neq 0$, consider an $\SU(2)$ flavor subgroup, with $T^{1,2,3}=\sigma^{1,2,3}/2$ embedded in $\SU(N_f)$. $C$ acts as
\begin{equation}
C:\qquad\pi^1\mapsto\pi^1\,,\qquad\pi^2\mapsto-\pi^2\,,
\qquad\pi^3\mapsto\pi^3\,.
\end{equation}
The process $\pi^1\to\pi^2+\pi^3$ therefore connects a $C$-even initial pion state to a $C$-odd final pion state. Its amplitude is nonzero for every $\alpha\neq 0$, including $\alpha=1/2+\bZ$, since $f^{123}=\epsilon^{123}=1$.\footnote{In the standard charged-pion basis, the same interaction mediates the processes $\pi^\pm\to\pi^\pm+\pi^0$. Choosing phases such that $C|\pi^+\rangle=|\pi^-\rangle$, the amplitude mediated by the coupling~\eqref{eq_QCD_pion_monodromy} satisfies $\mathcal M_{\pi^+\to\pi^+\pi^0}=-\mathcal M_{\pi^-\to\pi^-\pi^0}$ and is generically nonzero for $\alpha\neq0$, while a $C$-preserving defect would require these amplitudes to be equal.}

The defect coupling~\eqref{eq_QCD_pion_monodromy} may arise in the low-energy description of vortex solutions in models with a Higgsed $\rU(1)_{B-L}$ gauge symmetry. It would be interesting to explore applications of our formalism to cosmic strings.

\section*{Acknowledgments}

We thank F.~Benini, M.~Cheng, C.~Copetti, Z.~Komargodski, M.~Metlitski, J.~Mcnamara, P.~Putrov, A.~Santaniello, A.~Sever, N.~Seiberg, S.~Shimamori, S.-H.~Shao, Y.~Tachikawa, and R.~Villa for useful discussions. We acknowledge the use of ChatGPT (OpenAI) to assist with technical derivations and proofreading of this work. P.B.S.\ and M.T.\ are supported by the ERC-COG grant NP-QFT No.~864583 and the MUR-FARE2020 grant No.~R20E8NR3HX. G.C., M.C., and M.T.\ are partially supported by INFN Iniziativa Specifica ST\&FI. The work of Y.W.\ was supported by the NSF Grant 2609962 and by the Ambrose Monell Foundation and the Friends of the Institute for Advanced Study. G.C., M.C., M.T., and Y.W. thank the organizers and participants of the Galileo Galilei Institute (GGI) workshop ``Defects and Extended Excitations in Quantum Field Theory, Quantum Matter and Statistical Models'' for hospitality and a stimulating scientific environment during the completion of this work.

\appendix
\crefalias{section}{appendix}
\crefalias{subsection}{appendix}

\section{Symmetries of free Majorana fermions in three dimensions}
\label{app:majorana}
 
In Lorentzian signature, we define the Dirac and Majorana conjugations by
\bea
    \bar{\Psi}\equiv i \Psi^\dagger\gamma_{\rm L}^0\,,
    \qquad
    \Psi^c\equiv\mathcal C\bar{\Psi}^{\,T}\,,
\eea
where $\cal C$ is the charge conjugation matrix that satisfies
\begin{equation}
    \mathcal C^{-1}\gamma^\mu\mathcal C
    =-(\gamma^\mu)^T\,,
    \qquad
    \mathcal C^T=-\mathcal C\,.
    \label{eq_app_C_prop}
\end{equation}
A Lorentzian \(3d\) Majorana spinor obeys
\begin{equation}
    \Psi=\eta\,\Psi^c
    =\eta\,\mathcal C\bar{\Psi}^{\,T}\,,
    \qquad |\eta|=1\,.
    \label{eq:majorana_condition}
\end{equation}
We choose the following real Lorentzian gamma matrices,
\begin{equation}
    \gamma_{\rm L}^0=i\sigma_2\,,
    \qquad
    \gamma_{\rm L}^1=\sigma_1\,,
    \qquad
    \gamma_{\rm L}^2=\sigma_3\,.
\end{equation}
After Wick rotation, they give rise to Hermitian Euclidean gamma matrices, 
\begin{equation}
    \gamma_{\rm E}^0=-i\gamma_{\rm L}^0=\sigma_2\,,
    \qquad
    \gamma_{\rm E}^i=\gamma_{\rm L}^i\,.
\end{equation}
In the main text, we often suppress these subscripts  on the gamma matrices to avoid cluttering.

In both signatures, a convenient
choice satisfying \eqref{eq_app_C_prop} is
\begin{equation}\label{Cchoice}
    \mathcal C =\sigma_2\,,
\end{equation}
and we fix the phase convention by choosing $\eta=1$.\footnote{Under a unitary change of spinor basis $\Psi'=U\Psi$ (which preserves the Dirac conjugation), 
one has $\gamma^{\prime\mu}=U\gamma^\mu U^{-1}$ and  $\mathcal C'=U\mathcal C U^T$.
Consequently, \eqref{eq:majorana_condition} retains the form
\(\Psi'=\eta(\Psi')^C\), with \(\eta\) unchanged.} The Majorana condition in the Lorentzian signature \eqref{eq:majorana_condition} then reads,
\begin{equation}
   \Psi= \Psi^c
        =\Psi^*\,,
\end{equation}

Since a single irreducible Euclidean $3d$ spinor
does not admit a Majorana reality condition,
\eqref{eq:majorana_condition} is instead understood as defining the Grassmann variable $\bar\Psi$ after Wick rotation,
\begin{equation}
    \bar{\Psi}
    =-\eta^{-1}\Psi^T\mathcal C^{-1}=-\Psi^T \sigma_2\,.
\end{equation}
where in the last step we have used our choice for $\cal C$ and $\eta$ mentioned above.

Our convention for the Lagrangian for $N$ Majorana fermions is 
\bea
\mL=-
\frac{1}{2}
\bar{\Psi}_i \gamma^\mu \left (\pd_\mu- A^{ij}_\mu\right)\Psi_j 
=
\frac{1}{2} \Psi_i^T \sigma_2\gamma^\mu\left(\delta^{ij}\pd_\mu- A^{ij}_\mu\right)\Psi_j\,,
\eea 
where $A^{ij}_\mu=-A^{ji}_\mu$ is the real background $\rO(N)$ gauge field. The combined Euclidean rotation, reflection, and flavor symmetry group of this action is given by
\begin{equation}\label{eq_app_Pin_p_Majorana}
\frac{\Pin^+(3)\times \rO(N)}{\bZ_2 }\,,
\end{equation}
where the $\bZ_2$ in the denominator identifies the central $(-1)^F$ element in $\Spin(3)$ with the element $-\mathds{1}\subset \rO(N)$. Note that for a single Majorana~\eqref{eq_app_Pin_p_Majorana} reduces to $\Pin^+(3)$.

Denoting the Minkowski coordinates as $(t,x,y)$, the action of the Majorana fermions is invariant under a reflection symmetry,
\bea\label{eq_app_R_Majorana}
\Psi_i(t,x,y)\,&\xrightarrow{R}\,\gamma^2\Psi_i(t,x,-y)\,,
\\
A_\mu(t,x,y)^{ij}\,&\xrightarrow{R}\,(\delta^\nu_\mu-2\delta_\mu^2\delta^\nu_2)A_\nu^{ij}(t,x,-y)\,,
\eea 
and the familiar anti-unitary time-reversal symmetry,
\bea
\Psi_i(t,x,y)\,&\xrightarrow{T}\,\gamma^0\Psi_i(-t,x,y)\,,
\\
A_\mu(t,x,y)^{ij}\,&\xrightarrow{T}\,(\delta^\nu_\mu-2\delta_\mu^0\delta^\nu_0)A_\nu^{ij}(-t,x,y)\,,
\label{MajoranaT}
\eea
which satisfy \eqref{Pinpalgebra}.
In the main text, we also study the 
internal $\bZ_2^C\subset {\rm O}(N)$ symmetry,
\bea\label{eq_app_C_Majorana}
\Psi_i(t,x,y)\,&\xrightarrow{C}(\delta_i^j-2\delta_i^1\delta^j_1)\Psi_j(t,x,y)\,,
\\
A_\mu(t,x,y)^{ij}\,&\xrightarrow{C}\,(\delta^i_k -2\delta^i_1\delta^1_k)(\delta^j_l-2\delta^j_1\delta^1_l)A_\mu^{kl}(t,x,y)\,.
\eea 
It is sometimes convenient to group two Majorana fermions into one Dirac fermion as
\begin{equation}
    \Psi_D=\frac{1}{\sqrt{2}}\left(\Psi_1+i\Psi_2\right)\,,
\end{equation}
and introducing the $\rU(1)$ gauge field as
\begin{equation}
    A_{D,\mu}=-A_\mu^{12}\,,
    \qquad
    D_\mu\Psi_D=
    \left(\partial_\mu-iA_{D,\mu}\right)\Psi_D\,,
\end{equation}
the time-reversal symmetry in \eqref{MajoranaT} carries over for $\Psi_D$ and is commonly denoted as CT.

As usual, upon Wick rotation, the reflection and time-reversal symmetries of the Lorentzian theory defined above become equivalent Euclidean reflections of the Euclidean theory \cite{Witten:2025ayw}.

\section{More details on DPin} \label{app_DPin}

In this appendix we would like to show some facts about the group $\DPin(n)$ defined in \cite{Kaidi:2019tyf}. As a definition, we shall use the central extension
\be
1 \longrightarrow \bZ^F_2 \overset{\iota}{\longrightarrow} \DPin(n) \overset{\pi}{\longrightarrow} {\rm O}(n)\times\bZ_2^R \longrightarrow 1\,,
\ee
with extension class
\be
\omega_{\DPin}=w_2^{{\rm O}(n)}+a^{\bZ_2^R}\smile w_1^{{\rm O}(n)}\,.
\ee
Here $a^{\bZ_2^R}$ denotes the universal generator of $H^1(\bZ_2^R;\bZ_2)$, and the classes from the two factors are implicitly pulled back to $\rO(n)\times \bZ_2^R$.

Physically, for $n=2 \mod8$, this is the spacetime symmetry of a free massless $n$-dimensional Majorana fermion. In particular, this means that this theory can be put on a manifold with $\DPin$ structure (up to anomalies). The $\bZ_2^R$ group can be seen as a quotient of the independent left-moving and right-moving fermion parities generated by $(-1)^{F_{\rm L}}$ and $(-1)^{F_{\rm R}}$ by the total fermion parity generated by $(-1)^F=(-1)^{F_{\rm L}}(-1)^{F_{\rm R}}$, namely 
\be
\bZ_2^R=\frac{\bZ_2^l\times\bZ_2^r}{\bZ_2^F}\,.
\ee

\subsection{Semidirect product} 

Conveniently enough, the group $\DPin(n)$ can be seen as the semidirect product $\Pin^+(n)\rtimes_\varphi\bZ_2^R$. Let us now prove this statement.

Consider the diagram
\be
\label{first diagram}
\begin{tikzcd} 
    &&&1&\\ 
    1&\bZ_2^F&\Gamma& {\rm O}(n)&1\\
    1&\bZ_2^F&\DPin(n)& {\rm O}(n)\times \bZ_2^R&1\\
     &&&\bZ_2^R&\\
     &&&1&\\
\arrow[from=2-1,to=2-2]
\arrow["J",from=2-2,to=2-3]
\arrow["Q",from=2-3,to=2-4]
\arrow[from=2-4,to=2-5]
\arrow[from=3-1,to=3-2]
\arrow["j",from=3-2,to=3-3]
\arrow["q",from=3-3,to=3-4]
\arrow[from=3-4,to=3-5]
\arrow[from=1-4,to=2-4]
\arrow["i_2",from=2-4,to=3-4]
\arrow["p_2",from=3-4,to=4-4]
\arrow[from=4-4,to=5-4]
\arrow["B",from=3-3,to=4-4]
\arrow["A",from=2-3,to=3-3]
\arrow["\mathrm{id}",from=2-2, to=3-2]
\end{tikzcd}\
\ee
where the horizontal and vertical sequences are exact, and closed loops commute. In particular, the upper exact sequence is obtained by pulling back the lower one along $i_2$, and $A$ is the canonical map from the pullback group $\Gamma$ to $\DPin(n)$.

First of all, let us fix the group $\Gamma$. The action $\rho: {\rm O}(n)\times \bZ_2^R\to\text{Aut}(\bZ_2^F)$ in the second line extension is trivial, it follows that the action of the first line $\rho'=(\rho\circ i_2): {\rm O}(n)\to\text{Aut}(\bZ_2^F)$ trivializes.
The extension class is the pullback along $i_2$ of $\omega_{\DPin}$. The image of $p_2^*:H^k(\bZ_2^R,\bZ_2^F)\to H^k( {\rm O}(n)\times\bZ_2^R,\bZ_2^F)$ is in the kernel\footnote{This is easy to see at the level of group cochains: it suffices to evaluate the pullback of a normalized group cochain
\be
(i_2^*\circ p_2^*)[a](c)=a(p_2\circ i_2(c))=a(0)=0\,,
\ee
where $a\in C^\bullet(\bZ_2^R,\bZ_2^F)$ and $c\in C_\bullet( {\rm O}(n),\bZ_2^F)$, with correct degree $k>0$ for the pairing.} of
$i_2^*:H^k( {\rm O}(n)\times\bZ_2^R,\bZ_2^F)\to H^k( {\rm O}(n),\bZ_2^F)$, \ie~$i_2^*\circ p_2^*=0$, for all $k>0$.
Therefore, the effect of $i^*_2$ is to put to zero the $\bZ_2$ class $a=p_2^*(\tilde a)\in H^1( {\rm O}(n)\times\bZ_2^R,\bZ_2^F)$. The extension class of the first line is therefore $i_2^*(\omega_{\DPin})=i_2^*(w_2+aw_1)=w_2$. We therefore find $\Gamma=\Pin^+(n)$.

By some diagram-chasing, one can show that the map $A$ is injective, the map $B$ is surjective and $\ker B=\text{im}\,A$.
Hence, the group $\DPin(n)$ fits in the SES
\be
\label{the ses}
1\longrightarrow\Pin^+(n)\overset{A}{\longrightarrow}\DPin(n)\overset{B}{\longrightarrow}\bZ_2^R\longrightarrow 1\,.
\ee
Now we want to show that this sequence splits.

To do so, we can consider the following commuting diagram
\be
\label{second diagram}
\begin{tikzcd}
1 & \bZ_2^F & \Sigma & \bZ_2^R & 1 \\
1 & \bZ_2^F & \DPin(n) & \rO(n)\times\bZ_2^R & 1
\arrow[from=1-1,to=1-2]
\arrow["\tilde{J}",from=1-2,to=1-3]
\arrow["\tilde{Q}",from=1-3,to=1-4]
\arrow[from=1-4,to=1-5]
\arrow[from=2-1,to=2-2]
\arrow["j",from=2-2,to=2-3]
\arrow["q",from=2-3,to=2-4]
\arrow[from=2-4,to=2-5]
\arrow["i_1",from=1-4,to=2-4]
\arrow["s",from=1-4,to=1-3,bend right=40,swap]
\arrow["\sigma",from=1-4,to=2-3]
\arrow["\tilde{A}",from=1-3,to=2-3]
\arrow["\mathrm{id}",from=1-2,to=2-2]
\end{tikzcd}\,.
\ee
Again, the pullback map $i_1^*$ is the one trivializing the image of the $\rO(n)$ cohomology classes. This implies $i_1^*\omega_{\DPin}=0$; therefore, the sequence in the first line is split. Moreover, since the second line action is trivial, the first is too. Hence, $\Sigma=\bZ_2^F\times\bZ_2^R$, and we have a section of $\tilde Q$, call it $s:\bZ_2^R\to\Sigma$, which is just the second factor inclusion. We can therefore construct the map $\sigma\coloneqq\tilde A\circ s$, which is a homomorphism and a section of $B$. In fact, remembering that by definition $B=p_2\circ q$ and by commutativity $q\circ\tilde A=i_1\circ \tilde Q$, we have $B\circ\sigma=p_2\circ q\circ\tilde A\circ s=
p_2\circ i_1\circ \tilde Q\circ s=\id_{\bZ_2^R}$, where in the last equality we used $\tilde Q\circ s=\id_{\bZ_2^R}$ since $s$ is a section of $\tilde Q$, and $p_2\circ i_1=\id_{\bZ_2^R}$. Hence, we have constructed a section of $B$, and so the sequence \eqref{the ses} is split.
It follows that $\DPin(n)=\Pin^+(n)\rtimes_\varphi\bZ_2^R$ for some action $\varphi$.

Finally, let us determine the action in the semidirect product, $\varphi:\bZ_2^R\to\text{Aut}(\Pin^+(n))$.
If a central extension has a non-trivial extension class, it does not mean that a section at the set-theoretic level does not exist, but just that this section fails to be a homomorphism.
Given a central extension
\be
1\longrightarrow X \overset{u}{\longrightarrow} Y\overset{c}{\longrightarrow} Z \longrightarrow 1\,,
\ee
with $X$ abelian and extension class $[\kappa]\in H^2(Z,X)$, one can construct a map $S:Z\to Y$ such that $c\circ S=\id_Z$, satisfying
\be
S(z_1)\cdot S(z_2)=u(\kappa(z_1,z_2))\cdot S(z_1\cdot z_2)\,,
\ee
where $\kappa$ is a group cocycle representative of $[\kappa]$.\footnote{As an example, consider $\Pin^+(n)$ vs $\Pin^-(n)$. They are both central extensions of $\rO(n)$ by $\bZ_2^F$, but with different extension classes, namely $w_2$ and $w_2+w_1^2$.
So, taking a reflection $R\in {\rm O}(n)$, in $\Pin^-(n)$ one has 
$S(R)^2=J(z_0^{w_2(R,R)+w_1(R)^2})S(1)$. Taking a set-theoretic section $S$ such that the cocycles are normalized, one has $S(1)=1$. 
Moreover, $w_2(R,R)=0$ and $w_1(R)=1$. So one has $S(R)^2=J(z_0)$ in $\Pin^-(n)$ and $S(R)^2=1$ in $\Pin^+(n)$, which is the usual statement that, 
in $\Pin^-(n)$,
a reflection squares to $(-1)^F$.} 
Coming back to our problem, we can again consider the diagram \eqref{first diagram}.
Take in $\rO(n)\times\bZ_2^R$ two elements $g_1\in \ker p_2\cong {\rm O}(n)$ and $g_2\in \ker p_1\cong \bZ_2^R$. Due to the direct product structure, one has $g_1\cdot g_2=g_2\cdot g_1$. As just explained, we can take lifts $S(g_1),S(g_2)\in \DPin(n)$ such that
\be
S(g_1)\cdot S(g_2)=\iota(\tilde\omega_\DPin(g_1,g_2))\cdot S(g_1\cdot g_2)=\iota(\tilde\omega_\DPin(g_1,g_2))\cdot\iota(\tilde\omega_\DPin(g_2,g_1)) S(g_2)\cdot S(g_1)\,,
\ee
where $\tilde\omega_\DPin$ is a representative of $\omega_\DPin$, and we used the commutation of $g_1$ and $g_2$. 
In particular, we can take $S$ to be such that on $g_2=i_1(r)$ we have $S(g_2)=S\circ i_1(r)=\sigma(r)$, and then extend it to a set-theoretic section of $q$.
So in general, even if $g_1$ and $g_2$ commute, their lifts need not. Let us evaluate the cocycles. Using that $a(x)=x$ with additive notation for $\bZ_2^F$, with a slight abuse of notation, one has
\bea
&\iota(\tilde\omega_\DPin(g_1,g_2))=\iota(\cancel{w_2(g_1,g_2)}+a(g_1)w_1(g_2))=1\,,\\
&\nonumber\\
&\iota(\tilde\omega_\DPin(g_2,g_1))=\iota(\cancel{w_2(g_2,g_1)}+a(g_2)w_1(g_1))=\iota(w_1(g_1))\,.
\eea
Therefore, we have 
\be
\label{action}
S(g_2)\cdot S(g_1)\cdot S(g_2)= \iota(z_0^{w_1(g_1)})\cdot S(g_1)\,,
\ee
where $z_0$ is the generator of $\bZ_2^F$, and it is used to pass from additive to multiplicative notation in $\bZ_2$.
The element $S(g_1)\in\ker B=\mathrm{im}\, A$, so it is in the image of the $\Pin^+(n)$ inclusion in $\DPin(n)$. Moreover, $w_1(g_1)$ is trivial for orientation-preserving elements, while it is the generator of $\bZ_2^F$ when $g_1$ flips the orientation (\ie~it is in the disconnected component of $\rO(n)$ with $\det(g_1)=-1$).
Hence, eqn. \eqref{action} provides us with the desired action $\varphi:\bZ_2^R\to \text{Aut}( \Pin^+(n))$. Notice that, in general, by changing the section $\sigma$, the action $\varphi$ changes by an inner automorphism of $\Pin^+(n)$, so that the class $[\varphi]:\bZ_2^R\to \text{Out}( \Pin^+(n))$ is invariant. However, restricting to sections $\sigma$ such that $q\circ\sigma=i_1$, the lifts change by an element of $\bZ_2^F$, which is central. So the two actions coincide. Equation \eqref{action} can be rewritten as 
\be
\sigma(h_0)\cdot A(g)\cdot\sigma(h_0)=A(J(z_0^{w_1(Q(g))})\cdot g)\,,\qquad g\in \Pin^+(n)\,,
\ee
with $h_0$ being the generator of $\bZ_2^R$ and $z_0$ being the generator of $\bZ_2^F$. More physically,
\be
(-1)^{F_i}R(-1)^{F_i}=(-1)^F R\,,\qquad i\in\{l,r\}\,,
\ee
where $R$ is a lift of a reflection in $\Pin^+(n)$, and $i\in\{l,r\}$ represents different sections $\sigma$.
\subsection{Background uplift}
\label{app: M4 is pin}
Here we want to show that, given any smooth $\DPin$ manifold $(M_3,A)$, we can construct a smooth $\Pin^+$ manifold $M_4$.

Let us therefore start with an $\rO(3)\times\bZ_2^R$ bundle over $M_3$, classified by a pair of maps
\be
(\tau_3,A):M_3\longrightarrow B{\rm O}(3)\times B\bZ_2^R\,,
\ee
where $\tau_3$ classifies the tangent bundle $TM_3$, while $A$ classifies a principal $\bZ_2^R$ bundle $r:P\to M_3$. This bundle is obtained by projecting the $\DPin(3)$ transition functions.

We construct the four-dimensional manifold as explained in \cref{sec_Pin+}, namely
\be
\label{eq: M4 appendix}
M_4=P\times_{\bZ_2^R}\rS^1\,,
\ee
where the nontrivial element of $\bZ_2^R$ acts on the circle by reflection, $\theta\mapsto-\theta$. We then have a projection
\be
\pi:M_4\longrightarrow M_3,
\qquad
\pi[p,\theta]=r(p)\,.
\ee

Identifying $\bZ_2^R$ with $\{\pm1\}$, we have the embedding
\be
j:\rO(3)\times\bZ_2^R\hookrightarrow \rO(4)\,,
\qquad
j(R,g)=
\begin{pmatrix}
R&0\\
0&g
\end{pmatrix}\,,
\qquad
R\in \rO(3),\quad g\in\{\pm1\}\,.
\ee
Thus, we can construct a rank-four real vector bundle over $M_4$ with classifying map
\be
\tau_4=Bj\circ(\tau_3,A)\circ\pi\,,
\ee
as in the diagram
\be
\label{third diagram}
\begin{tikzcd}
M_4&&\\
M_3&B\rO(3)\times B\bZ_2^R&B\rO(4)
\arrow["\pi",from=1-1,to=2-1,swap]
\arrow["{(\tau_3,A)}",from=2-1,to=2-2,swap]
\arrow["Bj",from=2-2,to=2-3,swap]
\arrow["\tau_4",from=1-1,to=2-3,bend left=10]
\end{tikzcd}.
\ee
Since $j$ is the direct sum of the standard representation of $\rO(3)$ and the sign representation of $\bZ_2^R$, the map
$Bj\circ(\tau_3,A)$ classifies $TM_3\oplus L_A$. Precomposing
with $\pi$ therefore shows that $\tau_4$ classifies $\pi^*(TM_3\oplus L_A)$, where
\be
L_A=P\times_{\bZ_2^R}\bR_{\mathrm{sign}}\,.
\ee
The obstruction to lifting this bundle to a $\Pin^+(4)$ bundle is the pullback by $\tau_4$ of
$w_2^{{\rm O}(4)}\in H^2(B{\rm O}(4);\bZ_2^F)$. Since $\tau_4=Bj\circ(\tau_3,A)\circ\pi$, we have
\be
\tau_4^*w_2^{{\rm O}(4)}
=
\pi^*\circ(\tau_3,A)^*\circ(Bj)^*w_2^{{\rm O}(4)}\,.
\ee
By the Whitney sum formula,\footnote{This is the same statement that the central extension of  $\rO(n)\times\bZ_2^R$ by $\bZ_2^F$ coming from dimensional reduction of $\Pin^+(n+1)$ is $\DPin(n)$.}
\be
(Bj)^*w_2^{{\rm O}(4)}
=
w_2^{{\rm O}(3)}
+
a^{\bZ_2^R}\smile w_1^{{\rm O}(3)}\,.
\ee
In particular, if $(M_3,A)$ admits a $\DPin$ structure, then
\be
k\coloneqq
(\tau_3,A)^*
\left(
w_2^{{\rm O}(3)}
+
a^{\bZ_2^R}\smile w_1^{{\rm O}(3)}
\right)
=0\,.
\ee
Hence, the bundle classified by $\tau_4$ admits a lift to $\Pin^+(4)$, since
\be
\tau_4^*w_2^{{\rm O}(4)}=\pi^*k=0\,.
\ee

One can check that, due to the construction \eqref{eq: M4 appendix} and the fact that $\tau_3$ classifies $TM_3$, the map $\tau_4$ classifies the tangent bundle\footnote{The equivariant product splitting of $T(P\times \rS^1)$ descends to $TM_4$, with summands $\pi^*TM_3$ and $\pi^*L_A$, since reflection acts by $(-1)$ in the angular trivialization of $T\rS^1$.} of $M_4$, namely
\be
TM_4\cong\pi^*(TM_3\oplus L_A)\,.
\ee
Thus, $\tau_4$ classifies $TM_4$, and if $(M_3,A)$ admits a $\DPin$ structure, then $M_4$ admits a $\Pin^+$ structure.
Moreover, $M_4$ inherits a natural $\Pin^+$ structure induced by the $\DPin$ structure on $M_3$. In fact, we can extend the diagram \eqref{third diagram}, including the information that $\DPin(n)$ can be constructed as the pullback of the extension $\Pin^+(n+1)\to {\rm O}(n+1)$ via the inclusion map $j$, to
\be
\label{eq:third diagram}
\begin{tikzcd}
M_4&B\DPin(3)&B\Pin^+(4)\\
M_3&B{\rm O}(3)\times B\bZ_2^R&B{\rm O}(4)
\arrow["\pi",from=1-1,to=2-1,swap]
\arrow["{(\tau_3,A)}",from=2-1,to=2-2,swap]
\arrow["Bj",from=2-2,to=2-3,swap]
\arrow["B\tilde{j}",from=1-2,to=1-3,swap]
\arrow["q",from=1-2,to=2-2]
\arrow["P",from=1-3,to=2-3]
\arrow["\tilde\tau_3",from=2-1,to=1-2]
\arrow["\tilde\tau_4",from=1-1,to=1-3,bend left=30]
\end{tikzcd}\,,
\ee 
where $\tilde\tau_3$ is the lift specifying the given $\DPin$ structure, and $\tilde\tau_4$ is defined by the composition $B\tilde j\circ \tilde\tau_3\circ\pi$.
Since the diagram commutes up to homotopy, $\tilde\tau_4$ is a lift of $\tau_4$ by $P$, and therefore provides a $\Pin^+$ structure on $TM_4$. Notice that since $\pi$ is constant on the $\rS^1$ fibers of $M_4\to M_3$, the $\Pin^+$ structure given by $\tilde \tau_4$ is specifying a periodic (Ramond) condition for Pinors around the $\rS^1$.

\section{Details on the Gross--Neveu model}\label{app_GN}

\subsection{The free energy and the pseudoscalar condensate}

In this appendix we report some details on the calculation of~\eqref{eq_GN_der_F}. To this aim, we first review the Dirac fermion propagator on $\AdS_D$, where
\begin{equation}
D=d-1\,.
\end{equation}
For standard quantization and $m>0$, the massive Dirac fermion condensate can be extracted from the coincident-point limit of the fermion propagator. This is given by~\cite{Mueck:1999efk}
\begin{equation}\label{eq_app_fermion_prop_a_and_b}
G_m(x,x')
=
\left[a_m(\ell)+b_m(\ell)\slashed n\right]\Lambda(x,x')\,,
\end{equation}
where $\ell=\ell(x,x')$ is the geodesic distance, $n_\mu=\nabla_\mu\ell$, $\slashed n=\gamma^\mu n_\mu$, and $\Lambda(x,x')$ is the spinor parallel propagator. Defining
\begin{equation}
u=\cosh^2\frac{\ell}{2}\,,
\end{equation}
for $m>0$ and in standard quantization we have
\begin{align}
a_m(u)
&=
\mathcal N_m\,
u^{-\frac{D-1}{2}-m}\,
{}_2F_1\!\left(
\frac D2+m,m;1+2m;\frac1u
\right)\,,\\
b_m(u)
&=
\mathcal N_m\,
\sqrt{u-1}\,
u^{-\frac D2-m}\,
{}_2F_1\!\left(
\frac D2+m,1+m;1+2m;\frac1u
\right)\,,
\end{align}
with
\begin{equation}
\mathcal N_m=
\frac{2^{-D-2m}\Gamma\!\left(\frac D2+m\right)}{
\pi^{\frac{D-1}{2}}
\Gamma\!\left(\frac12+m\right)
}\,.
\end{equation}

At coincident points,
\begin{equation}
\Lambda(x,x)=\mathbf 1\,,
\qquad
\operatorname{tr}\slashed n=0\,,
\end{equation}
and the condensate is therefore, in dimensional regularization,
\begin{equation}
\langle\bar\psi\psi\rangle_m
=
\operatorname{tr}G_m(x,x)
=
\frac{\operatorname{tr}(\mathds{1})}{(4\pi)^{D/2}}\,
\Gamma\!\left(1-\frac D2\right)
\frac{
\Gamma\!\left(\frac D2+m\right)
}{
\Gamma\!\left(1-\frac D2+m\right)
}\,.
\end{equation}

To perform the calculation, it is convenient to split the condensate into two terms as
\begin{equation}
\frac{1}{2m}\langle\bar{\psi}\psi\rangle
=
\frac{m^{D-2}}{(4\pi)^{D/2}}\Gamma\left(1-\frac{D}{2}\right)
-
\frac{2m\psi^{(0)}(m)-2m\log m+1}{4\pi m}
+O\left(D-2\right)\,.
\end{equation}
Here we used $\operatorname{Tr}(\mathds{1})=2$, as appropriate near $d=3$, and isolated in the first term the large-mass contribution whose KK sum requires regularization. The second term instead decays as $1/m^2$ at large $m$ and can therefore be summed directly at $D=2$.

Let us briefly describe the analytic continuation of the first term. Denoting the fermion mass as
\begin{equation}\label{eq_effective_fermion_mass}
m_{\bar{s}}=\sqrt{\bar{s}^2+\bar{\sigma}^2}\,,
\qquad
\bar{s}\in\bZ+\frac12-b\,,
\end{equation}
its contribution to the derivative of the free energy reads
\begin{equation}
-\frac{\Gamma\left(1-\frac D2\right)}{(4\pi)^{D/2}}
\sum_{\bar{s}\in\bZ+\frac12-b}m_{\bar{s}}^{D-2}\,.
\end{equation}
At $\bar{\sigma}=0$, the KK sum can be expressed in terms of Hurwitz zeta functions,
\begin{equation}
\sum_{s\in\bZ+\frac12}|s-b|^{D-2}
=
\zeta\left(2-D,\frac12+b\right)
+
\zeta\left(2-D,\frac12-b\right)\,.
\end{equation}
Although $\Gamma(1-D/2)$ has a pole as $D\rightarrow2$, the sum of the two zeta functions vanishes at $D=2$, so that the product has a finite limit,
\begin{equation}
-\frac{1}{2\pi}
\left[
\zeta'\left(0,\frac12+b\right)+\zeta'\left(0,\frac12-b\right)\right]
=\frac{1}{2\pi}\log\left[2\cos(\pi b)\right]\,.
\end{equation}
For nonzero $\bar{\sigma}$, it is convenient to subtract the $\bar{\sigma}=0$ result before taking $D\rightarrow2$. The difference is convergent and can be summed analytically in terms of Gamma functions.

Combining the analytic contribution with the remaining convergent KK sum, we finally obtain
\begin{equation}\label{eq_app_GN_dF}
\frac{\pd F(b,\bar{\sigma})}{\pd\bar{\sigma}^2}
=
\frac{\pd F_{\rm an}(b,\bar{\sigma})}{\pd\bar{\sigma}^2}
+
\sum_{\bar{s}\in\bZ+\frac12-b}
\frac{
2m_{\bar{s}}\psi^{(0)}(m_{\bar{s}})-2m_{\bar{s}}\log m_{\bar{s}}+1}{4\pi m_{\bar{s}}}\,,
\end{equation}
where
\begin{equation}
\frac{\pd F_{\rm an}(b,\bar{\sigma})}{\pd\bar{\sigma}^2}
=
\frac{1}{4\pi}
\log\left[
\frac{(2\pi)^2}{
\Gamma\left(\frac12+b+i\bar{\sigma}\right)
\Gamma\left(\frac12+b-i\bar{\sigma}\right)
\Gamma\left(\frac12-b+i\bar{\sigma}\right)
\Gamma\left(\frac12-b-i\bar{\sigma}\right)
}
\right]\,.
\end{equation}
The sum in the first equation is absolutely convergent and can be evaluated numerically without any further regularization. Expanding the result for small $b$ and $\bar{\sigma}$ we obtain~\eqref{eq_GN_dF_small} in the main text. 

Finally, we can also consider alternate boundary conditions for one of the fermionic KK modes. For a fermion of mass $m$, the condensate in alternate quantization is~\cite{Mueck:1999efk}
\begin{equation}
\left.\langle\bar\psi\psi\rangle_m\right|_{\rm alt}
=
-\frac{\operatorname{Tr}(\mathds{1})}{(4\pi)^{D/2}}\,
\Gamma\!\left(1-\frac D2\right)
\frac{\Gamma\!\left(\frac D2-m\right)}
{\Gamma\!\left(1-\frac D2-m\right)}\,.
\end{equation}
Therefore, to switch a given KK mode from standard to alternate boundary conditions, we simply add and subtract its standard contribution from~\eqref{eq_app_GN_dF}. Denoting its mass by $m_{\bar{s}}$, the corresponding saddle-point equation is obtained through the replacement
\begin{equation}
\frac{\pd F}{\pd\bar{\sigma}^2}
\longrightarrow
\frac{\pd F}{\pd\bar{\sigma}^2}
-
\frac{1}{2m_{\bar{s}}}
\left[
\left.\langle\bar\psi\psi\rangle_{m_{\bar{s}}}\right|_{\rm alt}
-
\left.\langle\bar\psi\psi\rangle_{m_{\bar{s}}}\right|_{\rm std}
\right]\,.
\end{equation}
The difference in the second term is finite.

\subsection{The spectrum of defect operators}

To extract the spectrum, first, we express the $k=0$ fermion bubble~\eqref{eq_GN_broken_saddle_bubble} in terms of the functions $a_m$ and $b_m$ defined above in~\eqref{eq_app_fermion_prop_a_and_b}. We set $D=d-1$ as before and denote $m_{\bar{s}}$ the fermion mass as in~\eqref{eq_effective_fermion_mass}. It is further useful to introduce an angle \(\vartheta_{\bar{s}}\) such that
\begin{equation}
\label{eq_chiral_angle}
\cos\vartheta_{\bar{s}} =\frac{\bar{s}}{m_{\bar{s}}}\,,
    \qquad
    \sin\vartheta_{\bar{s}}=
    -\frac{\bar\sigma}{m_{\bar{s}}}\,.
\end{equation}
It is then possible to see that the Dirac operator in the background $\bar{\sigma}$ can be written as
\begin{equation}
\label{eq_dirac_operator_factorization}
\slashed{\nabla}+\bar{s}-i\bar\sigma\gamma^d= U_{\bar{s}}
\left(\slashed{\nabla}+m_{\bar{s}}\right)U_{\bar{s}}\,,
\end{equation}
where $U_{\bar{s}}$ is the following matrix
\begin{equation}
\label{eq_mode_chiral_rotation}
U_{\bar{s}} =\exp\left( \frac{i}{2}\vartheta_{\bar{s}}\gamma^d\right)\,.
\end{equation}
Consequently
\begin{equation}
\label{eq_background_propagator_factorization}
    G_{\bar{s}}^{(\bar\sigma)}(x,y)
    =
    U_{\bar{s}}^{-1}
    G_{m_{\bar{s}}}(x,y)
    U_{\bar{s}}^{-1}\,,
\end{equation}
where \(G_m\) is the fermion propagator of positive mass $m$ on $\AdS_D$ defined in~\eqref{eq_app_fermion_prop_a_and_b}. Using the properties of the gamma matrices and the following identities
\begin{equation}
\label{eq_parallel_propagator_identities_broken}
\Lambda(x,y)\Lambda(y,x)=\mathbf 1\,,
\qquad
\Lambda(x,y)\slashed n_y\Lambda(y,x)
=-\slashed n_x\,,
\end{equation}
we finally recast the $k=0$ fermion bubble in the following compact form
\begin{equation}
\label{eq_broken_saddle_scalar_bubble}
B_{\bar{s}}^{(0)}(u;\bar\sigma)=
-\tr(\mathbf 1)\left[\frac{\bar{s}^2-\bar\sigma^2}{\bar{s}^2+\bar\sigma^2}a_{m_{\bar{s}}}^2(u)+b_{m_{\bar{s}}}^2(u)\right]\,.
\end{equation}
Near $D=2$, \ie~$d=3$, we can set $\tr(\mathbf 1)=2$.

To proceed we need to invert~\eqref{eq_broken_bubble_spectral_representation}. This can be done using~\cite{Carmi:2018qzm}
\begin{equation}
   \widetilde B_{\bar{s}}^{(0)}(\nu;\bar\sigma)= 2^{D-1}\text{Vol}(\rS^{D-1}) \int_1^\infty du[u(u-1)]^{\frac{D-2}{2}} B_{\bar{s}}^{(0)}(u;\bar\sigma)\widehat\Omega_\nu(u)\,,
\end{equation}
where the normalized harmonic function reads
\begin{equation}
\label{eq_normalized_scalar_harmonic}
\widehat\Omega_\nu(u)=\frac{\Omega_\nu(u)}{\Omega_\nu(1)}
    ={}_2F_1\left(\frac{D-1}{2}+i\nu,\,\frac{D-1}{2}-i\nu;\,\frac{D}{2};\,1-u\right)\,.
\end{equation}
Summing over the KK modes we thus find
\begin{equation}
\widetilde B^{(0)}(\nu;\bar\sigma)=-2^{D}\text{Vol}(\rS^{D-1})\,\sum_{\bar{s}\in\bZ+\frac12-b}I_{\bar{s}}(\nu;\bar\sigma)\,,
\end{equation}
where
\begin{equation}
\begin{split}
    I_{\bar{s}}(\nu;\bar\sigma)
    ={}&
    \int_1^\infty du\,
    [u(u-1)]^{\frac{D-2}{2}}
    \left[\frac{\bar{s}^2-\bar\sigma^2}{\bar{s}^2+\bar\sigma^2}a_{m_{\bar{s}}}^2(u)+b_{m_{\bar{s}}}^2(u)\right]
    \\
    &\times
    {}_2F_1\left( \frac{D-1}{2}+i\nu, \frac{D-1}{2}-i\nu;\frac{D}{2};1-u
    \right)\,.
\end{split}
\end{equation}

To evaluate $I_{\bar{s}}(\nu;\bar\sigma)$, we must account for two
potential divergences. The first is the coincident-point UV singularity
at $u=1$, which must be regulated dimensionally together with the KK
sum. The second arises when $\nu$ is continued to imaginary values:
for sufficiently large $|i\nu|$, the defining integral diverges at
$u\to\infty$. We obtain its analytic continuation by subtracting the
large-$u$ asymptotic terms and restoring their integrals analytically,
as in~\cite{Kravchuk:2025evf}.

Let us denote the integrand by
\begin{equation}
f_{\bar s}^{(D)}(u,\nu)=
[u(u-1)]^{\frac{D-2}{2}}
\left[
\frac{\bar s^2-\bar\sigma^2}{\bar s^2+\bar\sigma^2}
a_{m_{\bar s}}^2(u)+b_{m_{\bar s}}^2(u)
\right]\widehat\Omega_\nu(u)\,.
\end{equation}
Its leading singularity as $u\to1$ is independent of $\nu$ and the
fermion mass:
\begin{equation}
f_{\bar s}^{(D)}(u,\nu)\sim
\frac{\Gamma(D/2)^2}{(4\pi)^D}(u-1)^{-D/2}\,.
\end{equation}
The integral therefore diverges logarithmically at $D=2$. We add and
subtract a function with the same singularity, writing
\begin{equation}\label{eq_app_I_subtract}
I_{\bar s}(\nu;\bar\sigma)=
\int_1^\infty du\,
\left[f_{\bar s}^{(D)}(u,\nu)-U_{m_{\bar s}}^{(D)}(u)\right]
+\int_1^\infty du\,U_{m_{\bar s}}^{(D)}(u)\,.
\end{equation}
We choose $U_m^{(D)}$ so that its integral is elementary in dimensional
regularization, while the first term is finite at $D=2$ and has a
convergent KK sum:
\begin{equation}\label{eq_app_GN_UV_subtraction}
U_m^{(D)}(u)=
\frac{\Gamma(D/2)^2}{(4\pi)^D}
\frac{(u-1)^{-D/2}}
{1+e^{2\gamma_E}m^2(u-1)}\,,
\end{equation}
where $\gamma_E$ is Euler's constant. The denominator makes this
function integrable at large $u$. The constant $e^{2\gamma_E}$ removes
the leading large-mass contribution to the subtracted integral. Indeed,
replacing $\gamma_E\rightarrow\alpha$ in~\eqref{eq_app_GN_UV_subtraction}, one finds that the subtracted integral at large $m$ and fixed $\nu$ and $\bar\sigma$ yields
\begin{equation}
\int_1^\infty du\,
\left[f_{\bar s}^{(2)}(u,\nu)
-U_{m_{\bar s}}^{(2)}(u)\vert_{\gamma_E\rightarrow\alpha}\right]
=
\frac{2\alpha-2\gamma_E}{16\pi^2}
+O(m_{\bar s}^{-2})\,.
\end{equation}
This result can be easily derived replacing the fermion propagator with its flat-space form in the region
$u-1\sim m_{\bar s}^{-2}$, that controls the large-mass limit.
Setting $\alpha=\gamma_E$ cancels the constant term, leaving a contribution of order $m_{\bar s}^{-2}$ whose KK sum converges.

The second integral in~\eqref{eq_app_I_subtract} is
\begin{equation}
\int_1^\infty du\,U_m^{(D)}(u)=
\frac{\Gamma(D/2)^3}{(4\pi)^D}\Gamma\!\left(1-\frac D2\right)
e^{(D-2)\gamma_E}m^{D-2}\,.
\label{eq_app_GN_integrated_UV}
\end{equation}
We sum this expression over the KK modes before taking $D\to2$. The result of the sum has a simple zero for $D\rightarrow 2$, which cancels against the pole of the Gamma function $\Gamma\!\left(1-\frac D2\right)$ in~\eqref{eq_app_GN_integrated_UV}. Taking the limit we arrive at
\begin{equation}
\sum_{\bar s}I_{\bar s}(\nu;\bar\sigma)
=
\sum_{\bar s}\int_1^\infty du\,
\left[f_{\bar s}^{(2)}(u,\nu)
-U_{m_{\bar s}}^{(2)}(u)\right]
-\frac{1}{16\pi^2}
\log\!\left[
2\bigl(\cosh(2\pi\bar\sigma)+\cos(2\pi b)\bigr)
\right].
\label{eq_app_GN_regulated_integral}
\end{equation}
Both the integral and the sums are now convergent, and may thus be evaluated numerically for real $\nu$.

For imaginary $\nu$, the large-$u$ region requires further care.
For generic $\nu$, the leading terms of $f_{\bar s}^{(2)}(u,\nu)$
are proportional to $u^{-2m_{\bar s}-3/2\pm i\nu}$. The integral
therefore ceases to converge when $|\operatorname{Im}\nu|$ becomes
sufficiently large, and must be defined by analytic continuation.

To remedy this, we choose an arbitrary $R>1$ and, for $u>R$, subtract enough terms of the large-$u$ expansion to make the remainder integrable.
We then restore the subtracted terms analytically. For example,
\begin{equation}
\int_R^\infty du\,
u^{-2m_{\bar s}-3/2+i\nu-n}
=
\frac{R^{-2m_{\bar s}-1/2+i\nu-n}}
{2m_{\bar s}+1/2-i\nu+n}\,,
\end{equation}
where the right-hand side provides the continuation beyond the
domain in which the integral converges. The terms in the other branch
follow by $\nu\to-\nu$. We evaluate the convergent remainder
numerically and add back these analytic contributions. The result
agrees with the original integral where it converges and extends it
to the imaginary values of $\nu$ required by~\eqref{eq_GN_spectrum_eq}.

\section{Details on the \texorpdfstring{$\rU(1)^3$}{U(1)cube} anomaly}\label{app_details_U1_cube}

In this appendix we prove~\eqref{eq_Weyl_anomaly_large_gauge}. An elegant way to compute the anomalous variation of the partition function under a large gauge transformation is through the mapping torus construction. Consider a $\rU(1)$ background $A$ along $M_3$, and the two gauge-equivalent backgrounds
\begin{equation}
    A_0 = A \qquad \textrm{and} \qquad A_1 = A +d\theta.
\end{equation}
They are connected by the large gauge transformation $g=e^{i\theta}$. Let us interpolate between them by defining
\begin{equation}
    A_s = A+sd\theta, \qquad s\in[0,1]\,.
\end{equation}
Notice that $A_s$ is not gauge-equivalent to either $A_0$ or $A_1$ for $0<s<1$. 

Our theory lives on a $\rU(1)$-principal bundle with base space $M_4$. We can construct another principal bundle $T$ by considering the family of backgrounds $A_s$ and gluing $A_0$ and $A_1$ via the large gauge transformation $e^{i\theta}$. $T$ has base space $Y_5 = M_4 \times \rS^1_s$. A connection on $T$ is given by
\begin{equation}
    \mathcal{A} = A+sd\theta.
\end{equation}
Notice that $\mathcal{A}$ is not periodic in $s$, but it is a well-defined connection thanks to the large gauge transformation used to glue together the two ends. Its curvature is
\begin{equation}
    \mathcal{F} = d\mathcal{A} = F+ds\wedge d\theta,
\end{equation}
where $F=dA$. 

The anomalous phase acquired under a large gauge transformation is obtained by evaluating the anomaly theory, expressed in terms of an $\eta$ invariant, on the mapping torus~\cite{Witten:1985xe, Dai:1994kq} (see also \cite{Garcia-Etxebarria:2018ajm} for a pedagogical review). If the mapping torus is the boundary of a six-dimensional manifold $X_6$, \ie~$Y_5=\partial X_6$, then we can use the APS index theorem to write the anomalous phase via the anomaly polynomial~\eqref{eq_Weyl_I6}
\begin{equation}
    \frac{Z[A+d\theta]}{Z[A]} = \exp\left(2\pi i  \int_{X_6} I_6\right)\,.
    \label{eq:mapping_torus_anom_phase}
\end{equation}
To compute the latter, consider a manifold $X_4$ bounding $M_3$, $\partial X_4 = M_3$ and extend the background $A$ on $M_3$ to $X_4$, which is always possible since $\Omega_3^\Spin(B\rU(1)) = 0$ \cite{Garcia-Etxebarria:2018ajm}. Hence we consider a space $X_6 = X_4 \times \rS^1_\theta \times \rS^1_s$. Then,
\begin{equation}
    2\pi i \int_{X_6}\frac16\left(\frac{\mathcal{F}}{2\pi}\right)^3 = 2\pi i \int_{X_6} \frac16 \left(\frac{F}{2\pi}+ds\wedge\frac{d\theta}{2\pi}\right)^3.
\end{equation}
Since $F$ is pulled back from $X_4$, $F^3=0$. As a consequence,
\begin{equation}
    \begin{split}
        2\pi i \int_{X_6} \frac16 \left(\frac{\mathcal{F}}{2\pi}\right)^3 &= \frac{2\pi i}{6} \int_{X_6} 3 \left(\frac{F}{2\pi}\right)^2 \wedge ds \wedge \frac{d\theta}{2\pi} \\
        &= -\pi i \int_{X_4}\left(\frac{F}{2\pi}\right)^2 \int_{\rS^1_s}ds \int_{\rS^1_\theta}\frac{d\theta}{2\pi} \\
        &= -\frac{i}{4\pi} \int_{X_4}F\wedge F.
    \end{split}
\end{equation}
Using~\eqref{eq_Weyl_I6}, the result~\eqref{eq_Weyl_anomaly_large_gauge} follows.

\bibliography{refs}
\bibliographystyle{JHEP.bst}

\end{document}